\documentclass[a4paper,reqno]{amsart}
\usepackage{amssymb}
\usepackage{latexsym}
\usepackage{amsmath}
\usepackage{graphics,xcolor}
\usepackage[margin=3cm]{geometry}

\def\cI{{\mathcal I}}
\def\cL{{\mathcal L}}
\def\cT{{\mathcal T}}
\def\cW{{\mathcal W}}

\newcommand{\WrH}{W_{\mathrm{rH}}}
\newcommand{\Wq}{W_q}
\newcommand{\WHAW}{W_{\mathrm{HAW}}}
\newcommand{\cWrH}{\cW_{\mathrm{rH}}}
\newcommand{\cWq}{\cW_{q}}
\newcommand{\cWHAW}{\cW_{\mathrm{HAW}}}
\newcommand{\eps}{\varepsilon}
\newcommand{\Res}{\mathop{\mathrm{Res}}}
\newcommand{\RII}{R_{\mathrm{II}}}

\newcommand{\be}{\begin{equation}}
\newcommand{\ee}{\end{equation}}

\newtheorem{theorem}{Theorem}[section]
\newtheorem{proposition}[theorem]{Proposition}

\newtheorem{lemma}[theorem]{Lemma}

\theoremstyle{definition}

\newtheorem{remark}[theorem]{Remark}

\numberwithin{equation}{section}

\usepackage[numbers,sort&compress]{natbib}
\usepackage{makecell}

\title{The Gupta--Masson rational functions, Heun operators and bispectrality}

\author{Satoshi Tsujimoto}
\author{Luc Vinet}
\author{Alexei Zhedanov}

\address{Graduate School of Informatics, Kyoto University,
Yoshida-Honmachi, Kyoto, Japan 606-8501}

\address{Centre de recherches math\'ematiques,
Universit\'e de Montr\'eal, P.O. Box 6128, Centre-ville Station,
Montr\'eal (Qu\'ebec), H3C 3J7}

\address{Leonhard Euler International Mathematical Institute, Saint Petersburg, Russian Federation}

\begin{document}

\begin{abstract}
The Gupta--Masson functions comprise four families of biorthogonal rational functions represented by terminating ${}_4\phi_3$ series and supported on either a $q$-linear or an Askey–Wilson lattice.
These four families are derived in a unified way from rational Heun operators.

Starting from the rational Heun operator on the Askey–Wilson lattice, the rational Heun operator on the $q$-linear lattice and the Heun–Askey–Wilson operator are recovered, with the latter regarded here as acting on rational functions. The classical restrictions of the two limiting operators each admit two distinguished linear splittings. The resulting four pencils define generalized eigenvalue problems whose solutions are precisely the four Gupta--Masson families.

The duality relations give three-term contiguous relations directly from the four pencils. Together with the Heun generalized eigenvalue problems, the known recurrence relations with fixed parameters give a generalized bispectral description of the four families.
The $q$-Racah polynomials arise from a limit of the Wilson biorthogonal system in which the two members of the biorthogonal pair coincide, the generalized eigenvalue problem reduces to an ordinary eigenvalue problem for the Askey–Wilson operator, and biorthogonality becomes orthogonality.
\end{abstract}

\keywords{
Gupta--Masson rational functions,
biorthogonality,
rational Heun operators,
generalized eigenvalue problems,
bispectrality}

\maketitle

\section{Introduction}
\label{sec:intro}

The theory of orthogonal polynomials has long been intertwined with
the study of special functions, spectral theory and algebraic
structures. A landmark achievement in this area is the Askey scheme
and its $q$-analogue \cite{koekoek2010hypergeometric}, which organize
a large class of hypergeometric and basic hypergeometric orthogonal
polynomials through limit transitions and structural relations. At the
top of the $q$-hierarchy stand the Askey--Wilson polynomials
\cite{askey1985some} and their finite-dimensional counterparts, the
$q$-Racah polynomials \cite{askey1979set}. Equally important has been
the emergence of algebraic structures such as the Askey--Wilson
\cite{zhedanov1991hidden,crampe2021askey} and Racah
\cite{genest2014racah} algebras, which provide a
representation-theoretic framework for characterizing the families
within the scheme and offer a unifying perspective on these
orthogonal polynomials.

Alongside the theory of orthogonal polynomials there exists a less
developed but remarkably rich theory of \emph{biorthogonal rational
functions}. Biorthogonal rational functions associated with
generalized eigenvalue problems and $\RII$ continued fractions
were studied by Ismail and Masson \cite{IsmailMasson1995} and by
Zhedanov \cite{zhedanov1999biorthogonal}. Within this framework,
Gupta and Masson \cite{gupta1998contiguous} introduced four
distinguished families of biorthogonal rational functions through the
study of contiguous relations for very-well-poised basic
hypergeometric series and the associated $\RII$ continued
fractions.
We denote the four rational families by GM-I, GM-II, GM-III, and GM-IV.
These functions satisfy explicit biorthogonality relations
and admit representations in terms of terminating ${}_4\phi_3$ series
\cite{gasper2011basic}. They are naturally supported on either a
$q$-linear lattice or an Askey--Wilson lattice and include both
finite and infinite families.
A further degeneration yields the $q$-Racah polynomials.

Despite the remarkable analytic properties of the Gupta--Masson
functions, their overall organization has remained somewhat
mysterious.
The original construction produces four distinguished
families, but does not explain why these four families
arise naturally together or why the two lattice
structures in their definitions play a fundamental role.
Our main purpose is to provide a unified explanation of the four
Gupta--Masson families in terms of rational Heun operators.
We show that these functions arise from generalized eigenvalue
problems associated with four linear splittings of classical
rational Heun operators. Two of these splittings occur on the
$q$-linear lattice and two on the Askey--Wilson lattice.

Our point of departure is the \emph{rational Heun operator} $\WrH$ on
the Askey--Wilson lattice. The notion of Heun operator as a raising
operator on sets of basic functions attached to appropriate grids was
introduced and developed in a series of papers
\cite{vinet2019heun,baseilhac2020q,baseilhac2019heun,bergeron2020heun,tsujimoto2023rational,tsujimoto2026ruijsenaars,tsujimoto2026qlinear}.
The Heun--Askey--Wilson (HAW) operator $\WHAW$ \cite{baseilhac2019heun}
was obtained through a raising condition on polynomials on the
Askey--Wilson grid. The rational Heun (rH) operators
\cite{tsujimoto2023rational} were subsequently defined through raising
properties on sets of elementary rational functions with poles on
Askey--Wilson or $q$-linear grids. The rational Heun operators
were shown in
\cite{baseilhac2020q,tsujimoto2023rational,tsujimoto2026ruijsenaars,tsujimoto2026qlinear}
to coincide with the Ruijsenaars--van Diejen--Takemura Hamiltonians
\cite{ruijsenaars2004integrable,van1994integrability,takemura2017degenerations}.
It was further observed in \cite{tsujimoto2023rational} that $\WHAW$
is a special case of $\WrH$ on the Askey--Wilson lattice.

The classical condition considered below preserves the rational type
while shifting the pole set forward by one lattice step. We call a
representation $\cW=W_1-\lambda W_2$ a \emph{linear splitting} of
$\cW$ if $W_1$ and $W_2$ are classical rational Heun operators
on the same pole sequence and $\lambda$ is a scalar fixed by the
parameters of $\cW$.
The pair
$(W_1,W_2)$ then defines the linear pencil $W_1-\Lambda W_2$ and
the associated generalized eigenvalue problem (GEVP)
$W_1\psi=\Lambda W_2\psi$.
We note that the classical subclass of $\WrH$ on the Askey--Wilson
lattice itself admits  a
splitting, whose associated GEVP has the
Wilson biorthogonal functions of type ${}_{10}\phi_9$ as solutions
\cite{tsujimoto2023rational,crampe2026bispectral}.

The paper is organized as follows.
Section~\ref{sec:GM} reviews the Gupta--Masson functions and their
basic properties.
Subsections~\ref{subsec:RHOWq} and~\ref{subsec:HAWoperator}
derive the limits from $\WrH$ to the $q$-linear operator $\Wq$
\cite{tsujimoto2026qlinear} and the Heun--Askey--Wilson operator
$\WHAW$ \cite{baseilhac2019heun}, respectively.
Sections~\ref{sec:rHq} and~\ref{sec:HAWrat} construct two classical
splittings for each operator. The resulting GEVPs yield GM-I and
GM-II on the $q$-linear grid and GM-III and GM-IV on the
Askey--Wilson grid, as shown in Section~\ref{sec:solutions}.

Section~\ref{sec:bispectrality} explains the degree relations of the
four families.
Evaluating the Heun pencils on the supporting lattices and applying
the duality identities in Subsection~\ref{subsec:dual_mechanism} gives
 three-term contiguous relations. The parameters remain fixed for GM-I.
For GM-II--IV, the relations involve parameter shifts. The recurrences with
all parameters fixed follow instead from \eqref{eq:GM_10W9_rec} and its limit transitions. We give their
coefficients in Appendix~\ref{app:GM_recurrences} and explain how
they combine with the Heun generalized eigenvalue problems.

We also include the $q$-Racah polynomials as a fifth family, denoted by GM-V.
In the operator framework described here, the fifth family corresponds to
the degeneration in which the generalized eigenvalue problem reduces
to an ordinary one and biorthogonality reduces to orthogonality.
This degeneration is discussed in Section~\ref{sec:qRacah}.

Appendix~\ref{app:SearsDuality} collects the Sears
transformations and the elementary calculations verifying the
duality identities in Subsection~\ref{subsec:dual_mechanism}
for GM-I--IV and in Subsection~\ref{subsec:GM5} for GM-V.

\section{The Gupta--Masson rational functions}
\label{sec:GM}

The Gupta--Masson functions were introduced in
\cite{gupta1998contiguous} through the study of continued fractions
and contiguous relations for very-well-poised basic hypergeometric
series. Their construction is rooted in the theory of $\RII$
continued fractions and generalized orthogonality
\cite{IsmailMasson1995,zhedanov1999biorthogonal}.
The Gupta--Masson families form part of a broader theory of biorthogonal rational functions. Important examples include hypergeometric and basic hypergeometric biorthogonal rational functions studied by Wilson \cite{wilson1991orthogonal}, Rahman \cite{rahman1991biorthogonality}, and Rahman and Suslov \cite{rahman1993classical}, as well as elliptic biorthogonal rational functions introduced by Spiridonov and Zhedanov \cite{SpiridonovZhedanov2000}.

The four Gupta--Masson families GM-I--IV are presented below
in a uniform way. For each family we give the function $U_n$,
its biorthogonal partner $V_n$, and the biorthogonality relation.
The fifth family, GM-V, is presented in
Subsection~\ref{subsec:GM5}. It consists of the $q$-Racah
polynomials, for which the two members of the pair coincide.

We use the standard $q$-shifted factorial notation \cite{gasper2011basic}
\begin{equation}
\label{eq:qpoch}
(a;q)_n = \prod_{j=0}^{n-1}(1-aq^j), \qquad (a_1,\ldots,a_r;q)_n = \prod_{j=1}^r (a_j;q)_n,
\end{equation}
with $(a;q)_0=1$ and $(a;q)_\infty=\prod_{j=0}^\infty(1-aq^j)$,
and the basic hypergeometric series
\begin{equation}
\label{eq:4phi3}
{}_r\phi_s \!\left(
\begin{matrix}
  a _1,\ldots,a_r\\
  b_1,\ldots,b_s
\end{matrix} ;q,z \right) = \sum_{k=0}^{\infty} \frac{(a_1,\ldots,a_r;q)_k} {(q,b_1,\ldots,b_s;q)_k} \Bigl((-1)^k q^{k(k-1)/2}\Bigr)^{1+s-r} z^k.
\end{equation}
Throughout, $0<q<1$ and the parameters are assumed to be generic.

The Gupta--Masson functions $U_n(x^{\mathrm o})$ and $V_n(x^{\mathrm o})$
form biorthogonal pairs satisfying relations of the form
\begin{equation}
\label{eq:biorth_general}
\sum_k U_n(x_k^{\mathrm o})\,V_m(x_k^{\mathrm o})\,w_k = C_n\,\delta_{nm}.
\end{equation}

The finite families GM-I and GM-II are supported on a
$q$-linear lattice. For a nonnegative integer $N$ and
integers $k$ with $0\le k\le N$, the support points are
\begin{equation}
\label{eq:qlinear}
x_k^{\mathrm o}=\frac b2q^k.
\end{equation}
GM-III--V are supported on an Askey--Wilson lattice.
For nonnegative integers $k$, its points are
\begin{equation}
\label{eq:AWlattice}
x_k^{\mathrm o} = \frac12\left(bq^k+\frac{q^{-k}}{\mu b}\right).
\end{equation}
GM-III and GM-IV use all nonnegative indices $k$,
whereas GM-V uses $0\le k\le N$.
To parametrize \eqref{eq:AWlattice}, we use
$x^{\mathrm o}(z^{\mathrm o};\mu) =\frac12\left(z^{\mathrm o}+(\mu z^{\mathrm o})^{-1}\right)$
and $z_k^{\mathrm o}=bq^k$, so that
$x_k^{\mathrm o}=x^{\mathrm o}(z_k^{\mathrm o};\mu)$.
The parametrization is invariant under
$z^{\mathrm o}\mapsto(\mu z^{\mathrm o})^{-1}$.
The superscript $\mathrm o$ distinguishes
$x^{\mathrm o}$ and $z^{\mathrm o}$ from the operator coordinates.
The unadorned symbols $z$, $x(z)$, $z_n$, and $x_n$
are reserved for the operator construction in
Section~\ref{sec:rHAW}.

For $J\in\{\mathrm I,\mathrm{II},\mathrm{III}, \mathrm{IV},\mathrm V\}$ and every admissible degree $n$,
the functions below are normalized by
\begin{equation}
\label{eq:x0norm}
U_n^J(x_0^{\mathrm o})=1,
\end{equation}
where $x_0^{\mathrm o}$ is the lattice point with $k=0$
in \eqref{eq:qlinear} for GM-I and GM-II, and in
\eqref{eq:AWlattice} for GM-III--V.

For reference, the correspondence with the limiting families in
Gupta and Masson is summarized in the following table.
\begin{center}
\begin{tabular}{c|c|c}
\hline
Present notation & Gupta--Masson & Lattice \\
\hline
GM-I   & Corollary 4.2 & $q$-linear \\
GM-II  & Corollary 4.5 & $q$-linear \\
GM-III & Corollary 4.3 & Askey--Wilson \\
GM-IV  & Corollary 4.4 & Askey--Wilson \\
GM-V   & Corollary 4.6 & Askey--Wilson \\
\hline
\end{tabular}
\end{center}
Except where another source is cited, the explicit formulas for the
functions, weights, and normalization constants in this section are
taken from Gupta and Masson \cite{gupta1998contiguous}.\footnote{The preprint \cite{GuptaMassonPreprint} and the published version
differ in a few formulas. We specify the normalization used here.
In particular, the denominator in \eqref{eq:GM2norm} contains
$(aq^{1-N}/(\mu b^2de);q)_n$, rather than
$(aq^{-N}/(\mu b^2de);q)_n$ as printed in
\cite[Corollary~4.5]{gupta1998contiguous}. The former agrees with the
finite biorthogonality sum in the normalization of this section.}

The relations between $U_n$ and $V_n$ are verified below.
The duality identities for GM-I--IV are stated in
Subsection~\ref{subsec:dual_mechanism} and proved in
Appendix~\ref{app:SearsDuality}.

\subsection{The GM-I functions: finite family on the $q$-linear lattice}
\label{subsec:GM1}

\subsubsection{Explicit definition of $U_n^{\mathrm{I}}( x^{\mathrm o})$}
For $0\le n\le N$, the function $U_n^{\mathrm I}$ is defined by
\begin{equation}
\label{eq:GM1U}
U_n^{\mathrm{I}}( x^{\mathrm o};a,b,d,e,N) = \frac{(aq, aq/de;q)_n}{(aq/d, aq/e;q)_n} \;{}_4\phi_3\!\left(
\begin{matrix}
  2 x^{\mathrm o}q^{-N}/b,\; d,\; e,\; q^{-n}\\
  2aq x^{\mathrm o}/b,\; q^{-N},\; deq^{-n}/a
\end{matrix} ;q,q \right).
\end{equation}

\subsubsection{The biorthogonal partner $V_n^{\mathrm{I}}( x^{\mathrm o})$}
\begin{equation}
\label{eq:GM1V}
V_n^{\mathrm{I}}( x^{\mathrm o};a,b,d,e,N) = \frac{(aq^{2-N}/de, aq^N;q)_n}{(aq/e, aq/d;q)_n} \;{}_4\phi_3\!\left(
\begin{matrix}
  2 x^{\mathrm o}q^{-N}/b,\; q^{1-N}/d,\; q^{1-N}/e,\; q^{-n}\\
  2a x^{\mathrm o}q^{2-N}/(bde),\; q^{-N},\; q^{-N-n+1}/a
\end{matrix} ;q,q\right).
\end{equation}
The biorthogonal partner is obtained through the involution
\be
\tau_{\mathrm{I}}:(a,b,d,e,N)\mapsto \left( \frac{aq^{1-N}}{de},b,\frac{q^{1-N}}{d},\frac{q^{1-N}}{e},N \right), \qquad \tau_{\mathrm{I}}^2=\mathrm{id}.
\ee
The parameter relation between $V_n^{\mathrm I}$ and
$U_n^{\mathrm I}$ is
\be
V_n^{\mathrm I}( x^{\mathrm o};a,b,d,e,N) = U_n^{\mathrm I}\bigl( x^{\mathrm o};\tau_{\mathrm{I}}(a,b,d,e,N)\bigr).
\ee

\subsubsection{Biorthogonality relation}

For fixed parameters $a,b,d,e,N$ and integers $n,m$
with $0\le n,m\le N$, the functions $U_n^{\mathrm I}$
and $V_n^{\mathrm I}$ satisfy the biorthogonality relation
\begin{equation}
\label{eq:GM1biorth}
\sum_{k=0}^{N} U_n^{\mathrm I}(x_k^{\mathrm o})\, V_m^{\mathrm I}(x_k^{\mathrm o})\,w_k^{\mathrm I} = C_n^{\mathrm I}\,\delta_{nm}.
\end{equation}
The weights for $0\le k\le N$ are
\begin{equation}
\label{eq:GM1weight}
w_k^{\mathrm I} = q^k\, \frac{(aq/d, aq/e, q^{-N};q)_k} {(aq, aq^{2-N}/de, q;q)_k} \cdot \frac{(aq, de/aq;q)_N}{(d, e;q)_N}
\end{equation}
and the normalization constants are
\begin{equation}
\label{eq:GM1norm}
C_n^{\mathrm I} = q^{-n}\, \frac{(q, aq, aq^{2-N}/de;q)_n} {(q^{-N}, aq/d, aq/e;q)_n}.
\end{equation}

\subsection{The GM-II functions: finite family on the $q$-linear lattice}
\label{subsec:GM2}

The functions depend on an additional parameter $\mu$,
whereas the $q$-linear lattice \eqref{eq:qlinear} is independent of $\mu$.

\subsubsection{Explicit definition of $U_n^{\mathrm{II}}( x^{\mathrm o})$}
For $0\le n\le N$, define
\begin{align}
\label{eq:GM2U}
U_n^{\mathrm{II}}( x^{\mathrm o};a,b,d,e,\mu,N) &= \frac{(aq, 2aq x^{\mathrm o}/(bd);q)_n} {(aq/d, 2aq x^{\mathrm o}/b;q)_n} \;{}_4\phi_3\!\left(
\begin{matrix}
  (b^2\mu de/(a^2q))q^{-n},\; d,\; b/(2 x^{\mathrm o}),\; q^{-n}\\
  (b^2\mu de/a)q^{N-n},\; q^{-N},\; (bd/(2a x^{\mathrm o}))q^{-n}
\end{matrix} ;q,q \right).
\end{align}

\subsubsection{The biorthogonal partner $V_n^{\mathrm{II}}( x^{\mathrm o})$}
\begin{equation}
\label{eq:GM2V}
V_n^{\mathrm{II}}( x^{\mathrm o};a,b,d,e,\mu,N) = {}_4\phi_3\!\left(
\begin{matrix}
  b/(2 x^{\mathrm o}),\; q^{1-N}/d,\; a^2q^{1-N+n}/(b^2\mu de),\; q^{-n}\\
  aq^{2-N}/(2\mu bde x^{\mathrm o}),\; aq/d,\; q^{-N}
\end{matrix} ;q,q \right).
\end{equation}
Applying Sears' transformation \eqref{eq:Sears_used} to the
terminating balanced ${}_4\phi_3$ series in \eqref{eq:GM2V} gives
\begin{equation}
\label{eq:GM2_UV_relation}
V_n^{\mathrm{II}}( x^{\mathrm o};a,b,d,e,\mu,N) = G_n^{\mathrm{II}}( x^{\mathrm o})\, U_n^{\mathrm{II}} \!\left( x^{\mathrm o};\frac{a}{q},\,b,\, \frac{d}{q},\,\frac{e}{q},\,\mu,\,N \right),
\end{equation}
where
\begin{equation}
\label{eq:GM2_gauge}
G_n^{\mathrm{II}}( x^{\mathrm o}) = \left(\frac{2 x^{\mathrm o}}{b}\right)^{-n} \frac{ \left( 2a x^{\mathrm o}/b,\, aq^{2-N}/(\mu b^2de);q \right)_n } { \left( a,\, aq^{2-N}/(2\mu bde x^{\mathrm o});q \right)_n }.
\end{equation}

\subsubsection{Biorthogonality relation}

For $0\le n,m\le N$, the biorthogonality relation is
\begin{equation}
\label{eq:GM2biorth}
\sum_{k=0}^{N} U_n^{\mathrm{II}}( x_k^{\mathrm o})\,V_m^{\mathrm{II}}( x_k^{\mathrm o})\,w_k^{\mathrm{II}} = C_n^{\mathrm{II}}\,\delta_{nm},
\end{equation}
where
\begin{equation}
\label{eq:GM2weight}
w_k^{\mathrm{II}} = q^k\, \frac{(aq/d, q^{-N}, \mu b^2 de\,q^N/(aq);q)_k} {(aq, \mu b^2 e/a, q;q)_k} \cdot \left(\frac{d}{aq}\right)^{\!N} \frac{(aq, \mu b^2 e/a;q)_N} {(d, \mu b^2 de/(a^2 q);q)_N},
\end{equation}
and
\begin{equation}
\label{eq:GM2norm}
C_n^{\mathrm{II}} = \frac{q^{-nN}\, (q,aq^{1-N}/(\mu b^2 e), a^2q^2/(\mu b^2 de), aq;q)_n} {d^n \,(q^{-N}, aq^{1-N}/(\mu b^2 de), aq/d, a^2q^{2-N}/(\mu b^2 de);q)_n} \frac{1 - a^2q^{1-N+n}/(\mu b^2 de)} {1 - a^2q^{1-N+2n}/(\mu b^2 de)}.
\end{equation}

\subsection{The GM-III functions: infinite family on the Askey--Wilson lattice}
\label{subsec:GM3}

\subsubsection{Explicit definition of $U_n^{\mathrm{III}}( x^{\mathrm o})$}
For $n\ge0$ and $ x^{\mathrm o}= x^{\mathrm o}( z^{\mathrm o};\mu)$, define
\begin{align}
U_n^{\mathrm{III}}( x^{\mathrm o};a,b,d,e,\mu) &=\frac{(aq, aq/(\mu b^2);q)_n}{(aq (z^{\mathrm o})^{-1}/(\mu b), aq z^{\mathrm o} /b;q)_n}\;{}_4\phi_3\!\left(
\begin{matrix}
  aq/(de),\; b/ z^{\mathrm o},\; \mu b z^{\mathrm o},\; q^{-n}\\
  aq/d,\; aq/e,\; \mu b^2 /(a q^n)
\end{matrix} ;q,q \right)\nonumber\\
&= \frac{(aq, aq/(de);q)_n}{(aq/e, aq /d;q)_n}\;{}_4\phi_3\!\left(
\begin{matrix}
  d,\; e,\; aq/(\mu b^2),\; q^{-n}\\
  aq z^{\mathrm o}/b,\; aq (z^{\mathrm o})^{-1}/(\mu b),\; de /(a q^n)
\end{matrix} ;q,q \right).
\label{eq:GM3U}
\end{align}
The equality of the two ${}_4\phi_3$ representations is a
consequence of Sears' transformation \eqref{eq:Sears_used}.

\subsubsection{The biorthogonal partner $V_n^{\mathrm{III}}( x^{\mathrm o})$}

\begin{equation}
\label{eq:GM3V}
V_n^{\mathrm{III}}( x^{\mathrm o};a,b,d,e,\mu) = \;{}_4\phi_3\!\left(
\begin{matrix}
  aq^2/(de),\; b/ z^{\mathrm o},\; \mu b z^{\mathrm o},\; q^{-n}\\
  aq/d,\; aq/e,\; \mu b^2 /(a q^{n-1})
\end{matrix} ;q,q \right).
\end{equation}
The biorthogonal partner is obtained from $U_n^{\mathrm{III}}$ by a
parameter shift together with a gauge transformation. For
$ x^{\mathrm o}= x^{\mathrm o}( z^{\mathrm o};\mu)$, one has
\begin{equation}
\label{eq:GM3_UV_relation}
V_n^{\mathrm{III}}( x^{\mathrm o};a,b,d,e,\mu) = G_n^{\mathrm{III}}( z^{\mathrm o})\, U_n^{\mathrm{III}} \!\left( x^{\mathrm o}; \frac{a}{q}, b, \frac{d}{q}, \frac{e}{q}, \mu \right),
\end{equation}
where
\begin{equation}
G_n^{\mathrm{III}}( z^{\mathrm o}) = \frac{ (a (z^{\mathrm o})^{-1}/(\mu b),\, a z^{\mathrm o}/b;q)_n }{ (a,\, a/(\mu b^2);q)_n }.
\end{equation}
The relation \eqref{eq:GM3_UV_relation} follows directly from the
explicit expressions \eqref{eq:GM3U} and \eqref{eq:GM3V}.

\subsubsection{Biorthogonality relation}
For nonnegative integers $n,m$,
$U_n^{\mathrm{III}}$ and $V_m^{\mathrm{III}}$ satisfy
\begin{equation}
\label{eq:GM3biorth}
\sum_{k=0}^{\infty} U_n^{\mathrm{III}}( x_k^{\mathrm o})\,V_m^{\mathrm{III}}( x_k^{\mathrm o})\,w_k^{\mathrm{III}} = C_n^{\mathrm{III}}\,\delta_{nm},
\end{equation}
with weights
\begin{equation}
\label{eq:GM3weight}
w_k^{\mathrm{III}} = \frac{1-\mu b^2 q^{2k}}{1-\mu b^2}\frac{(\mu b^2, \mu b^2/a, aq/d, aq/e;q)_k} {(aq, \mu b^2 d/a, \mu b^2 e/a, q;q)_k} \left(\frac{de}{aq}\right)^{\!k} \cdot \frac{(aq, \mu b^2 d/a, \mu b^2 e/a, de/aq;q)_\infty} {(\mu b^2 q, d, e, \mu b^2 de/(a^2q);q)_\infty},
\end{equation}
and normalization constants
\begin{equation}
\label{eq:GM3norm}
C_n^{\mathrm{III}} = \frac{(q, a^2q^2/(\mu b^2 de), aq;q)_n} {{q^n}(aq/d, aq/e, a/(\mu b^2);q)_n}.
\end{equation}
For fixed $n,m$, the series on the left-hand side of
\eqref{eq:GM3biorth} converges absolutely when $|de/(aq)|<q^m$, since
\be
U_n^{\mathrm{III}}( x_k^{\mathrm o})=O(1),\qquad V_m^{\mathrm{III}}( x_k^{\mathrm o})=O(q^{-mk}),\qquad w_k^{\mathrm{III}}=O((de/(aq))^k).
\ee
For each fixed pair $(n,m)$, the identity
\eqref{eq:GM3biorth} extends meromorphically from this convergence
domain to the remaining generic parameter values.

\subsection{The GM-IV functions: infinite family on the Askey--Wilson lattice}
\label{subsec:GM4}

\subsubsection{Explicit definition of $U_n^{\mathrm{IV}}( x^{\mathrm o})$}

For $n\ge0$ and $ x^{\mathrm o}= x^{\mathrm o}( z^{\mathrm o};\mu)$, define
\begin{align}
\label{eq:GM4U}
U_n^{\mathrm{IV}}( x^{\mathrm o};a,b,d,e,\mu) &= \frac{1}{d^n}\, \frac{(aq, aq/(\mu b^2 e);q)_n} {(aq/d, aq/(\mu b^2 de);q)_n} \;{}_4\phi_3\!\left(
\begin{matrix}
  aq/(\mu b^2),\; d,\; a^2q^{1+n}/(\mu b^2 de),\; q^{-n}\\
  aq z^{\mathrm o}/b,\; aq (z^{\mathrm o})^{-1}/(b\mu),\; aq/(\mu b^2 e)
\end{matrix} ;q,q \right),
\end{align}

\subsubsection{The biorthogonal partner $V_n^{\mathrm{IV}}( x^{\mathrm o})$}

\begin{align}
\label{eq:GM4V}
V_n^{\mathrm{IV}}( x^{\mathrm o};a,b,d,e,\mu) &= \left(\frac{e}{q}\right)^{\!n} \frac{(aq^2/de, aq/(\mu b^2 e);q)_n} {(aq/d, a/(\mu b^2);q)_n}\nonumber\\
&\quad\times {}_4\phi_3\!\left(
\begin{matrix}
  aq^2/(\mu b^2 de),\; q/e,\; a^2q^{n+1}/(\mu b^2 de),\; q^{-n}\\
  aq^2 z^{\mathrm o}/(bde),\; aq^2 (z^{\mathrm o})^{-1}/(\mu bde),\; aq/(\mu b^2 e)
\end{matrix} ;q,q \right).
\end{align}
The biorthogonal partner is obtained through the involution
\be
\tau_{\mathrm{IV}}: (a,b,d,e,\mu) \mapsto \left( \frac{aq}{de}, b, \frac{q}{e}, \frac{q}{d}, \mu \right), \qquad \tau_{\mathrm{IV}}^2=\mathrm{id}.
\ee
The parameter relation between $V_n^{\mathrm{IV}}$ and
$U_n^{\mathrm{IV}}$ is
\be
V_n^{\mathrm{IV}}( x^{\mathrm o};a,b,d,e,\mu) = U_n^{\mathrm{IV}} \!\left( x^{\mathrm o}; \tau_{\mathrm{IV}}(a,b,d,e,\mu) \right).
\ee
The involution fixes $b$ and $\mu$, and hence preserves the
parametrization $ x^{\mathrm o}= x^{\mathrm o}( z^{\mathrm o};\mu)$ and the support lattice.

\subsubsection{Biorthogonality relation}
For nonnegative integers $n,m$, the biorthogonality relation is
\begin{equation}
\label{eq:GM4biorth}
\sum_{k=0}^{\infty} U_n^{\mathrm{IV}}( x_k^{\mathrm o})\,V_m^{\mathrm{IV}}( x_k^{\mathrm o})\,w_k^{\mathrm{IV}} = C_n^{\mathrm{IV}}\,\delta_{nm},
\end{equation}
with weights
\begin{equation}
\label{eq:GM4weight}
w_k^{\mathrm{IV}} = \frac{1-\mu b^2 q^{2k}}{1-\mu b^2}\frac{(\mu b^2, \mu b^2/a, aq/d, \mu b^2 de/aq;q)_k} {(aq, \mu b^2 d/a, aq^2/de, q;q)_k} \left(\frac{aq}{\mu b^2 e}\right)^{\!k} \frac{(aq, \mu b^2 d/a, aq/(\mu b^2 e), {aq^2/(de)};q)_\infty} {(\mu b^2 q, d, q/e, a^2q^2/(\mu b^2 de);q)_\infty},
\end{equation}
and normalization constants
\begin{equation}
\label{eq:GM4norm}
C_n^{\mathrm{IV}} = \frac{(q, aq/(\mu b^2 e), aq^2/de, aq;q)_n} {(aq/(\mu b^2 de), aq/d, a/(\mu b^2), a^2q^2/(\mu b^2 de);q)_n} \left(\frac{a}{\mu b^2 d}\right)^{\!n} \frac{1 - a^2q^{1+n}/(\mu b^2 de)} {1 - a^2q^{1+2n}/(\mu b^2 de)}.
\end{equation}
For fixed $n,m$, the series on the left-hand side of
\eqref{eq:GM4biorth} converges absolutely when
$|aq/(\mu b^2e)|<1$. For each fixed pair $(n,m)$, the identity \eqref{eq:GM4biorth} extends meromorphically from this convergence domain to the remaining generic parameter values.

The involution $\tau_{\mathrm{IV}}$ also leaves the weight $w_k^{\mathrm{IV}}$ invariant.

\subsection{The fifth family: $q$-Racah polynomials on the Askey--Wilson lattice}
\label{subsec:GM5}

\subsubsection{Explicit definition}

Set
\begin{equation}
\label{eq:sigma_def}
\sigma=\frac{a^2q^{2-N}}{\mu b^2 de}.
\end{equation}
For $0\le n\le N$ and $ x^{\mathrm o}= x^{\mathrm o}( z^{\mathrm o};\mu)$, define
\begin{equation}
\label{eq:GM5U}
U_n^{\mathrm{V}}( x^{\mathrm o};a,b,d,e,\mu,N) = {}_4\phi_3\!\left(
\begin{matrix}
  q^{-n},\; \sigma q^{n-1},\; b/ z^{\mathrm o},\; \mu b z^{\mathrm o}\\
  q^{-N},\; aq/d,\; aq/e
\end{matrix} ;q,q \right).
\end{equation}
Since
\be
(b/ z^{\mathrm o};q)_j\,(\mu b z^{\mathrm o};q)_j = \prod_{i=0}^{j-1} \bigl(1-2\mu b q^i x^{\mathrm o} + \mu b^2 q^{2i}\bigr)
\ee
is a polynomial of degree $j$ in $ x^{\mathrm o}$, the function
$U_n^{\mathrm{V}}$ is a polynomial of degree $n$ in $ x^{\mathrm o}$.

The polynomials \eqref{eq:GM5U} are $q$-Racah polynomials.
Following \cite{koekoek2010hypergeometric}, we define,
for $0\le n,k\le N$ and $\alpha q=q^{-N}$,
\begin{equation}
\label{eq:qRacah_def}
R_n\!\left( q^{-k}+\gamma\delta q^{k+1}; \alpha,\beta,\gamma,\delta\,|\,q \right) = {}_4\phi_3\!\left(
\begin{matrix}
  q^{-n},\;\alpha\beta q^{n+1},\; q^{-k},\;\gamma\delta q^{k+1}\\
  \alpha q,\;\beta\delta q,\;\gamma q
\end{matrix} ;q,q \right).
\end{equation}
In this notation, \eqref{eq:GM5U} gives
\begin{equation}
\label{eq:qRacah_dict}
U_n^{\mathrm V}(x_k^{\mathrm o}) = R_n\!\left( 2\mu b\,x_k^{\mathrm o}; q^{-N-1}, \frac{a^2q}{\mu b^2de}, \frac ae, \frac{\mu b^2e}{aq} \,\bigg|\,q \right).
\end{equation}

The biorthogonal partner $V_n^{\mathrm V}$ is obtained from
$U_n^{\mathrm V}$ by the parameter transformation
\begin{equation}
\label{eq:GMV_parameter_involution}
(a,b,d,e,\mu,N) \longmapsto \left( \frac{aq^{1-N}}{de}, b, \frac{q^{1-N}}{e}, \frac{q^{1-N}}{d}, \mu, N \right).
\end{equation}
The transformation \eqref{eq:GMV_parameter_involution} is involutive
and leaves $aq/d$, $aq/e$, and $\sigma$ unchanged.
Since the defining expression \eqref{eq:GM5U} depends on
$a,d,e$ only through these combinations, the two members of the pair
coincide, $V_n^{\mathrm{V}}( x^{\mathrm o})=U_n^{\mathrm{V}}( x^{\mathrm o})$.
Consequently, the biorthogonality relation for the fifth family
reduces to the orthogonality relation of the $q$-Racah polynomials.

\subsubsection{Duality relation}

For $0\le n,k\le N$, the GM-V duality relation
on the lattice \eqref{eq:AWlattice} is
\begin{equation}
\label{dualV}
\begin{aligned}
  U_n^{\mathrm{V}} \bigl(x^{\mathrm o}(z_k^{\mathrm o};\mu q^n); a,b,d,e,\mu q^n,N\bigr) &= U_k^{\mathrm{V}} \bigl(x^{\mathrm o}(z_n^{\mathrm o};\mu q^k); a,b,d,e,\mu q^k,N\bigr).
\end{aligned}
\end{equation}

\subsubsection{Orthogonality relation}
For $0\le n,m\le N$, the polynomials $U_n^{\mathrm{V}}$ satisfy
\begin{equation}
\label{eq:GM5orth}
\sum_{k=0}^{N} U_n^{\mathrm{V}}( x_k^{\mathrm o})\,U_m^{\mathrm{V}}( x_k^{\mathrm o})\,w_k^{\mathrm{V}} = h_n\,\delta_{nm},
\end{equation}
with weights
\begin{equation}
\label{eq:GM5weight}
w_k^{\mathrm{V}} = \frac{1-\mu b^2q^{2k}}{1-\mu b^2}\, \frac{(\mu b^2, aq/d, aq/e, q^{-N};q)_k} {(q,\mu b^2 d/a, \mu b^2 e/a, \mu b^2 q^{N+1};q)_k} \left(\frac{q}{\sigma}\right)^{\!k},
\end{equation}
and normalization constants
\begin{equation}
\label{eq:GM5norm}
h_n = \frac{(\mu b^2 q, \mu b^2 de/(a^2q);q)_N} {(\mu b^2 d/a, \mu b^2 e/a;q)_N}\, (\mu b^2)^n\, \frac{(q, \sigma q^N, \sigma d/(aq), \sigma e/(aq);q)_n} {(q^{-N}, aq/d, aq/e, \sigma;q)_n}\, \frac{1-\sigma q^{n-1}}{1-\sigma q^{2n-1}}.
\end{equation}

\subsection{The terminating ${}_{10}W_9$ functions and their limits}

The functions $U_n^J$ defined above arise as limits of
Wilson's terminating ${}_{10}W_9$ functions.
We use the parametrization and recurrence given in
\cite{gupta1998contiguous}.

For $N\ge1$, put
\begin{equation}
\label{eq:GM_10W9_parameters}
x^{\mathrm o}=\frac12\left( z^{\mathrm o}+\frac1{\mu z^{\mathrm o}}\right),\qquad f=aq^{N+1},\qquad s=\frac{a^2q^{2-N}}{\mu b^2de}.
\end{equation}
Thus $s=\sigma$, with $\sigma$ as in \eqref{eq:sigma_def}.
We use the notation
\begin{equation}
\label{eq:GM_10W9_notation}
{}_{10}W_9(a;r_1,\ldots,r_7;q,q) ={}_{10}\phi_9\!\left(
\begin{matrix}
  a,q\sqrt a,-q\sqrt a,r_1,\ldots,r_7\\
  \sqrt a,-\sqrt a,aq/r_1,\ldots,aq/r_7
\end{matrix};q,q\right).
\end{equation}
For $0\le n\le N$, define
\begin{equation}
\label{eq:GM_10W9_function}
\mathcal U_n( x^{\mathrm o})={}_{10}W_9\!\left( a;\frac{b}{z^{\mathrm o}},\mu b z^{\mathrm o},d,e,f,sq^{n-1},q^{-n};q,q\right).
\end{equation}
We assume that the denominator factors in
\eqref{eq:GM_10W9_function} and
\eqref{eq:GM_10W9_coefficients} are nonzero.
Let $(\rho_1,\ldots,\rho_5)=(b/ z^{\mathrm o},\mu b z^{\mathrm o},d,e,f)$ and set
\be
\label{eq:GM_10W9_coefficients}
\begin{aligned}
\mathcal A_n &=\frac{(1-sq^{n-1})(1-sq^{n-1}/a)} {(1-sq^{2n})(1-sq^{2n-1})(1-aq^{n+1})} \prod_{j=1}^{5}\left(1-\frac{aq^{n+1}}{\rho_j}\right),\\
\mathcal B_n &=\frac{q(1-q^n)(1-aq^n)} {(1-sq^{2n-1})(1-sq^{2n-2})(1-sq^{n-2}/a)} \prod_{j=1}^{5}\left(1-\frac{\rho_jsq^{n-2}}a\right),\\
\mathcal C_n &=\frac{sq^{2n-1}}a \frac{1-s/(aq^2)}{(1-aq^{n+1})(1-sq^{n-2}/a)} \prod_{j=1}^{5}(1-\rho_j).
\end{aligned}
\ee
For $1\le n\le N-1$, the functions
\eqref{eq:GM_10W9_function} satisfy the three-term recurrence relation
\begin{equation}
\label{eq:GM_10W9_rec}
\mathcal A_n(\mathcal U_{n+1}-\mathcal U_n) +\mathcal B_n(\mathcal U_{n-1}-\mathcal U_n) -\mathcal C_n\mathcal U_n=0.
\end{equation}
At $n=0$ the lower term is omitted, since $\mathcal B_0=0$.

The parameter substitutions in \eqref{eq:GM_10W9_parameter_paths}
give GM-I--IV, as detailed in Appendix~\ref{app:GM_recurrences}.
The $q$-Racah limit is obtained from the Wilson biorthogonal
functions \eqref{eq:GM_10W9_function} by applying
\begin{equation}
\label{eq:GMV_parameter_limit}
a\mapsto aq^{-M},\qquad d\mapsto dq^{-M},\qquad e\mapsto eq^{-M}
\end{equation}
and letting $M\to\infty$, with $b,\mu,N,x^{\mathrm o}$
and the degree $n$ fixed.

\section{Rational Heun operators}
\label{sec:rHAW}

The construction in Sections~\ref{sec:rHAW}--\ref{sec:bispectrality}
concerns the four rational families GM-I--IV. We first define
rational $q$-Heun operators, recall the rational Heun operator
$\WrH$, and obtain the operators $\Wq$ and $\WHAW$ in the
parametrizations used below. We then recall the classical condition
common to rational Heun operators on the $q$-linear and
Askey--Wilson grids. Sections~\ref{sec:rHq} and~\ref{sec:HAWrat}
apply this condition to $\Wq$ and $\WHAW$, respectively.

\subsection{Rational $q$-Heun operators}
\label{subsec:rHAW_def}

Let $z_n=z_0q^n$ for $n\ge0$. In the $q$-linear case, set
$x(z)= z$, and in the Askey--Wilson case, set $ x( z)= z+z^{-1}$.
Put $x_n= x(z_n)$ and assume that the points $x_n$ are distinct. We
consider rational functions of the form
\begin{equation}
\label{eq:Rnm}
R_n( x( z)) = a_{n,0} + \sum_{k=1}^{n}a_{n,k}\frac{ x( z)-x_0}{ x( z)-x_k} \in \operatorname{Span}\!\left\{ 1, \frac{ x( z)-x_0}{ x( z)- x_1},\ldots, \frac{ x( z)-x_0}{ x( z)-x_n} \right\},
\end{equation}
where $a_{n,0},a_{n,1},\ldots,a_{n,n}$ are arbitrary complex
numbers. Such a function is said to be of type $[n/n]$.

We use $z$, $x=x(z)$, and $x_n=x(z_n)$ for the operator coordinate,
the grid variable, and the pole sequence,
respectively. The difference operators act in $z$. The
Gupta--Masson coordinates are denoted by $x^{\mathrm o}$ and
$z^{\mathrm o}$, and their support points by $x_k^{\mathrm o}$.
The coordinate correspondences are specified by
\eqref{eq:varmap_qlin} and \eqref{eq:varmap_AW}.

With $\cT^{\pm} f( z)=f(q^{\pm 1} z)$ and $\cI$ the identity operator,
rational $q$-Heun operators are defined as $q$-difference operators
of order at most two, of the form
\be
\label{eq:Wgeneric}
W = A_{1}( z)\, \cT^{+} + A_2( z)\, \cT^{-} + A_0( z)\, \cI
\ee
whose action on the rational functions $R_{n}( x( z))$ is prescribed by
the following raising condition:
\begin{equation}
\label{eq:raising2}
W R_{n}( x( z)) = \tilde a_{n,0} + \sum_{k=1}^{n+1} \tilde a_{n,k}\frac{ x( z)-x_0}{ x( z)-x_k} \;\in\; \mathrm{Span}\!\left\{1, \frac{ x( z)-x_0}{ x( z)- x_1},\ldots,\frac{ x( z)-x_0}{ x( z)-x_{n+1}} \right\}.
\end{equation}
Condition \eqref{eq:raising2} requires $W$ to map rational
functions of type $[n/n]$ into functions of type $[n+1/n+1]$.

Once the ordered pole sequence has been fixed, the coefficients of
$W$ are determined by imposing the raising condition
\eqref{eq:raising2} on the constant function and on the first two
elementary rational functions. The resulting operators are then
checked directly on the whole rational basis, as in
\cite{tsujimoto2023rational,tsujimoto2026ruijsenaars,tsujimoto2026qlinear}.

\subsection{The rational Heun operator $\WrH$ on the Askey--Wilson grid}
\label{subsecwrh}

When the ordered pole sequence is chosen on an Askey--Wilson grid,
the resulting rational $q$-Heun operator is
\be
\label{eq:WrH}
\WrH = A_{1}^{\mathrm{rH}}( z)\, \cT^{+} + A_1^{\mathrm{rH}}(z^{-1})\, \cT^{-} + A_0^{\mathrm{rH}}( z)\, \cI.
\ee
We also use
$A_2^{\mathrm{rH}}( z):=A_1^{\mathrm{rH}}(z^{-1})$
for the reverse-shift coefficient. The remaining coefficients are
\begin{align}
\label{eq:A1rH}
A_{1}^{\mathrm{rH}} ( z) &= \dfrac{1}{q^{\frac12} z^2}\, \dfrac{q^{\frac12}\prod_{\ell=1}^8 \eps^{\frac12}_{\ell} - z} {1-q^{\frac32} z \prod_{\ell=1}^8 \eps^{\frac12}_{\ell}}\, \dfrac{\prod_{j=1}^8(1-q^{\frac12}\,\eps_j z)}{(1-z^2)(1-q z^2)} ,\\
\label{eq:A0rH}
A_0^{\mathrm{rH}}( z) &= c_{0}^{\mathrm{rH}} + c_{1}^{\mathrm{rH}}\left( z+\frac{1}{ z}\right) + c_{2}^{\mathrm{rH}}\left(z^2+\frac{1}{z^2}\right) \nonumber\\
&\quad +\frac{c_{4}^{\mathrm{rH}}}{(1-q^{-\frac12} z)(1-q^{-\frac12}z^{-1})} +\frac{c_{5}^{\mathrm{rH}}}{(1+q^{-\frac12} z)(1+q^{-\frac12}z^{-1})},
\end{align}
where $c_0^{\mathrm{rH}}$ is a free additive constant and
\begin{align}
\label{c11-c12}
c_{1}^{\mathrm{rH}} &= q^{\frac12} \prod_{\ell=1}^{8} \eps^{\frac12}_{\ell} \cdot \sum_{j=1}^{8} \left(\eps_j+\eps_j^{-1}\right), &c_{2}^{\mathrm{rH}} &= - (1+q) \prod_{\ell=1}^{8}\eps^{\frac12}_{\ell},\\
\label{c14-c15}
c_{4}^{\mathrm{rH}} &= -\dfrac{1}{2}\prod_{j=1}^{8}(1-\eps_j), &c_{5}^{\mathrm{rH}}&= \dfrac{1}{2}\prod_{j=1}^{8}(1+\eps_j).
\end{align}
For nonnegative integers $n$, the pole sequence
for $\WrH$ in \eqref{eq:WrH} is given by
\begin{equation}
\label{eq:WrH_grid}
x_n=\alpha q^n+\frac{1}{\alpha q^n}, \qquad \alpha=q^{\frac12} \prod_{\ell=1}^{8}\eps_\ell^{\frac12}.
\end{equation}
The operator $\WrH$ satisfies the raising property
\eqref{eq:raising2} on the basis
\be
\left\{ 1,\, \frac{x-x_0}{x-x_k} \ \bigg|\ k=1,2,\ldots \right\}
\ee
associated with \eqref{eq:WrH_grid}.

\subsection{The rational Heun operator $\Wq$ on the $q$-linear grid}
\label{subsec:RHOWq}

The rational Heun operator $\Wq$ on the $q$-linear grid was
constructed in \cite{tsujimoto2026qlinear} through the requirement
that it raise the rational type from $[n/n]$ to $[n+1/n+1]$ for
functions with prescribed poles on that grid. Under the parameter
and gauge identifications described there, $\Wq$ is identified with
Takemura's second degeneration $\mathcal A^{\langle2\rangle}$,
whereas $\WrH$ corresponds to the first degeneration
$\mathcal A^{\langle1\rangle}$. The degeneration from
$\mathcal A^{\langle1\rangle}$ to
$\mathcal A^{\langle2\rangle}$ was obtained in
\cite{takemura2017degenerations}.

We use the factorized coefficients of $\Wq$ in
Section~\ref{sec:rHq}. The next calculation gives the limit
from $\WrH$ to $\Wq$ in the present parameter normalization.
Starting from \eqref{eq:WrH}, apply the substitutions
\begin{equation}
\label{eq:qlin_limit_sub}
z\mapsto zt,\qquad \eps_i\mapsto(\eps_i t)^{-1}\quad(i=1,2,3), \qquad \eps_i\mapsto\eps_i t\quad(i=4,\ldots,8).
\end{equation}
Multiply the resulting operator by $t^{-3}$ and
let $t\to\infty$.
The coefficientwise limit gives
\begin{equation}
\label{eq:Wq_general}
\Wq = A_1^q( z)\cT^+ + A_2^q( z)\cT^- + A_0^q( z)\cI,
\end{equation}
where
\begin{align}
\label{eq:Aq1_general}
A_{1}^{q}( z) &=\rho\, \frac{ \bigl( z\, (\eps_1\eps_2\eps_3)^{\frac12}- q^{\frac12}\,(\eps_4\eps_5\eps_6\eps_7\eps_8)^{\frac12}\bigr) \prod_{j=1}^3(q^{\frac12} z-\eps_j)}{q^{\frac12}\, (\eps_1\eps_2\eps_3)^{\frac12}\, z^2},\\
\label{eq:Aq2_general}
A_{2}^{q}( z) &=\rho\, \frac{ (\eps_1\eps_2\eps_3)^{\frac12} \prod_{j=4}^8( z-q^{\frac12} \eps_j)} {z^2 \bigl( z\,(\eps_1\eps_2\eps_3)^{\frac12} - q^{\frac32}(\eps_4\eps_5\eps_6\eps_7\eps_8)^{\frac12}\bigr)},\\
\label{eq:Aq0_general}
A_{0}^{q}( z) &= c_0 + \rho\left( q^{\frac12} z\sum_{k=1}^8\eps_k -(1+q) z^2 + \frac{q^{\frac12}}{ z} \Bigl(\prod_{\ell=1}^{8}\eps_{\ell}^{\frac12}\Bigr)\sum_{k=1}^8\eps_k^{-1} -\frac{1+q}{z^{2}}\prod_{\ell=1}^8\eps_\ell^{\frac12} \right).
\end{align}
Here $c_0$ is an arbitrary additive constant, and $\rho$ is an overall normalization.
Applying the substitutions \eqref{eq:qlin_limit_sub} to the pole
sequence \eqref{eq:WrH_grid} and taking the limit in the rescaled
coordinate $t^{-1}x(zt)\to z$ gives, for $n\ge0$,
\begin{equation}
\label{eq:qlinear_grid_new}
x_n = q^{n+\frac12} (\eps_1\eps_2\eps_3)^{-\frac12} (\eps_4\eps_5\eps_6\eps_7\eps_8)^{\frac12}.
\end{equation}
Thus the limit recovers, in the present parametrization and
normalization, the rational Heun operator $\Wq$ constructed directly
on the $q$-linear grid in \cite{tsujimoto2026qlinear}.

\subsection{The Heun--Askey--Wilson operator $\WHAW$ on the
Askey--Wilson grid}
\label{subsec:HAWoperator}

The Heun--Askey--Wilson operator $\WHAW$ on the Askey--Wilson grid
was introduced in \cite{baseilhac2019heun} through the requirement
that it raise the degree of polynomials in $ x= z+z^{-1}$ by one.
Its relation to the one-particle Ruijsenaars--van Diejen operator
and its realization as a degeneration of the rational Heun operator
were subsequently described in \cite{tsujimoto2023rational}.
The substitutions \eqref{eq:HAW_limit_sub} give the coefficients
of $\WHAW$ in the normalization of \eqref{eq:WrH}.

Starting from \eqref{eq:WrH}, make the substitutions
\begin{equation}
\label{eq:HAW_limit_sub}
\eps_7\mapsto t^{-1}\eta_7, \qquad \eps_8\mapsto t^{-1}\eta_8,
\end{equation}
while keeping $ z,\eps_1,\ldots,\eps_6$ fixed, and let
$t\to\infty$. Substituting \eqref{eq:HAW_limit_sub} into
\eqref{eq:A1rH} and the reverse-shift coefficient gives
\begin{equation}
\label{eq:HAW_A1_limit}
A_1^{\mathrm{rH}}( z) \longrightarrow A_1( z) = \frac{Q( z)} { z(1-z^2)(1-qz^2)}, \qquad Q( z) = -q^{-1/2} \prod_{j=1}^{6}(1-q^{1/2}\eps_j z),
\end{equation}
and
\begin{equation}
\label{eq:HAW_A2_limit}
A_2^{\mathrm{rH}}( z) \longrightarrow A_1(z^{-1}).
\end{equation}

For the limiting diagonal coefficient, substituting
\eqref{eq:HAW_limit_sub} into \eqref{eq:A0rH} shows that the residues of
\be
A_0( z)+A_1( z)+A_1(z^{-1})
\ee
vanish at $ z=\pm1$ and $ z=\pm q^{\pm1/2}$. The sum
$A_0(z)+A_1(z)+A_1(z^{-1})$ is invariant under $ z\mapsto z^{-1}$ and has Laurent degree at most one.
It therefore has the form
\begin{equation}
\label{eq:HAW_diagonal_limit}
A_0( z)+A_1( z)+A_1(z^{-1}) = p_1( x), \qquad x= z+z^{-1}, \qquad \deg p_1\le1.
\end{equation}
Consequently, the limiting operator is
\begin{equation}
\label{eq:WHAW_form}
\WHAW = A_1( z)(\cT^+-\cI) + A_1(z^{-1})(\cT^--\cI) + p_1( x)\cI.
\end{equation}

The operator in \eqref{eq:WHAW_form} agrees with the
Heun--Askey--Wilson operator of \cite{baseilhac2019heun} in the
present parametrization. Its original characterization is based on
its degree-raising action on polynomials. In
Section~\ref{sec:HAWrat}, $\WHAW$ in \eqref{eq:WHAW_form} acts on
rational functions with prescribed poles on the Askey--Wilson grid.

\subsection{The classical subclass of rational Heun operators}
\label{subsec:classical}

The following definition applies to rational Heun operators on both
the $q$-linear and Askey--Wilson grids considered above.

In \cite{tsujimoto2023rational}, a distinguished subclass of rational
Heun operators, called \emph{classical}, was introduced. Such
operators preserve the rational type: they send rational functions of
type $[n/n]$ with poles at $ x_1,\ldots,x_n$ to rational functions of
the same type with poles at $x_2,\ldots,x_{n+1}$.

More precisely, let $R_n( x( z))$ be a rational function of type
$[n/n]$, given by \eqref{eq:Rnm}, with ordered poles at
$ x_1,\ldots,x_n$. For a general rational Heun operator, the action on
$R_n( x( z))$ is described by \eqref{eq:raising2}. By contrast, for a
classical rational Heun operator $\cW$ one imposes the condition that
the first pole $ x_1$ does not appear in the resulting expression:
\begin{align}
\label{eq:classical_def}
\cW R_n( x( z)) \;\in\; \mathrm{Span}\!\left\{1, \frac{ x( z)-x_0}{ x( z)-x_2},\ldots,\frac{ x( z)-x_0}{ x( z)-x_{n+1}} \right\}.
\end{align}
Thus $\cW$ preserves type $[n/n]$ while shifting the allowed
poles from $x_1,\ldots,x_n$ to $x_2,\ldots,x_{n+1}$.

Under \eqref{eq:classical_def}, $\cW$ maps rational functions of type
$[n/n]$ into a space spanned by $n+1$ functions. Expanding
$\psi$ in the rational basis, the equation $\cW\psi=0$ gives
$n+1$ linear conditions for its $n+1$ coefficients.
Following \cite{tsujimoto2023rational}, we consider generalized
eigenvalue problems (GEVPs)
\begin{equation}
\label{eq:GEVP_generic}
W_1\psi=\Lambda\,W_2\psi
\end{equation}
involving two classical rational Heun operators. The pair $(W_1,W_2)$ arises when a classical rational Heun
operator admits a linear splitting $\cW=W_1-\lambda W_2$.
In \cite{tsujimoto2023rational}, such a splitting was constructed
for the classical restriction $\cWrH$ on the Askey--Wilson grid.
The resulting GEVP has the Wilson
${}_{10}\phi_9$ biorthogonal rational functions as solutions
\cite{tsujimoto2023rational,crampe2026bispectral}.
For a fixed pole sequence, the classical condition
\eqref{eq:classical_def} is preserved under linear combinations
of operators.

The next two sections determine the classical restrictions $\cWq$
and $\cWHAW$, construct their linear splittings, and obtain the
four generalized eigenvalue problems solved in
Section~\ref{sec:solutions}.

\section{The classical rational Heun operator on the $q$-linear
grid and its splittings}
\label{sec:rHq}

For $J\in\{\mathrm I,\mathrm{II}\}$ and $r=1,2$, the operators
in the two splittings below have the form
\begin{equation}
\label{eq:qlin_pencil_members}
W_r^J=B_{r,1}^J(z)(\cT^+-\cI) +B_{r,2}^J(z)(\cT^--\cI) +B_{r,0}^J\cI.
\end{equation}

\subsection{The classical restriction $\cWq$}
\label{subsec:rHq_classical}

\subsubsection*{Setup}

The classical condition \eqref{eq:classical_def} requires that
$\cWq$ send every rational
function of type $[n/n]$ with poles at $ x_1,\ldots,x_n$ to a rational
function of the same type with poles at $x_2,\ldots,x_{n+1}$ and no
pole at $ x_1$.

Set
\be
B_1( z):=A_1^q( z), \qquad B_2( z):=A_2^q( z), \qquad B_0( z):=A_0^q( z)+A_1^q( z)+A_2^q( z).
\ee
Then
\begin{equation}
\label{eq:Wq_TmI}
\Wq = B_1( z)(\cT^+-\cI) + B_2( z)(\cT^--\cI) + B_0( z)\cI.
\end{equation}
Since $\Wq 1=B_0( z)$, the classical condition for $n=0$ requires
$B_0( z)$ to be constant. We denote this constant by $B_0$. The
formulas \eqref{eq:Aq1_general}--\eqref{eq:Aq0_general} show that
$A_0^q$ and $A_1^q$ are regular at $ x_1$, whereas $A_2^q$ may have a
simple pole there. The parameter specialization must therefore make
the possible pole of $B_2=A_2^q$ removable before $B_2( x_1)$ is
evaluated.

\subsubsection*{Locating the poles produced by the action of $\Wq$
on $R_1$}

Consider
\begin{equation}
R_1( z)=\frac{ z-x_0}{ z- x_1}.
\end{equation}
Substitution into \eqref{eq:Wq_TmI} gives
\begin{equation}
\Wq R_1 = B_1( z)R_1(q z) + B_2( z)R_1( z/q) + \bigl(B_0-B_1( z)-B_2( z)\bigr)R_1( z).
\end{equation}
The function $R_1(q z)$ has a pole at $ z=x_0$, since $qx_0= x_1$;
$R_1( z/q)$ has a pole at $ z=x_2$, since $x_2/q= x_1$; and $R_1( z)$
has a pole at $ z= x_1$. The zero
$B_1(x_0)=A_1^q(x_0)=0$, obtained from
\eqref{eq:Aq1_general} and \eqref{eq:qlinear_grid_new}, cancels the
pole at $x_0$, while the pole at $x_2$ is allowed. Thus the only
forbidden grid pole is at $ x_1$.

\subsubsection*{The residue condition at $ x_1$}

The residue at $ x_1$ is
\begin{equation}
\label{eq:res_x1_Wq}
\Res_{ z= x_1}\bigl[\Wq R_1\bigr] = \bigl(B_0-B_1( x_1)-B_2( x_1)\bigr) \Res_{ z= x_1}[R_1].
\end{equation}
Since $\Res_{ z= x_1}[R_1]\ne0$, cancellation of this pole is equivalent
to
\begin{equation}
\label{eq:classical_cond_Wq}
B_0=B_1( x_1)+B_2( x_1).
\end{equation}
For a general $R_n$ of the form \eqref{eq:Rnm}, one has
\begin{equation}
\label{eq:res_x1_Wq_general}
\begin{aligned}
  \Res_{ z= x_1}\bigl[\Wq R_n\bigr] &= \frac{B_1( x_1)}q\,\Res_{w=x_2}R_n(w)\\
  &\quad+ \bigl(B_0-B_1( x_1)-B_2( x_1)\bigr) \Res_{ z= x_1}[R_n], \qquad n\ge1.
\end{aligned}
\end{equation}

For $n\ge2$, the residues at $x_1$ and $x_2$ can be prescribed
independently by varying $a_{n,1}$ and $a_{n,2}$ in
\eqref{eq:Rnm}, with the pole sequence fixed. Hence the pole at
$x_1$ vanishes for every $R_n$ only if
\begin{equation}
B_1( x_1)=0, \qquad B_0=B_2( x_1).
\end{equation}

\subsubsection*{Parameter restrictions and pole cancellation}

Since $x_1=qx_0\ne x_0$, the condition $B_1(x_1)=0$ in
\eqref{eq:Aq1_general} requires $q^{1/2}x_1=\eps_i$ for some
$i\in\{1,2,3\}$. By symmetry in $\eps_1,\eps_2,\eps_3$,
take $i=1$. The pole sequence is then
\begin{equation}
\label{eq:first_pole_classical}
x_1=q^{-1/2}\eps_1, \qquad x_k=q^{k-3/2}\eps_1, \qquad k=0,1,2,\ldots .
\end{equation}
Then $B_1( x_1)=0$, and \eqref{eq:classical_cond_Wq} reduces to
\begin{equation}
\label{eq:classical_cond_Wq_simple}
B_0=B_2( x_1).
\end{equation}

The pole sequence \eqref{eq:qlinear_grid_new} agrees with
\eqref{eq:first_pole_classical} precisely when
\begin{equation}
\label{eq:qlinear_grid_compatibility}
\eps_4\eps_5\eps_6\eps_7\eps_8 ={\eps_1^3\eps_2\eps_3}/{q^4},
\end{equation}
with the square roots chosen consistently. By \eqref{eq:Aq2_general},
the pole of $B_2=A_2^q$ at $z=x_1$ is removable if and only if
$x_1=q^{1/2}\eps_j$ for some $j\in\{4,\ldots,8\}$.
By symmetry in $\eps_4,\ldots,\eps_8$, take $j=7$, giving
\begin{equation}
\label{eq:qlinear_coefficient_pole_removal}
\eps_7={\eps_1}/{q},
\end{equation}
because the numerator of $A_2^q$ then contains the factor
\be
z-q^{1/2}\eps_7= z- x_1.
\ee
Substituting \eqref{eq:qlinear_coefficient_pole_removal} into
\eqref{eq:qlinear_grid_compatibility} gives
\begin{equation}
\label{eq:qlinear_eps8_specialization}
\eps_8 = \frac{\eps_1^2\eps_2\eps_3} {q^3\eps_4\eps_5\eps_6}.
\end{equation}

The operator is defined up to a common nonzero scalar multiple. We fix
this freedom by choosing
\begin{equation}
\label{eq:qlinear_rho_normalization}
\rho=q^2\eps_4\eps_5\eps_6,
\end{equation}
which gives the normalization used in
\cite{tsujimoto2026qlinear}. After
\eqref{eq:qlinear_coefficient_pole_removal} and
\eqref{eq:qlinear_eps8_specialization} have been imposed and the
factor $ z- x_1$ has been cancelled, $B_0( z)$ is constant.
Equation~\eqref{eq:classical_cond_Wq_simple} then determines $c_0$.

\subsubsection*{Propagation to all $n$}

After \eqref{eq:qlinear_coefficient_pole_removal} and
\eqref{eq:qlinear_eps8_specialization}, $B_2$ is regular at $x_1$
and $B_0(z)$ is constant. The conditions
\eqref{eq:first_pole_classical} and
\eqref{eq:classical_cond_Wq_simple} make both coefficients in
\eqref{eq:res_x1_Wq_general} vanish. Together with the raising
property \eqref{eq:raising2}, these conditions imply
\eqref{eq:classical_def} for every $n\ge0$.

\subsubsection*{The classical operator}

Under these restrictions, the classical rational Heun operator on the
$q$-linear grid has the form
\begin{equation}
\label{eq:CHq}
\cWq = B_1( z)\,(\cT^{+}-\cI) + B_2( z)\,(\cT^{-}-\cI) + B_0\,\cI,
\end{equation}
where, in terms of the six free parameters
$\eps_1,\dots,\eps_6$,
\begin{align}
\label{def:classical_B1}
B_1( z) &= \frac{\eps_4\eps_5\eps_6\, (q^{\frac32} z -\eps_1) (q^{\frac12} z - \eps_1) (q^{\frac12} z - \eps_2) (q^{\frac12} z - \eps_3) }{z^2},\\[4pt]
\label{def:classical_B2}
B_2( z) &= \frac{ (q^{\frac52} z\,\eps_4\eps_5\eps_6-\eps_1^2\eps_2\eps_3) ( z-q^{\frac12}\eps_4) ( z-q^{\frac12}\eps_5) ( z-q^{\frac12}\eps_6) }{q^{\frac12}\, z^2 },\\[4pt]
\label{def:classical_B0}
B_0 &= \frac{ (q^2\eps_4\eps_5\eps_6-\eps_1\eps_2\eps_3) (\eps_1-q\eps_4) (\eps_1-q\eps_5) (\eps_1-q\eps_6) }{q\,\eps_1}.
\end{align}
The associated pole sequence is given, for nonnegative integers $n$, by
\begin{equation}
\label{eq:grid_Wq}
x_n = q^{n-\frac32}\eps_1.
\end{equation}
The operator $\cWq$ in \eqref{eq:CHq} maps rational functions of
type $[n/n]$ into functions of type $[n/n]$ with poles shifted along
the $q$-linear grid \eqref{eq:grid_Wq}.

Substituting $ x_1=q^{-1/2}\eps_1$ into
\eqref{def:classical_B1} gives $B_1( x_1)=0$, while substitution into
\eqref{def:classical_B2} gives
$B_2( x_1)=B_0$ with $B_0$ from
\eqref{def:classical_B0}. Hence the two classicality conditions are
verified directly.

The operator $\cWq$ is symmetric under the exchange
$\eps_2\leftrightarrow\eps_3$ and under permutations of
$(\eps_4,\eps_5,\eps_6)$. 
These symmetries give equivalent coefficient formulas for the splittings below.

\subsection{First splitting and first GEVP}
\label{subsec:rHq_split1}

With the pole sequence \eqref{eq:grid_Wq} fixed, the coefficients
\eqref{def:classical_B1}--\eqref{def:classical_B0}, divided by
$\eps_3$, are affine in $\eps_3^{-1}$.
Separating the constant and $\eps_3^{-1}$ terms and restoring
the common factor $\eps_3$ gives the first splitting
\begin{equation}
\label{eq:first_split}
\cWq = W_{1}^{\mathrm I} - \frac{q^{2}}{\eps_{1} \eps_{3}} \,W_{2}^{\mathrm I},
\end{equation}
where the coefficients in \eqref{eq:qlin_pencil_members} for $J=\mathrm I$ are
\begin{align}
\label{def:B11_I}
B_{1,1}^{\mathrm{I}}( z) &= \frac{\eps_{3} \eps_{4} \eps_{5} \eps_{6} \left(\eps_{1} - q^{\frac12} z\right) \left(\eps_{1} - q^{\frac32} z\right) \left(\eps_{2} - q^{\frac12} z \right)}{z^{2}},\\[4pt]
\label{def:B12_I}
B_{1,2}^{\mathrm{I}}( z) &= \frac{\eps_1^{2}\eps_{2} \eps_{3} \left(q^{\frac12} \eps_{4}- z \right) \left(q^{\frac12} \eps_{5}- z \right) \left(q^{\frac12} \eps_{6}- z \right) }{q^{\frac12} \,z^{2}},\\[4pt]
\label{def:B10_I}
B_{1,0}^{\mathrm{I}} &= \frac{ \eps_{2} \eps_{3} \left(q \eps_{4}-\eps_{1}\right) \left(q \eps_{5}-\eps_{1}\right) \left(q \eps_{6}-\eps_{1}\right)}{q},
\end{align}
and
\begin{align}
\label{def:B21_I}
B_{2,1}^{\mathrm{I}}( z) &= \frac{\eps_1 z}{q^{\frac32}}\,B_{1,1}^{\mathrm{I}}( z) = \frac{\eps_1\eps_{3} \eps_{4} \eps_{5} \eps_{6} \left(\eps_{1} - q^{\frac12} z\right) \left(\eps_{1} - q^{\frac32} z\right) \left(\eps_{2} - q^{\frac12} z \right)}{q^{\frac32}\, z},\\[4pt]
\label{def:B22_I}
B_{2,2}^{\mathrm{I}}( z) &= \frac{\eps_4\eps_5\eps_6\,q^{\frac12} z}{\eps_1\eps_2}\,B_{1,2}^{\mathrm{I}}( z) = \frac{\eps_1\eps_{3} \eps_{4} \eps_{5} \eps_{6} \left(q^{\frac12} \eps_{4}- z \right) \left(q^{\frac12} \eps_{5}- z \right) \left(q^{\frac12} \eps_{6}- z \right)}{ z},\\[4pt]
\label{def:B20_I}
B_{2,0}^{\mathrm{I}} &= \frac{\eps_4\eps_5\eps_6}{\eps_2}\,B_{1,0}^{\mathrm{I}} = \frac{\eps_{3}\eps_4\eps_5\eps_6 \left(q \eps_{4}-\eps_{1}\right) \left(q \eps_{5}-\eps_{1}\right) \left(q \eps_{6}-\eps_{1}\right)}{q}.
\end{align}
Substituting the coefficient formulas for $\cWq$,
$W_1^{\mathrm I}$, and $W_2^{\mathrm I}$
gives, for $i=0,1,2$,
\begin{equation}
B_i=B_{1,i}^{\mathrm I} -\frac{q^2}{\eps_1\eps_3}B_{2,i}^{\mathrm I},
\end{equation}
which proves \eqref{eq:first_split} coefficient by coefficient.

For $r=1,2$, evaluating the coefficients at
$x_0=q^{-3/2}\eps_1$ and $x_1=q^{-1/2}\eps_1$ gives
\begin{equation}
B_{r,1}^{\mathrm I}(x_0)=B_{r,1}^{\mathrm I}(x_1)=0,\qquad B_{r,2}^{\mathrm I}(x_1)=B_{r,0}^{\mathrm I}.
\end{equation}
Both members are classical on the grid \eqref{eq:grid_Wq} by the
linearity of \eqref{eq:classical_def} used in the construction.
Both operators contain the common overall factor
$\eps_3$; after this factor is removed from the GEVP, $\eps_3$ remains
only in the splitting constant $q^2/(\eps_1\eps_3)$.

The associated GEVP is
\begin{equation}
\label{eq:GEVP_linear}
W_{1}^{\mathrm{I}}\,\phi_n^{\mathrm{I}}( z) = \Lambda_n^{\mathrm{I}}\,W_{2}^{\mathrm{I}}\,\phi_n^{\mathrm{I}}( z),
\end{equation}
whose solution is the GM-I family presented in
Section~\ref{sec:solutions}.

\subsection{Second splitting and second GEVP}
\label{subsec:rHq_split2}

With the pole sequence \eqref{eq:grid_Wq} fixed, the coefficients
of $\cWq/\eps_6$ are affine in
$q^2\eps_6/\eps_1+\eps_1\eps_2\eps_3/(q\eps_4\eps_5\eps_6)$.
Separating this dependence and restoring the common factor
$\eps_6$ gives the second splitting
\begin{equation}
\label{eq:second_split}
\cWq = W_{1}^{\mathrm{II}} - \frac{q^{3} \eps_{4} \eps_{5} \eps_{6}^{2}+\eps_{1}^{2} \eps_{2} \eps_{3}} {q\, \eps_{1} \eps_{4} \eps_{5} \eps_{6}} \,W_{2}^{\mathrm{II}}.
\end{equation}
The coefficients in \eqref{eq:qlin_pencil_members} for $J=\mathrm{II}$ are
\begin{align}
\label{def:B11_II}
B_{1,1}^{\mathrm{II}}( z) &= \frac{\eps_{4} \eps_{5} \eps_{6}\left(q^{\frac12} z -\eps_{1}\right) \left(q^{\frac32} z -\eps_{1}\right) \left(q^{\frac12} z -\eps_{2}\right) \left(q^{\frac12} z -\eps_{3}\right) }{z^{2}}\;=\;B_1( z),\\[4pt]
\label{def:B12_II}
B_{1,2}^{\mathrm{II}}( z) &= \frac{\eps_{6}\left(q^{\frac12} \eps_{4}- z \right) \left(q^{\frac12} \eps_{5}- z \right) \left(q^2 z^{2} \eps_{4} \eps_{5}+\eps_{1}^{2} \eps_{2} \eps_{3}\right) }{z^{2}},\\[4pt]
\label{def:B10_II}
B_{1,0}^{\mathrm{II}} &= \eps_{6}\left(q \eps_{4} \eps_{5}+\eps_{2} \eps_{3}\right) \left(q \eps_{4}-\eps_{1}\right) \left(q \eps_{5}-\eps_{1}\right),
\end{align}
and
\begin{align}
\label{def:B22_II}
B_{2,2}^{\mathrm{II}}( z) &= \frac{q^{\frac12}\,\eps_{1} \eps_{4} \eps_{5}\eps_6\left(q^{\frac12} \eps_{4}- z \right) \left(q^{\frac12} \eps_{5}- z \right)}{ z},\\[4pt]
\label{def:B20_II}
B_{2,0}^{\mathrm{II}} &= \eps_{4} \eps_{5}\eps_6\left(q \eps_{4}-\eps_{1}\right) \left(q \eps_{5}-\eps_{1}\right).
\end{align}
The forward-shift coefficient of $\cWq/\eps_6$ is independent of
$\eps_6$, so $B_{2,1}^{\mathrm{II}}=0$ and $W_2^{\mathrm{II}}$
is first order. Substituting \eqref{def:classical_B1}--\eqref{def:classical_B0}
and \eqref{def:B11_II}--\eqref{def:B20_II} into
\eqref{eq:second_split} verifies the identity coefficient by coefficient.
For $r=1,2$, the coefficients satisfy
\begin{equation}
B_{r,1}^{\mathrm{II}}(x_0)=B_{r,1}^{\mathrm{II}}(x_1)=0,\qquad B_{r,2}^{\mathrm{II}}(x_1)=B_{r,0}^{\mathrm{II}}.
\end{equation}
Both members are classical on the grid \eqref{eq:grid_Wq} by the
linearity of \eqref{eq:classical_def} used in the construction.
For $W_2^{\mathrm{II}}$, the pole at $x_1$ cancels because
$B_{2,0}^{\mathrm{II}}=B_{2,2}^{\mathrm{II}}(x_1)$.
For $R_n$ in \eqref{eq:Rnm}, the difference $R_n(z/q)-R_n(z)$
is $O(z)$ at zero and $O(z^{-1})$ at infinity, while
$B_{2,2}^{\mathrm{II}}(z)$ is $O(z^{-1})$ and $O(z)$, respectively.
Thus the image is regular at zero, bounded at infinity, and has
poles only at $x_2,\ldots,x_{n+1}$.
Both operators contain the common overall factor $\eps_6$, which
can be removed from the GEVP, while $\eps_6$ remains in the
splitting constant \eqref{eq:second_split}.
Note that
\be
\frac{q^{3} \eps_{4} \eps_{5} \eps_{6}^{2}+\eps_{1}^{2} \eps_{2} \eps_{3}} {q \,\eps_{1} \eps_{4} \eps_{5} \eps_{6}} = \frac{q^{2}\eps_6}{\eps_1} + \frac{\eps_1\eps_2\eps_3}{q\,\eps_4\eps_5\eps_6}.
\ee
Thus the splitting constant is the sum of one term proportional to
$\eps_6$ and one proportional to $\eps_6^{-1}$, in contrast with the
single-term constant $q^2/(\eps_1\eps_3)$ of the first splitting.
The associated GEVP is
\begin{equation}
\label{eq:GEVP_quadratic}
W_{1}^{\mathrm{II}}\,\phi_n^{\mathrm{II}}( z) = \Lambda_n^{\mathrm{II}}\,W_{2}^{\mathrm{II}}\,\phi_n^{\mathrm{II}}( z),
\end{equation}
whose solutions are the GM-II functions, with eigenvalues involving both $q^n$ and $q^{-n}$, as shown in Section~\ref{sec:solutions}.

The two splittings are distinct: $W_2^{\mathrm{II}}$ has no
$(\cT^+-\cI)$ term, whereas $W_2^{\mathrm I}$ does.

\section{The classical Heun--Askey--Wilson operator and its splittings}
\label{sec:HAWrat}

The same classical condition \eqref{eq:classical_def} is applied to $\WHAW$,
regarded here as an operator on rational functions with prescribed poles
on the Askey--Wilson grid.

For $J\in\{\mathrm{III},\mathrm{IV}\}$ and $r=1,2$, the operators
in the two splittings below have the form
\begin{equation}
\label{eq:AW_pencil_members}
W_r^J=B_r^J(z)(\cT^+-\cI) +B_r^J(z^{-1})(\cT^--\cI)+B_{r,0}^J\cI.
\end{equation}

\subsection{The classical restriction $\cWHAW$}
\label{subsec:HAWrat_classical}

\subsubsection*{Setup}

Set $B_1(z):=A_1(z)$ and $B_0(z):=p_1(x(z))$ in
\eqref{eq:WHAW_form}.
Since $\WHAW 1=B_0( z)$, the classical condition for $n=0$ requires
$B_0( z)$ to be constant. We denote this constant by $B_0$.
Then \eqref{eq:WHAW_form} reduces to
\begin{equation}
\label{eq:WHAW_TmI}
\WHAW = B_1( z)(\cT^+-\cI) + B_1(z^{-1})(\cT^--\cI) + B_0\cI,
\end{equation}
where $B_1( z)=Q( z)/\bigl( z(1-z^2)(1-qz^2)\bigr)$,
$\deg Q\le6$, and $B_0\in\mathbb C$.

Let $x_k=z_k+z_k^{-1}$, where $z_k=z_0q^k$. The rational functions
of type $[n/n]$ are spanned by $1$ and
$( x( z)-x_0)/( x( z)-x_k)$, $1\le k\le n$. In particular,
\begin{equation}
\label{eq:R1_HAW}
R_1( z) = \frac{ x( z)-x_0}{ x( z)- x_1} = \frac{q( z-z_0)(z_0 z-1)} {( z-qz_0)(qz_0 z-1)}
\end{equation}
has simple poles at
$ z= z_1=qz_0$ and $ z=z_1^{-1}=(qz_0)^{-1}$, the two preimages of
$ x_1$ under $ x( z)= z+z^{-1}$.

\subsubsection*{Locating the poles produced by the action of
$\WHAW$ on $R_1$}

Substitution into \eqref{eq:WHAW_TmI} gives
\begin{equation}
\WHAW R_1 = B_1( z)R_1(q z) + B_1(z^{-1})R_1( z/q) + \bigl(B_0-B_1( z)-B_1(z^{-1})\bigr)R_1( z).
\end{equation}
The function $R_1(q z)$ has poles at $ z=z_0$ and
$ z=z_2^{-1}=(q^2z_0)^{-1}$, whereas $R_1( z/q)$ has poles at
$ z=z_2=q^2z_0$ and $ z=z_0^{-1}$. The poles at
$z_2,z_2^{-1}$ correspond to the admissible point $x_2$. The poles at
$z_0,z_0^{-1}$ correspond to $x_0$ and must be cancelled by zeros of
the shift coefficient. The unshifted function $R_1( z)$ has poles at
$ z_1,z_1^{-1}$, which give the remaining classical condition.

\subsubsection*{The residue condition at $ z_1$ and $z_1^{-1}$}

The shifted functions $R_1(q z)$ and $R_1( z/q)$ are regular at
$ z= z_1$. Hence
\begin{equation}
\label{eq:res_z1_HAW}
\Res_{ z= z_1}\bigl[\WHAW R_1\bigr] = \bigl(B_0-B_1( z_1)-B_1(z_1^{-1})\bigr) \Res_{ z= z_1}[R_1].
\end{equation}
The inversion symmetry $ z\mapsto z^{-1}$ gives
\begin{equation}
\label{eq:res_z1inv_HAW}
\Res_{ z=z_1^{-1}}[\WHAW R_1] = \bigl(B_0-B_1( z_1)-B_1(z_1^{-1})\bigr) \Res_{ z=z_1^{-1}}[R_1].
\end{equation}
Equations \eqref{eq:res_z1_HAW}--\eqref{eq:res_z1inv_HAW} show that cancellation of both poles of
$\WHAW R_1$ above $x_1$ is equivalent to
\begin{equation}
\label{eq:classical_HAW}
B_0=B_1(z_1)+B_1(z_1^{-1}).
\end{equation}
For $n\ge2$, substitution of \eqref{eq:Rnm} into
\eqref{eq:WHAW_TmI} gives
\begin{equation}
\label{eq:res_z1_HAW_general}
\begin{aligned}
  \Res_{z=z_1}[\WHAW R_n] &=\frac{B_1(z_1)}q\Res_{w=z_2}R_n(w)\\
  &\quad+\bigl(B_0-B_1(z_1)-B_1(z_1^{-1})\bigr) \Res_{z=z_1}R_n(z).
\end{aligned}
\end{equation}
For fixed pole positions, the two residues can be prescribed
independently by varying $a_{n,1}$ and $a_{n,2}$ in
\eqref{eq:Rnm}. Together with cancellation at $z_0$ and
inversion symmetry, this gives the conditions
\begin{equation}
\label{eq:HAW_classical_conditions}
B_1(z_0)=0,\qquad B_1(z_1)=0,\qquad B_0=B_1(z_1^{-1}).
\end{equation}

\subsubsection*{Parameter restrictions and pole cancellation}

We impose the required zeros of $B_1(z)$ at $z_0$ and $z_1$
by choosing the coefficient polynomial $Q(z)$ in the form
\begin{equation}
\label{eq:Q_HAW_cl}
Q( z) = (1- z\eps_1q) (1- z\eps_1) (1- z\eps_2) (1- z\eps_3) (1- z\eps_4) (1- z\eps_5).
\end{equation}
Set $z_0=(\eps_1q)^{-1}$, so that
$z_1=q z_0=\eps_1^{-1}$ and
\begin{equation}
\label{eq:AWgrid_class}
z_k=\frac{q^{k-1}}{\eps_1}, \qquad x_k=z_k+z_k^{-1}, \qquad k=0,1,2,\ldots .
\end{equation}
The factor $1- z\eps_1q$ gives $B_1(z_0)=0$ and cancels the forbidden
pole at $x_0$. The factor $1- z\eps_1$ gives $B_1(z_1)=0$ and removes,
for the higher basis elements, the contribution shifted from $x_2$
to $x_1$. Equation~\eqref{eq:classical_HAW} therefore reduces to
\begin{equation}
\label{eq:lambda_cl_simple}
B_0 = B_1(z_1^{-1}) = B_1(\eps_1) = \frac{ (1-\eps_1\eps_2) (1-\eps_1\eps_3) (1-\eps_1\eps_4) (1-\eps_1\eps_5) }{\eps_1}.
\end{equation}
In the last equality, the factors
$1-q\eps_1^2$ and $1-\eps_1^2$ in $Q(\eps_1)$ cancel the
corresponding factors in the denominator of $B_1(\eps_1)$.

\subsubsection*{Propagation to all $n$}

Equations \eqref{eq:Q_HAW_cl} and
\eqref{eq:lambda_cl_simple} satisfy
\eqref{eq:HAW_classical_conditions} and remove the poles above
$x_0$ and $x_1$ for every $R_n$ in \eqref{eq:Rnm}.
The possible poles at $z=\pm1$ and $z=\pm q^{\pm1/2}$ are
removable in the action on functions of $x=z+z^{-1}$.
The image is bounded at infinity and has poles only at
$x_2,\ldots,x_{n+1}$, so it satisfies \eqref{eq:classical_def}.

\subsubsection*{The classical operator}
Collecting the above, the classical Heun--Askey--Wilson operator is
\begin{equation}
\label{eq:HAWcl}
\cWHAW = B_1( z)\,(\cT^{+}-\cI)+B_1(z^{-1})\,(\cT^{-}-\cI)+B_{0}\,\cI,
\end{equation}
where
\begin{align}
\label{eq:B1_HAW_final}
B_1( z) &=\frac{ (1 - z\eps_1 q) (1 - z\eps_1) (1 - z\eps_2) (1 - z\eps_3) (1 - z\eps_4) (1 - z\eps_5) }{ z(1-z^2)(1-qz^2)},\\[4pt]
\label{eq:B00_HAW_final}
B_{0} &= \frac{ (1 - \eps_1\eps_2) (1 - \eps_1\eps_3) (1 - \eps_1\eps_4) (1 - \eps_1\eps_5) }{\eps_1},
\end{align}
and the associated Askey--Wilson grid is given by
\eqref{eq:AWgrid_class}.

\subsection{First splitting and third GEVP}
\label{subsec:HAWrat_split1}

With the pole sequence \eqref{eq:AWgrid_class} fixed, the coefficients
\eqref{eq:B1_HAW_final}--\eqref{eq:B00_HAW_final} of
$\cWHAW$ are affine in $\eps_5$.
Separating the constant and $\eps_5$ terms gives the first splitting
\begin{equation}
\label{eq:split_GMIII}
\cWHAW = W_1^{\mathrm{III}} - \eps_5\, W_2^{\mathrm{III}},
\end{equation}
where the coefficients in \eqref{eq:AW_pencil_members} for $J=\mathrm{III}$ are
\begin{align}
\label{eq:B2III}
B^{\mathrm{III}}_2( z) &= \frac{ \left(1 - z \eps_{1} q\right) \left(1 - z \eps_{1}\right) \left(1 - z \eps_{2}\right) \left(1 - z \eps_{3}\right) \left(1 - z \eps_{4}\right) }{ \left(1-z^{2}\right)\left(1-qz^{2}\right)},\\
B^{\mathrm{III}}_{2,0} &= \left(1-\eps_{1} \eps_{2}\right) \left(1-\eps_{1} \eps_{3}\right) \left(1-\eps_{1} \eps_{4}\right),
\end{align}
and
\begin{align}
\label{eq:B1III}
B^{\mathrm{III}}_1( z) = \frac1 z\, B^{\mathrm{III}}_2( z), \qquad B^{\mathrm{III}}_{1,0} = \frac{1}{\eps_1}\, B^{\mathrm{III}}_{2,0}.
\end{align}
The following identities verify the splitting
\eqref{eq:split_GMIII}:
\be
B_1^{\mathrm{III}}( z)-\eps_5B_2^{\mathrm{III}}( z) = B_2^{\mathrm{III}}( z)\,\frac{1-\eps_5 z}{ z} = B_1( z), \quad B_{1,0}^{\mathrm{III}}-\eps_5B_{2,0}^{\mathrm{III}} = B_{2,0}^{\mathrm{III}}\,\frac{1-\eps_1\eps_5}{\eps_1} = B_0 .
\ee
For $r=1,2$, the coefficients satisfy
\be
B_r^{\mathrm{III}}(z_0)=0,\qquad B_r^{\mathrm{III}}(z_1)=0,\qquad B_{r,0}^{\mathrm{III}}=B_r^{\mathrm{III}}(z_1^{-1}).
\ee
Thus both operators satisfy
\eqref{eq:HAW_classical_conditions} and are classical
on the grid \eqref{eq:AWgrid_class}.
The pencil $(W_1^{\mathrm{III}},W_2^{\mathrm{III}})$ does not involve
$\eps_5$, which enters only through the splitting constant.
The associated GEVP
\begin{equation}
\label{eq:GEVP_GMIII}
W_{1}^{\mathrm{III}}\,\psi_n^{\mathrm{III}}( z) = \Lambda_n^{\mathrm{III}}\,W_{2}^{\mathrm{III}}\,\psi_n^{\mathrm{III}}( z)
\end{equation}
is solved in Section~\ref{sec:solutions}. Its solutions are the
GM-III functions, with eigenvalues proportional to $q^n$.

\subsection{Second splitting and fourth GEVP}
\label{subsec:HAWrat_split2}

With $\eps_4\eps_5$ and the pole sequence \eqref{eq:AWgrid_class}
fixed, the coefficients \eqref{eq:B1_HAW_final}--\eqref{eq:B00_HAW_final}
of $\cWHAW$ are affine in $\eps_4+\eps_5$.
Separating the constant and $\eps_4+\eps_5$ terms gives the
second splitting
\begin{equation}
\label{eq:split_GMIV}
\cWHAW = W_1^{\mathrm{IV}} - (\eps_4 + \eps_5) \,W_2^{\mathrm{IV}}.
\end{equation}
The coefficients in \eqref{eq:AW_pencil_members} for $J=\mathrm{IV}$ are
\begin{align}
\label{eq:B2IV}
B^{\mathrm{IV}}_2( z) &= \frac{ \left(1 - z \eps_{1} q\right) \left(1 - z \eps_{1}\right) \left(1 - z \eps_{2}\right) \left(1 - z \eps_{3}\right)} { \left(1-z^{2}\right) \left(1-q z^{2}\right)}, \qquad B^{\mathrm{IV}}_{2,0} = \left(1 - \eps_{1} \eps_{2}\right) \left(1 - \eps_{1} \eps_{3}\right),
\end{align}
and
\begin{align}
\label{eq:B1IV}
B^{\mathrm{IV}}_1( z) = \left(\frac{1}{z}+ z\,\eps_{4} \eps_{5}\right) B^{\mathrm{IV}}_{2}( z), \qquad B^{\mathrm{IV}}_{1,0} = \left(\frac{1}{\eps_{1}}+\eps_{1}\eps_{4} \eps_{5}\right) B^{\mathrm{IV}}_{2,0}.
\end{align}
The verification of \eqref{eq:split_GMIV} is again elementary:
\be
\frac{1}{z}+ z\eps_4\eps_5-\eps_4-\eps_5 = \frac{(1-\eps_4 z)(1-\eps_5 z)}{ z}, \quad \frac1{\eps_1}+\eps_1\eps_4\eps_5-\eps_4-\eps_5 = \frac{(1-\eps_1\eps_4)(1-\eps_1\eps_5)}{\eps_1}.
\ee
For $r=1,2$, the coefficients satisfy
\begin{equation}
B_r^{\mathrm{IV}}(z_0)=0,\qquad B_r^{\mathrm{IV}}(z_1)=0,\qquad B_{r,0}^{\mathrm{IV}}=B_r^{\mathrm{IV}}(z_1^{-1}).
\end{equation}
Thus both operators satisfy
\eqref{eq:HAW_classical_conditions} and are classical
on the grid \eqref{eq:AWgrid_class}.
The pencil
$(W_1^{\mathrm{IV}},W_2^{\mathrm{IV}})$ depends on $\eps_4$ and
$\eps_5$ only through the product $\eps_4\eps_5$, whereas the sum
$\eps_4+\eps_5$ occurs only in the splitting constant. The associated GEVP
\begin{equation}
\label{eq:GEVP_GMIV}
W_{1}^{\mathrm{IV}}\,\psi_n^{\mathrm{IV}}( z) = \Lambda_n^{\mathrm{IV}}\,W_{2}^{\mathrm{IV}}\,\psi_n^{\mathrm{IV}}( z)
\end{equation}
is solved in Section~\ref{sec:solutions}. Its solutions are the
GM-IV functions, with eigenvalues involving both $q^n$ and $q^{-n}$.

The two splittings are distinct. The first removes the factor
$(1-\eps_5 z)$ from the numerator of $B_1$, whereas the second removes
$(1-\eps_4 z)(1-\eps_5 z)$.

\section{Solutions of the four generalized eigenvalue problems}
\label{sec:solutions}

The four generalized eigenvalue problems associated with the
splittings of $\cWq$ and $\cWHAW$ are solved in this section.
On each grid, a split basis reduces the generalized eigenvalue
problem to a two-term recurrence for the expansion coefficients.
Termination determines the eigenvalue and gives a terminating
${}_4\phi_3$ eigenfunction. The identifications with GM-I--IV
are given in Subsection~\ref{subsec:identification}.

The superscript $J\in\{\mathrm I,\mathrm{II},\mathrm{III},\mathrm{IV}\}$
identifies the pencil and is retained in definitions and statements.
In a calculation for a fixed family, any suppressed family label
refers to that family. The bidiagonal coefficients are denoted by
$\tilde\mu_k^J,\mu_k^J,\tilde\nu_k^J,\nu_k^J$, and the eigenvalue
by $\Lambda_n^J$.

\subsection{Pencils on the $q$-linear grid}
\label{subsec:sol_qlin}

\subsubsection{Split basis}
For $k=0,1,2,\dots$,  introduce the rational functions
\begin{equation}
\label{eq:fk_def}
f_k( z) := \frac{(q^{\frac12}\eps_4/ z;q)_k}{(\eps_1/(q^{\frac12} z);q)_k}.
\end{equation}
The functions $f_k$ have type $[k/k]$, with poles at
$ x_1,\ldots,x_k$ on the grid \eqref{eq:grid_Wq} and zeros at
$q^{i+1/2}\eps_4$, $i=0,\ldots,k-1$. Since a classical operator satisfying \eqref{eq:classical_def}
shifts the pole set to $\{x_2,\ldots,x_{k+1}\}$, define the image
basis
by replacing $\eps_1$ with $q\eps_1$ for $k=0,1,2,\dots$,
\begin{equation}
\label{eq:fkp_def}
f_k^{+}( z) := \frac{(q^{1/2}\eps_4/ z;q)_k} {(q\eps_1/(q^{1/2} z);q)_k}.
\end{equation}
The function $f_k^+$ has poles at $x_2,\ldots,x_{k+1}$.
The following elementary telescoping identities
\begin{equation}
\begin{aligned}
  \label{eq:shift_identities}
  f_k(q z) &= \frac{(1-q^{-\frac12}\eps_4/ z)(1-q^{k-\frac32}\eps_1/ z)} {(1-q^{k-\frac12}\eps_4/ z)(1-q^{-\frac32}\eps_1/ z)}\, f_{k}( z),\\
  f_k( z/q) &= \frac{(1-q^{k+\frac12}\eps_4 / z)(1-q^{-\frac12}\eps_1/ z)} {(1-q^{\frac12}\eps_4/ z)(1-q^{k-\frac12}\eps_1/ z)}\, f_k( z),
\end{aligned}
\end{equation}
together with
\begin{equation}
\label{eq:fbasis_ratios}
\frac{f^{+}_k( z)}{f_k( z)} = \frac{1-q^{-\frac12}\eps_1/ z}{1-q^{k-\frac12}\eps_1/ z}, \qquad \frac{f^{+}_{k-1}( z)}{f^{+}_k( z)} = \frac{1-q^{k-\frac12}\eps_1/ z}{1-q^{k-\frac12}\eps_4/ z},
\end{equation}
reduce the bidiagonal action formulas of
Lemmas~\ref{lem:bidiag_I} and~\ref{lem:bidiag_II}
to rational identities in $ z$ and $q^k$.

\subsubsection{Bidiagonal actions}

Set $f_{-1}^{+}:=0$.
\begin{lemma}[Bidiagonal actions of the GM-I pencil]
\label{lem:bidiag_I}
For $k\ge0$ one has
\begin{align}
\label{eq:GM_I_bidiagonal_actions}
W_{1}^{\mathrm I}\, f_k &= \tilde\mu_k^{\mathrm{I}}\,f_k^{+}+\tilde\nu_k^{\mathrm{I}}\,f_{k-1}^{+}, & W_{2}^{\mathrm I}\, f_k &= \mu_k^{\mathrm{I}}\,f_k^{+}+\nu_k^{\mathrm{I}}\,f_{k-1}^{+},
\end{align}
where
\begin{align}
\begin{aligned}
  \tilde\mu_k^{\mathrm{I}} &= \frac{\eps_2\eps_3\,(q\eps_4-\eps_1)(q\eps_5-q^k\eps_1)(q\eps_6-q^k\eps_1)}{q^{k+1}},\\
  \tilde\nu_k^{\mathrm{I}} &= \frac{q\,\eps_3\eps_5\eps_6\,(q^k-1)(q\eps_4-\eps_1)(\eps_2-q^k\eps_4)}{q^k},
\end{aligned}\\[1mm]
\begin{aligned}
  \mu_k^{\mathrm{I}} &= \frac{\eps_3\eps_4\eps_5\eps_6\,(q\eps_4-\eps_1)(q\eps_5-q^k\eps_1)(q\eps_6-q^k\eps_1)}{q},\\
  \nu_k^{\mathrm{I}} &= \frac{\eps_1\eps_3\eps_4\eps_5\eps_6\,(q^k-1)(q\eps_4-\eps_1)(\eps_2-q^k\eps_4)}{q}.
\end{aligned}
\end{align}
\end{lemma}

\begin{lemma}[Bidiagonal actions of the GM-II pencil]
\label{lem:bidiag_II}
For $k\ge0$ one has
\begin{align}
\label{eq:GM_II_bidiagonal_actions}
W_{1}^{\mathrm{II}}\, f_k &= \tilde\mu_k^{\mathrm{II}}\,f_k^{+}+\tilde\nu_k^{\mathrm{II}}\,f_{k-1}^{+}, & W_{2}^{\mathrm{II}}\, f_k &= \mu_k^{\mathrm{II}}\,f_k^{+},
\end{align}
where now
\begin{align}
\tilde\mu_k^{\mathrm{II}} &= \frac{\eps_6\,(q\eps_4-\eps_1)(q\eps_5-q^k\eps_1)\,(q^{2k+1}\eps_4\eps_5+\eps_2\eps_3)}{q^k},\\[1mm]
\tilde\nu_k^{\mathrm{II}} &= \frac{q\,\eps_5\eps_6\,(q^k-1)(q\eps_4-\eps_1)(\eps_2-q^k\eps_4)(\eps_3-q^k\eps_4)}{q^k},\\[1mm]
\mu_k^{\mathrm{II}} &= \eps_4\eps_5\eps_6\,(q\eps_4-\eps_1)(q\eps_5-q^k\eps_1).
\end{align}
In particular $W_2^{\mathrm{II}}$ acts
\emph{diagonally} from $\{f_k\}$ to $\{f_k^{+}\}$.
In the notation used below, we set $\nu_k^{\mathrm{II}}=0$ for this pencil.
\end{lemma}

For each of the four operator identities in
\eqref{eq:GM_I_bidiagonal_actions} and
\eqref{eq:GM_II_bidiagonal_actions}, divide both sides by
$f_k^+( z)$ and use \eqref{eq:fbasis_ratios}. The difference is a
rational function of $ z$ and $q^k$ whose numerator vanishes
identically.

\subsubsection{Two-term recurrence and solutions}
Fix $J\in\{\mathrm I,\mathrm{II}\}$. Seek a solution of
$W_1^J\Phi=\Lambda W_2^J\Phi$, with expansion coefficients
$c_k$, in the form
$\Phi( z)=\sum_{k=0}^{n} c_k f_k( z)$ with $c_n\neq0$. Using the
bidiagonal actions \eqref{eq:GM_I_bidiagonal_actions} and
\eqref{eq:GM_II_bidiagonal_actions}, the coefficient of $f_j^{+}$ gives
\begin{equation}
\label{eq:two_term_generic}
(\tilde\mu_j^{J}-\Lambda\mu_j^{J})\,c_j + (\tilde\nu_{j+1}^{J}-\Lambda\nu_{j+1}^{J})\,c_{j+1} = 0, \qquad j=0,\ldots,n, \qquad c_{n+1}:=0 .
\end{equation}
For generic parameters, $\mu_n^{J}\ne0$, so the equation with $j=n$ gives
$\Lambda=\Lambda_n^{J}:=\tilde\mu_n^{J}/\mu_n^{J}$. 
When the coefficient ratios obtained from
\eqref{eq:two_term_generic} are defined, the equations with
$j=n-1,\ldots,0$ determine the coefficients up to one scalar.
We normalize the solution by $c_0=1$. The resulting sum is a
terminating ${}_4\phi_3$ series.

We call a spectrum $q$-linear if $\Lambda_n^{J}=Aq^n+B$ or
$\Lambda_n^{J}=Aq^{-n}+B$, and $q$-quadratic if
$\Lambda_n^{J}=Aq^n+Bq^{-n}+C$, with $A,B,C$ independent of $n$.

For the first pencil, Lemma~\ref{lem:bidiag_I} gives
\begin{equation}
\label{eq:linear_eigs}
\Lambda_n^{\mathrm{I}} = \frac{\tilde\mu_n^{\mathrm{I}}}{\mu_n^{\mathrm{I}}} = \frac{\eps_2\,q^{-n}}{\eps_4\eps_5\eps_6}, \qquad n=0,1,2,\dots,
\end{equation}
a $q$-\emph{linear} spectrum, and the recurrence
\eqref{eq:two_term_generic} yields
\begin{equation}
\label{eq:phi_n_I}
\phi_n^{\mathrm I}( z) = {}_4\phi_3\!\left(
\begin{matrix}
  q^{-n},\; \dfrac{q^{\frac12}\eps_4}{ z},\; \dfrac{\eps_1}{q\eps_5},\; \dfrac{\eps_1 }{q\eps_6}\\[4pt]
  \dfrac{\eps_1}{q^{\frac12} z},\; \dfrac{q\eps_4}{\eps_2},\; \dfrac{\eps_{1}\eps_{2}}{q^{n+1}\eps_{5}\eps_{6}}
\end{matrix} ;\,q,\,q \right).
\end{equation}

For the second pencil, Lemma~\ref{lem:bidiag_II} gives the
$q$-\emph{quadratic} spectrum
\begin{equation}
\label{eq:quadratic_eigs}
\Lambda_n^{\mathrm{II}} = \frac{\tilde\mu_n^{\mathrm{II}}}{\mu_n^{\mathrm{II}}} = q^{n+1} + \frac{\eps_2\eps_3\,q^{-n}}{\eps_4\eps_5}, \qquad n=0,1,2,\dots,
\end{equation}
and the recurrence \eqref{eq:two_term_generic} yields
\begin{equation}
\label{eq:phi_n_II}
\phi_n^{\mathrm{II}}( z) = {}_4\phi_3\!\left(
\begin{matrix}
  q^{-n},\; \dfrac{q^{\frac12}\eps_4}{ z},\; \dfrac{\eps_1}{q\eps_5},\; \dfrac{q^{n+1}\eps_4\eps_5}{\eps_2\eps_3}\\[4pt]
  \dfrac{\eps_1}{q^{\frac12} z},\; \dfrac{q\eps_4}{\eps_2},\; \dfrac{q\eps_4}{\eps_3}
\end{matrix} ;\,q,\,q \right).
\end{equation}
In both cases the ${}_4\phi_3$ series is balanced, and the two-term
recurrence for the coefficients agrees with the ratio of consecutive
terms. Thus \eqref{eq:phi_n_I} and \eqref{eq:phi_n_II} give the
solutions with the normalization $c_0=1$.
The eigenfunctions $\phi_n^{\mathrm I}$ and
$\phi_n^{\mathrm{II}}$ are rational functions of type $[n/n]$ with
poles at $ x_1,\ldots,x_n$ on the grid \eqref{eq:grid_Wq}. The parameter $\eps_3$ does not occur in
$\phi_n^{\mathrm I}$ or in the GM-I pencil after cancellation of
its common factor. The parameter $\eps_6$ similarly cancels
from the GM-II pencil and does not occur in $\phi_n^{\mathrm{II}}$.

\subsection{Pencils on the Askey--Wilson grid}
\label{subsec:sol_AW}

\subsubsection{Split basis}
On the Askey--Wilson grid \eqref{eq:AWgrid_class} introduce
\begin{equation}
\label{eq:gk_def}
g_{k}( z) := \frac{1}{( z/\eps_1;q)_k\,(1/(\eps_1 z);q)_k}, \qquad k=0,1,2,\ldots .
\end{equation}
The identity
\be
(1-q^i z/\eps_1)(1-q^i/(\eps_1 z)) = 1-q^i\eps_1^{-1} x+q^{2i}\eps_1^{-2}, \qquad x= z+z^{-1},
\ee
shows that $g_k$ is a rational function of $ x$ of type $[k/k]$,
with poles at $ x_1,\ldots,x_k$. Define the image basis by replacing
$\eps_1$ with $\eps_1/q$:
\begin{equation}
\label{eq:gkhat_def}
g_k^+( z) := \frac{1}{(q z/\eps_1;q)_k\,(q/(\eps_1 z);q)_k}, \qquad k=0,1,2,\ldots .
\end{equation}
The superscript $+$ denotes the forward shift of the pole set,
as for $f_k^+$. Here it is implemented by $\eps_1\mapsto\eps_1/q$,
whereas $f_k^+$ uses $\eps_1\mapsto q\eps_1$.
The function $g_k^+$ has poles at $x_2,\ldots,x_{k+1}$.
 Set
$g_{-1}^+:=0$ for the bidiagonal formulas below. One has the
following elementary ratios
\begin{equation}
\label{eq:gbasis_ratios}
\frac{g_k^+( z)}{g_k( z)} = \frac{(1- z/\eps_1)(1-1/(\eps_1 z))} {(1-q^k z/\eps_1)(1-q^k/(\eps_1 z))}, \quad \frac{g_{k-1}^+( z)}{g_k^+( z)} = \Bigl(1-\frac{q^k z}{\eps_1}\Bigr)\Bigl(1-\frac{q^k}{\eps_1 z}\Bigr).
\end{equation}

\subsubsection{Bidiagonal actions}

\begin{lemma}[Bidiagonal actions of the GM-III pencil]
\label{lem:bidiag_III}
For $k\ge0$, one has
\begin{align}
\label{eq:GM_III_bidiagonal_actions}
W_{1}^{\mathrm{III}}\,g_k &= \tilde\mu_k^{\mathrm{III}}\,g_k^++\tilde\nu_k^{\mathrm{III}}\,g_{k-1}^+, & W_{2}^{\mathrm{III}}\,g_k &= \mu_k^{\mathrm{III}}\,g_k^++\nu_k^{\mathrm{III}}\,g_{k-1}^+,
\end{align}
where
\begin{align}
\tilde\mu_k^{\mathrm{III}} &= \frac{(q^k-\eps_1\eps_2)(q^k-\eps_1\eps_3)(q^k-\eps_1\eps_4)}{\eps_1}, & \tilde\nu_k^{\mathrm{III}} &= \eps_1(1-q^k),\\[1mm]
\mu_k^{\mathrm{III}} &= \frac{(q^k-\eps_1\eps_2)(q^k-\eps_1\eps_3)(q^k-\eps_1\eps_4)}{q^k}, & \nu_k^{\mathrm{III}} &= \frac{\eps_1^3\eps_2\eps_3\eps_4\,(1-q^k)}{q^k}.
\end{align}
\end{lemma}

\begin{lemma}[Bidiagonal actions of the GM-IV pencil]
\label{lem:bidiag_IV}
For $k\ge0$ one has
\begin{align}
\label{eq:GM_IV_bidiagonal_actions}
W_{1}^{\mathrm{IV}}\,g_k &= \tilde\mu_k^{\mathrm{IV}}\,g_k^++\tilde\nu_k^{\mathrm{IV}}\,g_{k-1}^+, & W_{2}^{\mathrm{IV}}\,g_k &= \mu_k^{\mathrm{IV}}\,g_k^+,
\end{align}
where
\begin{align}
\tilde\mu_k^{\mathrm{IV}} &= \frac{(q^k-\eps_1\eps_2)(q^k-\eps_1\eps_3)\,(q^{2k}+\eps_1^2\eps_4\eps_5)}{q^k\eps_1}, & \tilde\nu_k^{\mathrm{IV}} &= \frac{\eps_1(1-q^k)\,(q^k-\eps_1^2\eps_2\eps_3\eps_4\eps_5)}{q^k},\\[1mm]
\mu_k^{\mathrm{IV}} &= (q^k-\eps_1\eps_2)(q^k-\eps_1\eps_3).
\end{align}
The operator $W_2^{\mathrm{IV}}$ has a diagonal action between
the split bases \eqref{eq:gk_def} and \eqref{eq:gkhat_def}.
In the notation used below, we set $\nu_k^{\mathrm{IV}}=0$ for this pencil.
\end{lemma}

Dividing the operator identities
\eqref{eq:GM_III_bidiagonal_actions} and
\eqref{eq:GM_IV_bidiagonal_actions} by $g_k^+(z)$
and using \eqref{eq:gbasis_ratios} reduces both assertions to
rational identities in $z$ and $q^k$.

\subsubsection{Two-term recurrence and solutions}

Fix $J\in\{\mathrm{III},\mathrm{IV}\}$ and substitute
\be
\Psi( z)=\sum_{k=0}^n c_k g_k( z)
\ee
into $W_1^J\Psi=\Lambda W_2^J\Psi$ and compare the
coefficients of $g_j^+$. Equation \eqref{eq:two_term_generic},
with the coefficients from Lemmas~\ref{lem:bidiag_III} and
\ref{lem:bidiag_IV}, applies without change. Its terminal equation
$j=n$ gives \eqref{eq:III_eigs} and \eqref{eq:IV_eigs}.
For the third pencil, the $q$-linear spectrum is
\begin{equation}
\label{eq:III_eigs}
\Lambda_n^{\mathrm{III}}=\frac{\tilde\mu_n^{\mathrm{III}}}{\mu_n^{\mathrm{III}}}=\frac{q^n}{\eps_1},
\end{equation}
with eigenfunctions
\begin{equation}
\label{eq:psi_n_III}
\psi_n^{\mathrm{III}}( z) = {}_4\phi_3\!\left(
\begin{matrix}
  q^{-n},\; \dfrac{1}{\eps_1\eps_2},\; \dfrac{1}{\eps_1\eps_3},\; \dfrac{1}{\eps_1\eps_4}\\[4pt]
  \dfrac{q^{1-n}}{\eps_1\eps_2\eps_3\eps_4},\; \dfrac{ z}{\eps_1},\; \dfrac{1}{\eps_1 z}
\end{matrix} ;\,q,\,q \right).
\end{equation}
For the fourth pencil, the spectrum is
\begin{equation}
\label{eq:IV_eigs}
\Lambda_n^{\mathrm{IV}} = \frac{\tilde\mu_n^{\mathrm{IV}}}{\mu_n^{\mathrm{IV}}} = \frac{q^n}{\eps_1}+\eps_1\eps_4\eps_5q^{-n}, \qquad n=0,1,2,\ldots .
\end{equation}
The corresponding eigenfunctions are
\begin{equation}
\label{eq:psi_n_IV}
\psi_n^{\mathrm{IV}}( z) = {}_4\phi_3\!\left(
\begin{matrix}
  q^{-n},\; \dfrac{q^n}{\eps_1^2\eps_4\eps_5},\; \dfrac{1}{\eps_1\eps_2},\; \dfrac{1}{\eps_1\eps_3}\\[4pt]
  \dfrac{q}{\eps_1^2\eps_2\eps_3\eps_4\eps_5},\; \dfrac{ z}{\eps_1},\; \dfrac{1}{\eps_1 z}
\end{matrix} ;\,q,\,q \right).
\end{equation}
Both series are balanced, and both are rational functions of $ x$ of
type $[n/n]$ with poles at $ x_1,\ldots,x_n$; consistently,
$\psi_n^{\mathrm{III}}$ does not involve $\eps_5$ and
$\psi_n^{\mathrm{IV}}$ involves $(\eps_4,\eps_5)$ only through
$\eps_4\eps_5$.

\subsection{Identification with the Gupta--Masson families}
\label{subsec:identification}

We now match the eigenfunctions
\eqref{eq:phi_n_I}, \eqref{eq:phi_n_II}, \eqref{eq:psi_n_III},
\eqref{eq:psi_n_IV} with the four families of
Section~\ref{sec:GM}. Since eigenfunctions of a GEVP are defined up
to a constant factor, 
the $n$-dependent prefactors of the
Gupta--Masson normalization 
do not affect the generalized eigenvalue equations.
In the operator equations below, each symbol $U_n^J$ denotes the
$ x^{\mathrm o}$-dependent Gupta--Masson function of Section~\ref{sec:GM}
composed with the indicated change of variable. For GM-I and GM-II
we use \eqref{eq:varmap_qlin}, while for GM-III and GM-IV we use
\eqref{eq:varmap_AW}.

For the pencils on the $q$-linear grid, the rescaling
\be
(\eps_1,\ldots,\eps_6, z) \longmapsto (s\eps_1,\ldots,s\eps_6,s z), \qquad s\in\mathbb C^\times,
\ee
leaves the eigenfunctions unchanged and gives an equivalent GEVP. We
use this freedom to set $\eps_2=1$. No corresponding nontrivial
rescaling is available on the Askey--Wilson grid, where
$x(z)=z+z^{-1}$ is fixed.

\begin{proposition}[GM-I]
\label{prop:GMI}
Let
\begin{equation}
\label{eq:dict_I}
\eps_1=aq, \qquad \eps_2=1, \qquad \eps_4=q^{-N-1}, \qquad \eps_5=\frac{a}{d}, \qquad \eps_6=\frac{a}{e}.
\end{equation}
The parameter $\eps_3$ is not specified because it is a common
nonzero factor of both members of the GM-I pencil and cancels from
the GEVP. Relate the variables by
\begin{equation}
\label{eq:varmap_qlin}
x^{\mathrm o}=\frac{b}{2\,q^{\frac12} z} .
\end{equation}
Then, for $0\le n\le N$, $\phi_n^{\mathrm I}( z)$ coincides, term by term, with the
${}_4\phi_3$ series in \eqref{eq:GM1U}, so that
\be
U_n^{\mathrm I}( x^{\mathrm o}) = \frac{(aq,aq/de;q)_n}{(aq/d,aq/e;q)_n}\; \phi_n^{\mathrm I}( z),
\ee
and $U_n^{\mathrm I}$ satisfies
\be
W_1^{\mathrm I}\,U_n^{\mathrm I} = \Lambda_n^{\mathrm{I}}\,W_2^{\mathrm I}\,U_n^{\mathrm I}, \qquad \Lambda_n^{\mathrm{I}}=\frac{de\,q^{N+1-n}}{a^{2}} .
\ee
\end{proposition}

\begin{proof}
Under \eqref{eq:dict_I} and \eqref{eq:varmap_qlin} the parameters of
\eqref{eq:phi_n_I} become
\be
\frac{q^{\frac12}\eps_4}{ z}=\frac{2 x^{\mathrm o}q^{-N}}{b},\quad \frac{\eps_1}{q\eps_5}=d,\quad \frac{\eps_1}{q\eps_6}=e,\quad \frac{\eps_1}{q^{\frac12} z}=\frac{2aq x^{\mathrm o}}{b},\quad \frac{q\eps_4}{\eps_2}=q^{-N},\quad \frac{\eps_1\eps_2}{q^{n+1}\eps_5\eps_6}=\frac{de\,q^{-n}}{a},
\ee
which are exactly the parameters of \eqref{eq:GM1U}. The eigenvalue
is \eqref{eq:linear_eigs} evaluated on \eqref{eq:dict_I}.
Under the map \eqref{eq:varmap_qlin} the poles
$ x^{\mathrm o}=bq^{-1-i}/(2a)$, $i=0,\ldots,n-1$, of $U_n^{\mathrm I}$ correspond
to the grid points $ z=x_{i+1}$ of \eqref{eq:grid_Wq}.
\end{proof}

\begin{proposition}[GM-II]
\label{prop:GMII}
Let
\begin{equation}
\label{eq:dict_II}
\eps_1=aq, \qquad \eps_2=1, \qquad \eps_3=\frac{\mu b^2e}{aq}, \qquad \eps_4=q^{-N-1}, \qquad \eps_5=\frac{a}{d}.
\end{equation}
The parameter $\eps_6$ is not specified because it is a common
nonzero factor of both members of the GM-II pencil and cancels from
the GEVP. Use the variable map \eqref{eq:varmap_qlin}. Then, for
$0\le n\le N$,
\begin{equation}
\label{eq:GMII_function_identification}
U_n^{\mathrm{II}}( x^{\mathrm o}) = \frac{(aq,b^2\mu e\,q^{N-n}/a;q)_n} {(aq/d,b^2\mu de\,q^{N-n}/a;q)_n} \,\phi_n^{\mathrm{II}}( z),
\end{equation}
and $U_n^{\mathrm{II}}$ satisfies
\begin{equation}
\label{eq:GMII_GEVP_identification}
W_1^{\mathrm{II}}U_n^{\mathrm{II}} = \Lambda_n^{\mathrm{II}}W_2^{\mathrm{II}}U_n^{\mathrm{II}}, \qquad \Lambda_n^{\mathrm{II}} = q^{n+1}+\frac{\mu b^2de\,q^{N-n}}{a^2}.
\end{equation}
\end{proposition}

\begin{proof}
Under \eqref{eq:dict_II} and \eqref{eq:varmap_qlin}, the solution
\eqref{eq:phi_n_II} takes the form
\begin{equation}
\label{eq:phiII_GMvars}
\phi_n^{\mathrm{II}} = {}_4\phi_3\!\left(
\begin{matrix}
  q^{-n},\; \dfrac{2 x^{\mathrm o}q^{-N}}{b},\; d,\; \dfrac{a^2q^{1+n-N}}{\mu b^2de}\\[4pt]
  \dfrac{2aq x^{\mathrm o}}{b},\; q^{-N},\; \dfrac{aq^{1-N}}{\mu b^2e}
\end{matrix} ;q,q\right).
\end{equation}
On the other hand, apply Sears' transformation \eqref{eq:Sears_used}
to the ${}_4\phi_3$ series in the definition \eqref{eq:GM2U} of
$U_n^{\mathrm{II}}$, with
\be
A=d,\quad B=\frac{b^2\mu de}{a^2q}q^{-n},\quad C=\frac{b}{2 x^{\mathrm o}},\quad D=q^{-N},\quad E=\frac{b^2\mu de}{a}q^{N-n},\quad F=\frac{bd}{2a x^{\mathrm o}}q^{-n}.
\ee
The transformed series is \eqref{eq:phiII_GMvars}. The Sears
multiplier combines with the prefactor of \eqref{eq:GM2U} into a
constant independent of $ x^{\mathrm o}$. Using
$(uq^{-n};q)_n=(q/u;q)_n(-u/q)^nq^{-\binom n2}$ with
$u=b/(2a x^{\mathrm o})$ and $u=bd/(2a x^{\mathrm o})$, the $ x^{\mathrm o}$-dependent Pochhammer symbols
cancel in pairs:
\be
\frac{(2aq x^{\mathrm o}/(bd);q)_n}{(2aq x^{\mathrm o}/b;q)_n} \frac{((b/(2a x^{\mathrm o}))q^{-n};q)_n} {((bd/(2a x^{\mathrm o}))q^{-n};q)_n} = d^{-n}.
\ee
The resulting factor agrees with the coefficient multiplying
$\phi_n^{\mathrm{II}}$ in \eqref{eq:GMII_function_identification}. The
eigenvalue is \eqref{eq:quadratic_eigs} evaluated under
\eqref{eq:dict_II}.
\end{proof}

Choose and fix a square root $\sqrt\mu$ for the next two
propositions and the subsequent Askey--Wilson formulas. Relate
the operator coordinate $ z$ to the Gupta--Masson coordinate $ z^{\mathrm o}$ by
\begin{equation}
\label{eq:varmap_AW}
z=\sqrt\mu\,z^{\mathrm o}, \qquad x(z)=z+z^{-1} = 2\sqrt\mu\,x^{\mathrm o}(z^{\mathrm o};\mu).
\end{equation}

\begin{proposition}[GM-III]
\label{prop:GMIII}
Let
\begin{equation}
\label{eq:dict_III}
\eps_1=\frac{\sqrt\mu\,b}{aq}, \qquad \eps_2=\frac{aq}{\sqrt\mu\,bd}, \qquad \eps_3=\frac{aq}{\sqrt\mu\,be}, \qquad \eps_4=\sqrt\mu\,b.
\end{equation}
The parameter $\eps_5$ is not specified because it does not enter the
GM-III pencil. Use the change of variable \eqref{eq:varmap_AW}. Then,
for $n\ge0$, $\psi_n^{\mathrm{III}}(z)$ coincides term by term with
the second ${}_4\phi_3$ representation in \eqref{eq:GM3U}, so that
\begin{equation}
U_n^{\mathrm{III}} = \frac{(aq,aq/(de);q)_n}{(aq/d,aq/e;q)_n} \,\psi_n^{\mathrm{III}}.
\end{equation}
Moreover,
\begin{equation}
\label{eq:GMIII_GEVP_identification}
W_1^{\mathrm{III}}U_n^{\mathrm{III}} = \Lambda_n^{\mathrm{III}}W_2^{\mathrm{III}}U_n^{\mathrm{III}}, \qquad \Lambda_n^{\mathrm{III}}=\frac{aq^{n+1}}{\sqrt\mu\,b}.
\end{equation}
\end{proposition}

\begin{proof}
Under \eqref{eq:dict_III} and \eqref{eq:varmap_AW},
\be
\frac1{\eps_1\eps_2}=d,\quad \frac1{\eps_1\eps_3}=e,\quad \frac1{\eps_1\eps_4}=\frac{aq}{\mu b^2},\quad \frac{q^{1-n}}{\eps_1\eps_2\eps_3\eps_4}=\frac{de\,q^{-n}}{a},\quad \frac{ z}{\eps_1}=\frac{aq\, z^{\mathrm o}}{b},\quad \frac1{\eps_1 z}=\frac{aq}{\mu b\, z^{\mathrm o}},
\ee
reproducing the parameters of the second representation in
\eqref{eq:GM3U}.
\end{proof}

\begin{proposition}[GM-IV]
\label{prop:GMIV}
Let
\begin{equation}
\label{eq:dict_IV}
\eps_1=\frac{\sqrt\mu\,b}{aq}, \qquad \eps_2=\sqrt\mu\,b, \qquad \eps_3=\frac{aq}{\sqrt\mu\,bd}, \qquad \eps_4\eps_5=qde.
\end{equation}
The coefficients \eqref{eq:B2IV}--\eqref{eq:B1IV} show that these data
determine the GM-IV pencil, since it depends on
$\eps_4$ and $\eps_5$ only through their product. Use the change of
variable \eqref{eq:varmap_AW}. Then, for $n\ge0$,
$\psi_n^{\mathrm{IV}}( z)$ coincides term by term with the
${}_4\phi_3$ series in \eqref{eq:GM4U}, so that
\begin{equation}
U_n^{\mathrm{IV}} = \frac{1}{d^n} \frac{(aq,aq/(\mu b^2e);q)_n} {(aq/d,aq/(\mu b^2de);q)_n} \,\psi_n^{\mathrm{IV}}.
\end{equation}
Moreover,
\begin{equation}
\label{eq:GMIV_GEVP_identification}
W_1^{\mathrm{IV}}U_n^{\mathrm{IV}} = \Lambda_n^{\mathrm{IV}}W_2^{\mathrm{IV}}U_n^{\mathrm{IV}}, \qquad \Lambda_n^{\mathrm{IV}} = \frac{aq^{n+1}}{\sqrt\mu\,b} + \frac{\sqrt\mu\,bde\,q^{-n}}{a}.
\end{equation}
\end{proposition}

\begin{proof}
Under \eqref{eq:dict_IV} and \eqref{eq:varmap_AW},
\be
\frac1{\eps_1\eps_2}=\frac{aq}{\mu b^2},\quad \frac1{\eps_1\eps_3}=d,\quad \frac{q^n}{\eps_1^2\eps_4\eps_5} =\frac{a^2q^{1+n}}{\mu b^2de},\quad \frac{q}{\eps_1^2\eps_2\eps_3\eps_4\eps_5} =\frac{aq}{\mu b^2e}.
\ee
Together with \eqref{eq:dict_IV}, the two variable identities
\be
\frac{z}{\eps_1}=\frac{aq}{b} z^{\mathrm o}, \qquad \frac1{\eps_1 z}=\frac{aq}{\mu b z^{\mathrm o}}
\ee
transform the series \eqref{eq:psi_n_IV} into the ${}_4\phi_3$
series in \eqref{eq:GM4U}.
\end{proof}

\subsection{Summary}
\label{subsec:summary_solutions}

The correspondence established in this section is summarized in the
following table.
\begin{center}
\small
\renewcommand{\arraystretch}{1.6}
\setlength{\tabcolsep}{3pt}
\noindent\makebox[\textwidth]{\begin{tabular}{lcccc}
\hline
 & supporting lattice & pencil & spectrum $\Lambda_n^J$ & family \\
\hline
splitting I of $\cWq$ & $q$-linear &
$(W_1^{\mathrm I},W_2^{\mathrm I})$ &
$\frac{\eps_2q^{-n}}{\eps_4\eps_5\eps_6}$ ($q$-linear) & GM-I \\
splitting II of $\cWq$ & $q$-linear &
$(W_1^{\mathrm{II}},W_2^{\mathrm{II}})$ &
$q^{n+1}+\frac{\eps_2\eps_3q^{-n}}{\eps_4\eps_5}$
($q$-quadratic) & GM-II \\
splitting III of $\cWHAW$ & Askey--Wilson &
$(W_1^{\mathrm{III}},W_2^{\mathrm{III}})$ &
$\frac{q^n}{\eps_1}$ ($q$-linear) & GM-III \\
splitting IV of $\cWHAW$ & Askey--Wilson &
$(W_1^{\mathrm{IV}},W_2^{\mathrm{IV}})$ &
$\frac{q^n}{\eps_1}+\eps_1\eps_4\eps_5q^{-n}$
($q$-quadratic) & GM-IV \\
\hline
\end{tabular}}
\end{center}
GM-I and GM-III are governed by the splittings
with $q$-linear spectra, and GM-II and GM-IV by
those with $q$-quadratic spectra.
In the GM-II pencil,
$W_2^{\mathrm{II}}f_k$ is proportional to $f_k^+$.
In the GM-IV pencil, $W_2^{\mathrm{IV}}g_k$
is proportional to $g_k^+$.

\section{Recurrence relations and bispectrality}
\label{sec:bispectrality}

This section derives three-term contiguous relations in the degree
from the Heun pencils and the duality identities. For GM-I these
relations preserve all parameters, whereas for GM-II--IV they involve
shifts of $\mu$. We then present the fixed-parameter recurrences and
explain how they combine with the generalized eigenvalue problems of
Section~\ref{sec:solutions} to give a generalized bispectral
description of the four families.

\subsection{Three-term contiguous relations from duality}
\label{subsec:dual_mechanism}

The terminating ${}_4\phi_3$ representations
\eqref{eq:GM1U}, \eqref{eq:GM2U}, \eqref{eq:GM3U}, and
\eqref{eq:GM4U} satisfy the following duality identities.
Their proofs are given in Appendix~\ref{app:SearsDuality}.

For GM-I and GM-II, the lattice points are
$x_j^{\mathrm o}=bq^j/2$ as in \eqref{eq:qlinear}, and
\begin{equation}
\label{dualI}
U_n^{\mathrm I}( x_k^{\mathrm o};a,b,d,e,N) = U_k^{\mathrm I}( x_n^{\mathrm o};a,b,d,e,N), \qquad 0\le n,k\le N.
\end{equation}
\begin{equation}
\label{dualII}
U_n^{\mathrm{II}}( x_k^{\mathrm o};a,b,d,e,\mu q^n,N) = U_k^{\mathrm{II}}( x_n^{\mathrm o};a,b,d,e,\mu q^k,N), \qquad 0\le n,k\le N.
\end{equation}
For GM-III and GM-IV, use the lattice parametrization introduced after
\eqref{eq:AWlattice}. For nonnegative integers $n,k$, the duality
identities are
\begin{equation}
\label{dualIII}
U_n^{\mathrm{III}} \bigl(x^{\mathrm o}(z_k^{\mathrm o};\mu q^n);a,b,d,e,\mu q^n\bigr) = U_k^{\mathrm{III}} \bigl(x^{\mathrm o}(z_n^{\mathrm o};\mu q^k);a,b,d,e,\mu q^k\bigr),
\end{equation}
\begin{equation}
\label{eq:GM4_duality}
U_n^{\mathrm{IV}} \bigl(x^{\mathrm o}(z_k^{\mathrm o};\mu q^n);a,b,d,e,\mu q^n\bigr) = U_k^{\mathrm{IV}} \bigl(x^{\mathrm o}(z_n^{\mathrm o};\mu q^k);a,b,d,e,\mu q^k\bigr).
\end{equation}

For the four families, define
\begin{equation}
\label{eq:GM_sym_kernel}
\begin{aligned}
  F_{mn}^{\mathrm I} &=U_m^{\mathrm I}(x_n^{\mathrm o};a,b,d,e,N),\\
  F_{mn}^{\mathrm{II}} &=U_m^{\mathrm{II}}(x_n^{\mathrm o};a,b,d,e,\mu q^m,N),\\
  F_{mn}^{J} &=U_m^{J}\!\left(x^{\mathrm o}(z_n^{\mathrm o};\mu q^m); a,b,d,e,\mu q^m\right), \qquad J=\mathrm{III},\mathrm{IV},
\end{aligned}
\end{equation}
where $0\le m,n\le N$ for GM-I and GM-II, and $m,n\ge0$ for GM-III and GM-IV.
The duality identities \eqref{dualI}, \eqref{dualII},
\eqref{dualIII}, and \eqref{eq:GM4_duality} give
\begin{equation}
\label{eq:GM_kernel_symmetry}
F_{mn}^J=F_{nm}^J.
\end{equation}

For $J=\mathrm I,\ldots,\mathrm{IV}$, the functions constructed in
Section~\ref{sec:solutions} satisfy
\begin{equation}
\label{eq:pencil_form}
\widehat W^J(\Lambda_n^J)U_n^J=0, \qquad \widehat W^J(\Lambda)=W_1^J-\Lambda W_2^J.
\end{equation}
The actions of the pencils in \eqref{eq:qlin_pencil_members} and
\eqref{eq:AW_pencil_members} are
\begin{align}
(\widehat W^J(\Lambda)R)(z) ={}&\bigl(B_{1,1}^J(z)-\Lambda B_{2,1}^J(z)\bigr) \bigl(R(qz)-R(z)\bigr)\notag\\
&+\bigl(B_{1,2}^J(z)-\Lambda B_{2,2}^J(z)\bigr) \bigl(R(z/q)-R(z)\bigr)\notag\\
&+\bigl(B_{1,0}^J-\Lambda B_{2,0}^J\bigr)R(z), \qquad J=\mathrm I,\mathrm{II},
\label{eq:GM_qlin_shift_values}
\\
(\widehat W^J(\Lambda)R)(z) ={}&\bigl(B_1^J(z)-\Lambda B_2^J(z)\bigr) \bigl(R(qz)-R(z)\bigr)\notag\\
&+\bigl(B_1^J(z^{-1})-\Lambda B_2^J(z^{-1})\bigr) \bigl(R(z/q)-R(z)\bigr)\notag\\
&+\bigl(B_{1,0}^J-\Lambda B_{2,0}^J\bigr)R(z), \quad J=\mathrm{III},\mathrm{IV}.
\label{eq:GM_AW_shift_values}
\end{align}

Fix $m$ and evaluate \eqref{eq:pencil_form} at the lattice
point indexed by $n$. Substituting \eqref{eq:GM_kernel_symmetry}
changes $F_{m,n\pm1}^J$ into $F_{n\pm1,m}^J$.
The following lemma gives the resulting relations for each family.

\begin{lemma}\label{lem:GM_duality_relations}
\normalfont
The lattice evaluations of \eqref{eq:pencil_form} and the
symmetry \eqref{eq:GM_kernel_symmetry} give the following
three-term contiguous relations in the degree.
\begin{enumerate}
\item For GM-I, the duality identity \eqref{dualI} preserves
$a,b,d,e,N$. With the parameters in \eqref{eq:dict_I}, define
\begin{equation}
\label{eq:GM_dual_I_coefficients}
\Lambda^{\mathrm I}(x^{\mathrm o}) =\frac{de\,q^{N+1}b}{2a^2x^{\mathrm o}},\qquad \widehat B_i^{\mathrm I}(z;x^{\mathrm o}) =B_{1,i}^{\mathrm I}(z)-\Lambda^{\mathrm I}(x^{\mathrm o})B_{2,i}^{\mathrm I}(z) \quad (i=0,1,2).
\end{equation}
The coefficient $\widehat B_0^{\mathrm I}$ does not depend on $z$.
For $\zeta_n^{\mathrm I}=q^{-n-1/2}$, duality gives
\begin{equation}
\label{eq:dualI_rec}
\begin{aligned}
  &\widehat B_2^{\mathrm I}(\zeta_n^{\mathrm I};x^{\mathrm o}) U_{n+1}^{\mathrm I}(x^{\mathrm o}) +\widehat B_1^{\mathrm I}(\zeta_n^{\mathrm I};x^{\mathrm o}) U_{n-1}^{\mathrm I}(x^{\mathrm o})\\
  &\quad+\bigl(\widehat B_0^{\mathrm I}(x^{\mathrm o}) -\widehat B_1^{\mathrm I}(\zeta_n^{\mathrm I};x^{\mathrm o}) -\widehat B_2^{\mathrm I}(\zeta_n^{\mathrm I};x^{\mathrm o})\bigr) U_n^{\mathrm I}(x^{\mathrm o})=0.
\end{aligned}
\end{equation}
The equality $\Lambda^{\mathrm I}(x_m^{\mathrm o})=\Lambda_m^{\mathrm I}$
follows from \eqref{eq:GM_dual_I_coefficients} and
$x_m^{\mathrm o}=bq^m/2$.
\item For GM-II, the duality identity \eqref{dualII} changes
$\mu$ with the degree. For the parameters in
\eqref{eq:dict_II}, the pencil in
\eqref{eq:qlin_pencil_members} satisfies $B_{2,1}^{\mathrm{II}}=0$.
Define
\begin{equation}
\label{eq:dualII_parameter_substitution}
\eps_3(x^{\mathrm o})=\frac{2\mu b e}{aq}x^{\mathrm o}, \qquad \Lambda^{\mathrm{II}}(x^{\mathrm o}) =\frac{2q}{b}x^{\mathrm o}+\frac{\mu b^2de\,q^N}{a^2}.
\end{equation}
For $i=0,1,2$, define
\begin{equation}
\label{eq:dualII_pencil_coefficients}
\widehat B_i^{\mathrm{II}}(z;x^{\mathrm o}) =\left. \bigl(B_{1,i}^{\mathrm{II}}(z) -\Lambda^{\mathrm{II}}(x^{\mathrm o})B_{2,i}^{\mathrm{II}}(z)\bigr) \right|_{\eps_3=\eps_3(x^{\mathrm o})}.
\end{equation}
The remaining $\eps_i$ are specified in \eqref{eq:dict_II}.
The coefficient $\widehat B_0^{\mathrm{II}}$ is independent of $z$.
Set
\begin{equation}
\label{eq:GMII_shifted_U}
\widetilde U_n^{\mathrm{II}}(x^{\mathrm o}) =U_n^{\mathrm{II}}(x^{\mathrm o};a,b,d,e,\mu q^n,N).
\end{equation}
Then, with $\zeta_n^{\mathrm{II}}=q^{-n-1/2}$,
\begin{equation}
\label{eq:dualII_rec}
\begin{aligned}
  &\widehat B_2^{\mathrm{II}}(\zeta_n^{\mathrm{II}};x^{\mathrm o}) \widetilde U_{n+1}^{\mathrm{II}}(x^{\mathrm o}) +\widehat B_1^{\mathrm{II}}(\zeta_n^{\mathrm{II}};x^{\mathrm o}) \widetilde U_{n-1}^{\mathrm{II}}(x^{\mathrm o})\\
  &\quad+\bigl(\widehat B_0^{\mathrm{II}}(x^{\mathrm o}) -\widehat B_1^{\mathrm{II}}(\zeta_n^{\mathrm{II}};x^{\mathrm o}) -\widehat B_2^{\mathrm{II}}(\zeta_n^{\mathrm{II}};x^{\mathrm o})\bigr) \widetilde U_n^{\mathrm{II}}(x^{\mathrm o})=0.
\end{aligned}
\end{equation}
Substituting $x^{\mathrm o}=bq^m/2$ into
\eqref{eq:dualII_parameter_substitution} gives
$\eps_3=\mu q^m b^2e/(aq)$ and
$\Lambda_m^{\mathrm{II}}=q^{m+1}+\mu b^2de\,q^N/a^2$.
The values of $\eps_3$ and $\Lambda_m^{\mathrm{II}}$ agree with
\eqref{eq:dict_II} and \eqref{eq:GMII_GEVP_identification},
respectively, after $\mu$ is replaced by $\mu q^m$.
\item For GM-III and GM-IV, both $\mu$ and the argument
$x^{\mathrm o}(z^{\mathrm o};\mu)$ vary with the degree
under the duality identities \eqref{dualIII} and
\eqref{eq:GM4_duality}. Fix $m\ge0$ and set
$\mu_m=\mu q^m$, with
$\sqrt{\mu_m}=q^{m/2}\sqrt\mu$ as in
Section~\ref{sec:solutions}. The eigenvalues in
\eqref{eq:GMIII_GEVP_identification} and
\eqref{eq:GMIV_GEVP_identification}, evaluated at
$\mu=\mu_m$, are
\begin{equation}
\label{eq:GM_AW_shifted_eigenvalues}
\begin{aligned}
  \Lambda_m^{\mathrm{III}}(\mu_m) &=\frac{aq^{m+1}}{\sqrt{\mu_m}\,b},\\
  \Lambda_m^{\mathrm{IV}}(\mu_m) &=\frac{aq^{m+1}}{\sqrt{\mu_m}\,b} +\frac{\sqrt{\mu_m}\,bde\,q^{-m}}{a}.
\end{aligned}
\end{equation}
For $J=\mathrm{III},\mathrm{IV}$, substitute $\mu=\mu_m$
into \eqref{eq:dict_III} or \eqref{eq:dict_IV} and define
\begin{equation}
\label{eq:GM_AW_shifted_coefficients}
\begin{aligned}
  \widehat B_m^J(z) &=B_1^J(z)-\Lambda_m^J(\mu_m)B_2^J(z),\\
  \widehat B_{m,0}^J &=B_{1,0}^J-\Lambda_m^J(\mu_m)B_{2,0}^J.
\end{aligned}
\end{equation}
The coefficients $B_r^J(z)$ and $B_{r,0}^J$ in
\eqref{eq:GM_AW_shifted_coefficients} are evaluated with
\eqref{eq:dict_III} or \eqref{eq:dict_IV} and $\mu=\mu_m$.
The GM-III coefficients do not involve $\eps_5$. The GM-IV
coefficients depend on $\eps_4,\eps_5$ through
$\eps_4\eps_5=qde$.
For $n\ge0$, set
\begin{equation}
\label{eq:GM_AW_shifted_U}
\widetilde U_n^J(z_m^{\mathrm o}) =U_n^J\bigl(x^{\mathrm o}(z_m^{\mathrm o};\mu q^n); a,b,d,e,\mu q^n\bigr).
\end{equation}
The coefficients in \eqref{eq:GM_AW_shifted_coefficients} use the
fixed value $\mu_m$, whereas \eqref{eq:GM_AW_shifted_U} uses
$\mu q^n$.
For $n\ge1$, duality gives
\begin{equation}
\label{eq:dualIIIIV_rec}
\begin{aligned}
  &\widehat B_m^J(\sqrt{\mu_m}\,z_n^{\mathrm o}) \widetilde U_{n+1}^J(z_m^{\mathrm o}) +\widehat B_m^J((\sqrt{\mu_m}\,z_n^{\mathrm o})^{-1}) \widetilde U_{n-1}^J(z_m^{\mathrm o})\\
  &\quad+\bigl(\widehat B_{m,0}^J -\widehat B_m^J(\sqrt{\mu_m}\,z_n^{\mathrm o}) -\widehat B_m^J((\sqrt{\mu_m}\,z_n^{\mathrm o})^{-1})\bigr) \widetilde U_n^J(z_m^{\mathrm o})=0.
\end{aligned}
\end{equation}
\end{enumerate}
For GM-I and GM-II, \eqref{eq:dualI_rec} and
\eqref{eq:dualII_rec} hold as rational-function identities
for $1\le n\le N-1$. Relation \eqref{eq:dualIIIIV_rec}
holds for $n\ge1$ and $z_m^{\mathrm o}=bq^m$ with $m\ge0$.
\end{lemma}

\begin{proof}
Using the coefficients
\eqref{eq:GM_dual_I_coefficients},
\eqref{eq:dualII_pencil_coefficients}, and
\eqref{eq:GM_AW_shifted_coefficients}, evaluate
\eqref{eq:GM_qlin_shift_values} and \eqref{eq:GM_AW_shift_values}
on the corresponding lattices. Equations \eqref{eq:pencil_form}
and \eqref{eq:GM_kernel_symmetry} then give
\eqref{eq:dualI_rec}, \eqref{eq:dualII_rec},
and \eqref{eq:dualIIIIV_rec}.

For GM-I and GM-II, set $t=2x^{\mathrm o}/b$.
Multiplying the left-hand side of \eqref{eq:dualI_rec} by
$t(aqt;q)_n$ or that of \eqref{eq:dualII_rec} by
$(aqt;q)_n$ gives a polynomial of degree at most $n+1$.
The factor $1-aq^{n+1}t$ in the coefficient of $U_{n+1}^J$
cancels the last factor in $(aqt;q)_{n+1}$.
Both polynomials obtained from \eqref{eq:dualI_rec} and
\eqref{eq:dualII_rec} vanish at $t=q^j$ for $0\le j\le N$.
These polynomials have degree at most $n+1\le N$ and vanish at
the $N+1$ distinct points $t=q^j$, $0\le j\le N$.
Hence they vanish identically.
\end{proof}

\begin{remark}[GM-I]
\label{rem:GMI_duality_fixed}
The duality relation \eqref{dualI} preserves all parameters.
The coefficient identity \eqref{eq:GM_I_coefficient_match} in
Appendix~\ref{app:GMI_rec} shows that \eqref{eq:dualI_rec}
is equivalent to the fixed-parameter recurrence \eqref{eq:GMI_rec}.
Thus no limit of a ${}_{10}W_9$ recurrence is required for GM-I.
\end{remark}

\subsection{Fixed-parameter $\RII$-type recurrence relations}
\label{subsec:GM_fixed_rec}

The fixed-parameter recurrences follow by taking limits of
\eqref{eq:GM_10W9_rec} under the substitutions
\eqref{eq:GM_10W9_parameter_paths}.
In these recurrences, $a,b,d,e$ and, when present, $\mu,N$
are independent of the degree.
The coefficients below use the normalization of
Section~\ref{sec:GM}. Appendix~\ref{app:GM_recurrences}
gives the coefficient formulas and the substitutions leading
from the terminating ${}_{10}W_9$ recurrence to GM-I--IV.
For GM-II--IV, the fixed-parameter recurrences do not follow
by omitting the changes of $\mu$ in
\eqref{eq:dualII_rec} and \eqref{eq:dualIIIIV_rec}.

For GM-I and GM-II, let $t=2x^{\mathrm o}/b$.
For GM-III and GM-IV, define
\begin{equation}
\label{eq:GH_pairs}
\begin{aligned}
  L_m(x^{\mathrm o}) &=1-\frac{2aq^m}{b}x^{\mathrm o}+\frac{a^2q^{2m}}{\mu b^2},\\
  M_m(x^{\mathrm o}) &=1-\frac{2aq^m}{bde}x^{\mathrm o} +\frac{a^2q^{2m}}{\mu b^2d^2e^2}.
\end{aligned}
\end{equation}

\begin{proposition}[Fixed-parameter recurrence relations]
\label{prop:GM_fixed_rec}
For GM-I and GM-II, the following rational-function identities
hold for $1\le n\le N-1$:
\begin{align}
\label{eq:GMI_rec}
&(1-q^{N-n})(1-aq^{n+1}t)U_{n+1}^{\mathrm I}(x^{\mathrm o}) +(\alpha_{n,0}^{\mathrm I}+\alpha_{n,1}^{\mathrm I}t)U_n^{\mathrm I}(x^{\mathrm o}) +\gamma_n^{\mathrm I}(de\,q^{N-n}-at)U_{n-1}^{\mathrm I}(x^{\mathrm o})=0,\\[4pt]
\label{eq:GMII_rec_shape}
&(1-aq^{n+1}t)U_{n+1}^{\mathrm{II}}(x^{\mathrm o}) +(\alpha_{n,0}^{\mathrm{II}}+\alpha_{n,1}^{\mathrm{II}}t)U_n^{\mathrm{II}}(x^{\mathrm o}) +\gamma_n^{\mathrm{II}} \left(1-\frac{\mu b^2de\,q^{N-n}}{a}t\right) U_{n-1}^{\mathrm{II}}(x^{\mathrm o})=0.
\end{align}
For GM-III and GM-IV, the following rational-function identities
hold for $n\ge1$:
\begin{align}
\label{eq:GMIII_rec}
&L_{n+1}(x^{\mathrm o})U_{n+1}^{\mathrm{III}}(x^{\mathrm o}) +(\alpha_{n,0}^{\mathrm{III}}+2\alpha_{n,1}^{\mathrm{III}}x^{\mathrm o}) U_n^{\mathrm{III}}(x^{\mathrm o}) +\gamma_n^{\mathrm{III}}U_{n-1}^{\mathrm{III}}(x^{\mathrm o})=0,\\[4pt]
\label{eq:GMIV_rec}
&L_{n+1}(x^{\mathrm o})U_{n+1}^{\mathrm{IV}}(x^{\mathrm o}) +(\alpha_{n,0}^{\mathrm{IV}}+2\alpha_{n,1}^{\mathrm{IV}}x^{\mathrm o}) U_n^{\mathrm{IV}}(x^{\mathrm o}) +\gamma_n^{\mathrm{IV}}M_n(x^{\mathrm o})U_{n-1}^{\mathrm{IV}}(x^{\mathrm o})=0.
\end{align}
\end{proposition}

\begin{proof}
Applying the substitutions in
\eqref{eq:GM_10W9_parameter_paths} to the ${}_{10}W_9$
recurrence \eqref{eq:GM_10W9_rec} and using the coefficient
normalizations in \eqref{eq:GM_fixed_rec_limits} gives
\eqref{eq:GMI_rec}--\eqref{eq:GMIV_rec}.
The coefficient formulas are given in
Appendix~\ref{app:GM_recurrences}.
\end{proof}

\subsection{Generalized bispectrality}
\label{subsec:bispectral_summary}
The results of Section~\ref{sec:solutions} and
Proposition~\ref{prop:GM_fixed_rec} give generalized eigenvalue
relations in both $x^{\mathrm o}$ and the degree $n$ for the same
functions $U_n^J$, with all parameters fixed.
The relation in $x^{\mathrm o}$ is
\begin{equation}
\label{eq:GM_bispec_variable}
W_1^J U_n^J=\Lambda_n^J W_2^J U_n^J, \qquad J=\mathrm I,\ldots,\mathrm{IV}.
\end{equation}
The coefficients in each fixed-parameter recurrence are affine in
$x^{\mathrm o}$. Separating their constant and linear parts therefore
expresses the recurrence as a generalized eigenvalue relation in the
degree, with $x^{\mathrm o}$ as the spectral parameter.
For example, the GM-II recurrence \eqref{eq:GMII_rec_shape}
is equivalent to
\begin{equation}
\label{eq:GM_bispec_degree}
\begin{aligned}
  &U_{n+1}^{\mathrm{II}}(x^{\mathrm o}) +\alpha_{n,0}^{\mathrm{II}}U_n^{\mathrm{II}}(x^{\mathrm o}) +\gamma_n^{\mathrm{II}}U_{n-1}^{\mathrm{II}}(x^{\mathrm o})\\
  &\qquad=\frac{2x^{\mathrm o}}b\biggl( aq^{n+1}U_{n+1}^{\mathrm{II}}(x^{\mathrm o}) -\alpha_{n,1}^{\mathrm{II}}U_n^{\mathrm{II}}(x^{\mathrm o}) +\frac{\mu b^2de\,q^{N-n}}a\,\gamma_n^{\mathrm{II}} U_{n-1}^{\mathrm{II}}(x^{\mathrm o})\biggr).
\end{aligned}
\end{equation}
The same rearrangement applies to \eqref{eq:GMI_rec},
\eqref{eq:GMIII_rec}, and \eqref{eq:GMIV_rec}.
Together with \eqref{eq:GM_bispec_variable}, these degree relations
provide the generalized bispectral description of the four families.

The degree relations hold for $1\le n\le N-1$ in GM-I and
GM-II and for $n\ge1$ in GM-III and GM-IV, as stated in
Proposition~\ref{prop:GM_fixed_rec}.

\section{The $q$-Racah degeneration}
\label{sec:qRacah}

The $q$-Racah limit of Wilson's biorthogonal functions reduces their
rational Heun pencil to an ordinary Askey--Wilson eigenvalue problem.
With the choice of $\sqrt\mu$ fixed in Section~\ref{sec:solutions},
set $z=\sqrt\mu\,z^{\mathrm o}$, so that
$x(z)=z+z^{-1}=2\sqrt\mu\,x^{\mathrm o}(z^{\mathrm o};\mu)$.
Define the Askey--Wilson operator
\begin{equation}
\label{eq:AWop}
\cL=A(z)(\cT^+-\cI)+A(z^{-1})(\cT^--\cI),\quad A(z)=\frac{(1-\alpha_1z)(1-\alpha_2z)(1-\alpha_3z)(1-\alpha_4z)}{(1-z^2)(1-qz^2)},
\end{equation}
where
\begin{equation}
\label{eq:AWop_params}
(\alpha_1,\alpha_2,\alpha_3,\alpha_4)=\left(\sqrt\mu\,b,\frac{q^{-N}}{\sqrt\mu\,b},\frac{aq}{\sqrt\mu\,bd},\frac{aq}{\sqrt\mu\,be}\right).
\end{equation}
Then $\alpha_1\alpha_2=q^{-N}$ and
$\alpha_1\alpha_2\alpha_3\alpha_4=\sigma$, with $\sigma$ as in
\eqref{eq:sigma_def}. Keep these parameters fixed and put
\be
\label{eq:parent_limit_coeffs}
\begin{aligned}
p_\tau(z)&=\left(1-\frac{\tau}{qz}\right)\left(1-\frac{\tau}{z}\right)(1-\tau z)\left(1-\frac{q\tau z}{\sigma}\right),\\
b_\tau(z)&=\frac{q\tau z}{\sigma}\left(1-\frac{\tau}{qz}\right)\left(1-\frac{\tau}{z}\right),\qquad d_\tau=\prod_{j=1}^{4}\left(1-\frac{\tau}{\alpha_j}\right).
\end{aligned}
\ee
The operators
\begin{equation}
\label{eq:parent_limit_pencil}
\begin{aligned}
\mathcal P_\tau&=p_\tau(z)A(z)(\cT^+-\cI)+p_\tau(z^{-1})A(z^{-1})(\cT^--\cI),\\
\mathcal Q_\tau&=b_\tau(z)A(z)(\cT^+-\cI)+b_\tau(z^{-1})A(z^{-1})(\cT^--\cI)+d_\tau\cI
\end{aligned}
\end{equation}
give an equivalent form of the Wilson rational Heun pencil
\cite{tsujimoto2023rational}. For $0\le n\le N$, the functions
\begin{equation}
\label{eq:parent_Wilson_tau}
R_n^{(\tau)}(z)={}_{10}W_9\!\left(\frac{\alpha_1\tau}{q};\alpha_1z,\frac{\alpha_1}{z},\frac{\tau}{\alpha_2},\frac{\tau}{\alpha_3},\frac{\tau}{\alpha_4},q^{-n},\sigma q^{n-1};q,q\right)
\end{equation}
satisfy
\begin{equation}
\label{eq:parent_tau_GEVP}
\mathcal P_\tau R_n^{(\tau)}=\lambda_n\mathcal Q_\tau R_n^{(\tau)},\qquad \lambda_n=(q^{-n}-1)(1-\sigma q^{n-1}).
\end{equation}

\begin{proposition}
\label{prop:parent_qRacah_limit}
For generic parameters satisfying \eqref{eq:AWop_params}, as
$\tau\to\infty$ the operators have the coefficientwise limits
\begin{equation}
\label{eq:parent_tau_limit}
\frac{\sigma}{\tau^4}\mathcal P_\tau\longrightarrow\cL,\qquad \frac{\sigma}{\tau^4}\mathcal Q_\tau\longrightarrow\cI.
\end{equation}
For each fixed $n$ with $0\le n\le N$ and each fixed
$z\in\mathbb C^\times$,
\begin{equation}
\label{eq:parent_function_limit}
R_n^{(\tau)}(z)\longrightarrow U_n^{\mathrm V}\!\left(\frac{x(z)}{2\sqrt\mu}\right).
\end{equation}
Consequently, \eqref{eq:parent_tau_GEVP} reduces to the ordinary
$q$-Racah eigenvalue equation \cite{askey1985some,koekoek2010hypergeometric}
\begin{equation}
\label{eq:qRacah_EVP}
\cL U_n^{\mathrm V}=\lambda_n U_n^{\mathrm V},
\end{equation}
where $U_n^{\mathrm V}$ is regarded as a function of $z$ through
$x^{\mathrm o}=x(z)/(2\sqrt\mu)$.
\end{proposition}

\begin{proof}
For fixed $z\ne0$, the coefficient formulas immediately give
$\sigma p_\tau(z)/\tau^4\to1$, $\sigma b_\tau(z)/\tau^4\to0$, and
$\sigma d_\tau/\tau^4\to1$, proving \eqref{eq:parent_tau_limit}.
Each term of the terminating series \eqref{eq:parent_Wilson_tau}
tends to the corresponding term of \eqref{eq:GM5U}, which proves
\eqref{eq:parent_function_limit}. Taking the limit in
\eqref{eq:parent_tau_GEVP} after multiplication by $\sigma/\tau^4$
then gives \eqref{eq:qRacah_EVP} as a rational-function identity.
\end{proof}

The choice $\tau=(aq/\alpha_1)q^{-M}$ gives the substitutions
\eqref{eq:GMV_parameter_limit}. The equality $V_n^{\mathrm V}=U_n^{\mathrm V}$
and the resulting orthogonality are given in
Subsection~\ref{subsec:GM5}.

\section{Conclusion}
\label{sec:conclusion}

We have given a unified explanation of the Gupta--Masson
biorthogonal rational functions in terms of rational Heun operators.
Starting from the rational Heun operator $\WrH$ on the
Askey--Wilson lattice, we identified two related operators: the
rational Heun operator $\Wq$ on the $q$-linear grid and the
Heun--Askey--Wilson operator $\WHAW$, regarded here as an operator on
rational functions.
We determined the classical restrictions $\cWq$ and $\cWHAW$ by residue analysis using the required zero of the shift coefficient at the first pole. Each of these two classical operators admits two distinct linear splittings into classical parts, and the resulting four pencils define four generalized eigenvalue problems.
These problems were solved explicitly by means of split bases on which both
members act bidiagonally. Their solutions are the four
Gupta--Masson families: GM-I and GM-III correspond to pencils with
$q$-linear spectra, whereas GM-II and GM-IV correspond to pencils
with $q$-quadratic spectra.

Evaluating the four Heun pencils on the supporting lattices and
using the duality relations gives three-term contiguous relations in the degree.
For GM-I these are fixed-parameter relations. For GM-II--IV they
involve shifts of $\mu$ and are distinct from the known
fixed-parameter $\RII$-type recurrences. The latter are stated
in our parametrization, with coefficient formulas and limit
calculations in Appendix~\ref{app:GM_recurrences}. Each family
therefore has a generalized eigenvalue equation in the function
variable and a fixed-parameter three-term equation in the degree.

Finally, the $q$-Racah polynomials were
incorporated as the fifth family, through a degeneration of the
Wilson biorthogonal pencil in which the generalized
eigenvalue problem becomes an ordinary one and biorthogonality
becomes orthogonality.

We mention three directions for further work. First, the
results suggest the existence of an algebraic structure
underlying the Gupta--Masson functions, playing for the pencils of
classical Heun operators the role that the Askey--Wilson and
Heun--Askey--Wilson algebras \cite{zhedanov1991hidden,baseilhac2019heun}
play for polynomials; the recent theory of bispectral rational
functions and Leonard trios \cite{crampe2026bispectral} offers a
natural framework in which to seek it. Second, the identification of
the rational Heun operators with the Ruijsenaars--van
Diejen--Takemura Hamiltonians
\cite{tsujimoto2026ruijsenaars,tsujimoto2026qlinear} raises the
question of the physical interpretation of the Gupta--Masson
functions in those integrable models.
Third, the present analysis
covers the ${}_4\phi_3$ level of the rational Askey scheme. At the
${}_{10}\phi_9$ level, the Wilson biorthogonal functions arise as
solutions of the generalized eigenvalue problem associated with a
splitting of $\cWrH$ studied in \cite{tsujimoto2023rational}. It would
be worthwhile to chart the intermediate and lower levels and to
investigate elliptic generalizations, in which the biorthogonal
rational functions of Spiridonov and Zhedanov
\cite{SpiridonovZhedanov2000} should be governed by elliptic analogues
of the present splittings.

\appendix

\section{Fixed-parameter recurrence coefficients}
\label{app:GM_recurrences}

The recurrences in Proposition~\ref{prop:GM_fixed_rec} follow
from \eqref{eq:GM_10W9_rec}.
The coefficients below use the normalization of
Section~\ref{sec:GM}.

\subsection{Coefficients and limits}

The polynomial $X_n=D_n\mathcal U_n$, with $\mathcal U_n$ defined
in \eqref{eq:GM_10W9_function}, uses the factor
\begin{equation}
\label{eq:GM_10W9_gauge}
D_n= \frac{(s/q,s/(aq),aq z^{\mathrm o}/b,aq/(\mu b z^{\mathrm o}),aq/d,aq/e,q^{-N};q)_n} {(aq;q)_n(s/q;q)_{2n}}.
\end{equation}
Assume that the denominator factors in
\eqref{eq:GM_10W9_gauge} are nonzero.
The factor \eqref{eq:GM_10W9_gauge} satisfies
$D_{n+1}/D_n=\mathcal A_n$, with $\mathcal A_n$ as in
\eqref{eq:GM_10W9_coefficients}.

All limits are taken at fixed $n$ as $M\to\infty$. For GM-I and GM-II,
$N$ remains fixed and the ${}_{10}W_9$ coordinate is
$z^{\mathrm o}=bt$, where $t=2x^{\mathrm o}/b$ after the limit.
For GM-III and GM-IV, take $N=M$ and keep $z^{\mathrm o}$ fixed.
The required substitutions and factors are
\begin{equation}
\label{eq:GM_10W9_parameter_paths}
\begin{aligned}
(\mu,e,N)&\mapsto
\begin{cases}
(\mu q^{-M},e,N), & J=\mathrm I,\\
(\mu q^{-M},eq^{M},N), & J=\mathrm{II},\\
(\mu,e,M), & J=\mathrm{III},\\
(\mu,e q^{-M},M), & J=\mathrm{IV},
\end{cases}\\
\delta_{\mathrm I}(M)&=1,\qquad
\delta_{\mathrm{II}}(M)
=\delta_{\mathrm{III}}(M)
=\delta_{\mathrm{IV}}(M)=q^M.
\end{aligned}
\end{equation}
For GM-II--IV, the factor $\delta_J(M)=q^M$  is applied to the
three coefficients of \eqref{eq:GM_10W9_rec} before taking the limit. With the substitutions in
\eqref{eq:GM_10W9_parameter_paths}, the terminating
${}_{10}W_9$ reduces to a terminating ${}_8W_7$.
We use the notation
\begin{equation}
\label{eq:Watson_8W7_definition}
\begin{aligned}
{}_{8}W_7(A;B,C,D,E,q^{-n};q,\xi)
={}&\sum_{k=0}^n\frac{1-Aq^{2k}}{1-A}
\frac{(A,B,C,D,E,q^{-n};q)_k}
{(q,Aq/B,Aq/C,Aq/D,Aq/E,Aq^{n+1};q)_k}\xi^k.
\end{aligned}
\end{equation}
Watson's transformation \cite{gasper2011basic} gives
\begin{equation}
\label{eq:Watson_used}
\begin{aligned}
&{}_{8}W_7\!\left(A;B,C,D,E,q^{-n};q,
              \frac{A^2q^{n+2}}{BCDE}\right)\\
&\quad\qquad=\frac{(Aq,Aq/(DE);q)_n}{(Aq/D,Aq/E;q)_n}
 {}_4\phi_3\!\left(
 \begin{matrix}q^{-n},D,E,Aq/(BC)\\
 Aq/B,Aq/C,DEq^{-n}/A\end{matrix};q,q\right),
\end{aligned}
\end{equation}
where $n$ is a nonnegative integer, and all denominator factors are
assumed to be nonzero. 
In the four limits, take
\begin{equation}
\label{eq:Watson_GM_substitutions}
(A,B,C,D,E)=
\begin{cases}
\left(a,t^{-1},aq^{N+1},d,e\right),
  & J=\mathrm I,\\[4pt]
\left(a,aq^{N+1},\sigma q^{n-1},d,t^{-1}\right),
  & J=\mathrm{II},\\[4pt]
\left(a,b/z^{\mathrm o},\mu b z^{\mathrm o},d,e\right),
  & J=\mathrm{III},\\[4pt]
\left(a,b/z^{\mathrm o},\mu b z^{\mathrm o},d,
      \dfrac{a^2q^{n+1}}{\mu b^2de}\right),
  & J=\mathrm{IV},
\end{cases}
\end{equation}
with $t=2x^{\mathrm o}/b$ for GM-I and GM-II.
The resulting ${}_4\phi_3$ expressions are
\eqref{eq:GM1U}, \eqref{eq:GM2U}, the second representation in
\eqref{eq:GM3U}, and \eqref{eq:GM4U}, respectively.
For GM-IV, the factor multiplying its ${}_4\phi_3$ series
is simplified using
\begin{equation}
\label{eq:GM_IV_factor_identity}
\frac{(\mu b^2e q^{-n}/a;q)_n} {(\mu b^2de q^{-n}/a;q)_n} =d^{-n}\frac{(aq/(\mu b^2e);q)_n} {(aq/(\mu b^2de);q)_n}.
\end{equation}
For the recurrence coefficients, define
\begin{equation}
\label{eq:GM_rec_aux_factors}
\kappa_n= \frac{1-aq^{n+1}}{(1-aq^{n+1}/d)(1-aq^{n+1}/e)}, \quad \ell_n(s)= \frac{(1-sq^{2n})(1-sq^{2n-1})(1-aq^{n+1})} {(1-sq^{n-1})(1-sq^{n-1}/a)(1-aq^{n+1}/d)}.
\end{equation}

The parameter $\sigma$ is defined in \eqref{eq:sigma_def}.
The coefficients of $U_{n+1}^J$, $U_n^J$, and
$U_{n-1}^J$, in that order, are obtained from
\begin{equation}
\label{eq:GM_fixed_rec_limits}
d_n^J\lim_{M\to\infty}\delta_J(M) \bigl(\mathcal A_n,-\mathcal A_n-\mathcal B_n-\mathcal C_n, \mathcal B_n\bigr),
\end{equation}
with
\begin{equation}
\label{eq:GM_rec_scalar_factors}
\begin{aligned}
  d_n^{\mathrm I}&=-q^{N-n}\kappa_n,& d_n^{\mathrm{II}}&=-\frac{e}{aq^{n+1}(1-q^{n-N})}\ell_n(\sigma),\\
  d_n^{\mathrm{III}}&=-aq^{n+1}\kappa_n,& d_n^{\mathrm{IV}}&=-q^{-n}
\ell_n({a^2q^2}/{\mu b^2de}).
\end{aligned}
\end{equation}
The coefficients
$\mathcal A_n$, $\mathcal B_n$, and $\mathcal C_n$ in
\eqref{eq:GM_fixed_rec_limits} are given by
\eqref{eq:GM_10W9_coefficients} and are evaluated after the
substitutions \eqref{eq:GM_10W9_parameter_paths}.

\subsection{GM-I}
\label{app:GMI_rec}
The coefficients in \eqref{eq:GMI_rec} are

\begin{align}
\gamma_n^{\mathrm I} &=\frac{aq}{de}\kappa_n(1-q^n)(q^n-a^{-1}),\\
\alpha_{n,0}^{\mathrm I} &=\frac{a}{de}\kappa_n\left( q^{n+1}-\frac{de}{a}-(d+e)q^{N+1}+de\,q^{N+n+1} -\frac{de\,q^{N+1}}{a}+\frac{(q+1)\,de\,q^{N-n}}{a} \right),\\
\alpha_{n,1}^{\mathrm I} &=-\frac{aq}{de}\kappa_n\left( 1-(a+d+e)q^{n}+de\,q^{N}-a\,q^{N+n+1}+a(q+1)q^{2n} \right).
\end{align}

Substituting \eqref{eq:dict_I} into the coefficients
\eqref{eq:GM_dual_I_coefficients} gives
\begin{equation}
\label{eq:GM_I_coefficient_match}
\begin{aligned}
  &
  \begin{pmatrix}
    (1-q^{N-n})(1-aq^{n+1}t)\\
    \alpha_{n,0}^{\mathrm I}+\alpha_{n,1}^{\mathrm I}t\\
    \gamma_n^{\mathrm I}(de\,q^{N-n}-at)
  \end{pmatrix}\\[2pt]
  &\quad=-\frac{de\,q^{N+n}\,t} {\eps_3a(d-aq^{n+1})(e-aq^{n+1})}
  \begin{pmatrix}
    \widehat B_2^{\mathrm{I}}(\zeta_n^{\mathrm I}; x^{\mathrm o})\\
    \widehat B_0^{\mathrm{I}}( x^{\mathrm o})-\widehat B_1^{\mathrm{I}}(\zeta_n^{\mathrm I}; x^{\mathrm o})-\widehat B_2^{\mathrm{I}}(\zeta_n^{\mathrm I}; x^{\mathrm o})\\
    \widehat B_1^{\mathrm{I}}(\zeta_n^{\mathrm I}; x^{\mathrm o})
  \end{pmatrix}.
\end{aligned}
\end{equation}

The coefficients $\widehat B_i^{\mathrm I}$ in
\eqref{eq:GM_I_coefficient_match} are those of
\eqref{eq:GM_dual_I_coefficients}, evaluated at
$x^{\mathrm o}=bt/2$. Multiplying \eqref{eq:dualI_rec}
by the scalar factor in \eqref{eq:GM_I_coefficient_match}
gives \eqref{eq:GMI_rec}.

\subsection{GM-II}
\label{app:GMII_rec}
Recall $\sigma=a^2q^{2-N}/(\mu b^2de)$ from
\eqref{eq:sigma_def}. The coefficients in
\eqref{eq:GMII_rec_shape} are
\begin{align}
\label{eq:GMII_gamma}
{\gamma_n^{\mathrm{II}}} &= { \frac{q^{-N}}{d} \frac{(1-q^n)(1-aq^n)(1-aq^{n+1})} {(1-q^{n-N})(1-aq^{n+1}/d)}} \nonumber\\[-2pt]
&\qquad\times { \frac{(1-aq^{n-N}/(\mu b^2e)) (1-a^2q^{n+1}/(\mu b^2de))(1-\sigma q^{2n})} {(1-\mu b^2de\,q^{N-n}/a) (1-aq^{n+1-N}/(\mu b^2de)) (1-\sigma q^{n-1})(1-\sigma q^{2n-2})}},\\[4pt]
\label{eq:GMII_al1}
\alpha_{n,1}^{\mathrm{II}} &= -\,\frac{q^{-N}}{d}\; \frac{(1-aq^{n+1})\,(1-\sigma q^{2n-1})\;p(q^{n})} {(1-q^{\,n-N}) \Bigl(1-\dfrac{aq^{n+1}}{d}\Bigr) \Bigl(1-\dfrac{aq^{\,n+1-N}}{\mu b^{2}de}\Bigr) (1-\sigma q^{\,n-1})(1-\sigma q^{2n-2})},
\end{align}

The polynomial $p$ is the quartic satisfying
\be
p(\nu)=\left(\frac{\sigma}{q}\right)^2\nu^4 p\!\left(\frac{q}{\sigma\nu}\right),
\ee
and given by
\begin{equation}
\label{eq:GMII_quartic}
p(\nu)=1+\tau_{1}\,\nu+\tau_{2}\,\nu^{2} +\frac{\sigma\tau_{1}}{q}\,\nu^{3} +\frac{\sigma^{2}}{q^{2}}\,\nu^{4},
\end{equation}
with
\begin{align}
\tau_{1}&=-\Bigl(a+d+aq^{N+1}+\frac{a^{2}q}{\mu b^{2}e}\Bigr),\\
\tau_{2}&=a(1+q)\Bigl(1+\frac{a^{2}q}{\mu b^{2}de} +\frac{aq}{\mu b^{2}e}+\frac{a\,q^{-N}}{\mu b^{2}e}\Bigr) -\frac{a^{2}(1+q^{2})\,q^{-N}}{\mu b^{2}de}\,,
\end{align}
and
\begin{equation}
\label{eq:GMII_al0}
\alpha_{n,0}^{\mathrm{II}}= -(1-aq^{n+1})-\alpha_{n,1}^{\mathrm{II}} -\gamma_n^{\mathrm{II}}\Bigl(1-\frac{\mu b^{2}de\,q^{N-n}}{a}\Bigr).
\end{equation}

For GM-II, the substitutions in
\eqref{eq:GM_10W9_parameter_paths} are
\begin{equation}
\label{eq:GMII_recurrence_limit}
e\mapsto eq^M, \qquad \mu\mapsto\mu q^{-M}, \qquad M\to\infty.
\end{equation}

Substituting \eqref{eq:GMII_recurrence_limit} into
\eqref{eq:GM_10W9_coefficients} and applying
\eqref{eq:GM_fixed_rec_limits} gives the following coefficients
of $U_{n+1}^{\mathrm{II}}$, $U_n^{\mathrm{II}}$, and
$U_{n-1}^{\mathrm{II}}$, in that order.
\begin{equation}
\label{eq:GMII_coeff_triple}
1-aq^{n+1}t, \qquad \alpha_{n,0}^{\mathrm{II}}+\alpha_{n,1}^{\mathrm{II}}t, \qquad \gamma_n^{\mathrm{II}}\left(1-\frac{\mu b^2de\,q^{N-n}}a t\right).
\end{equation}

Substituting $t=1$ and \eqref{eq:x0norm}
into \eqref{eq:GMII_rec_shape} gives
\eqref{eq:GMII_al0}.

\subsection{GM-III and GM-IV}
\label{app:GMIIIIV_rec}
Substituting $x^{\mathrm o}=x^{\mathrm o}(z^{\mathrm o};\mu)$
into \eqref{eq:GH_pairs} gives
\begin{equation}
\label{eq:GH_affine_forms}
\begin{aligned}
  L_m( x^{\mathrm o}( z^{\mathrm o};\mu))&=\left(1-\frac{aq^m z^{\mathrm o}}{b}\right) \left(1-\frac{aq^m}{\mu b z^{\mathrm o}}\right),\\
  M_m( x^{\mathrm o}( z^{\mathrm o};\mu))&=\left(1-\frac{aq^m z^{\mathrm o}}{bde}\right) \left(1-\frac{aq^m}{\mu bde z^{\mathrm o}}\right).
\end{aligned}
\end{equation}
The coefficients below use $\kappa_n$ from \eqref{eq:GM_rec_aux_factors}.
For $J=\mathrm{III},\mathrm{IV}$, set
$u_n^J=U_n^J(\infty)$. The formulas
\eqref{eq:GM3U} and \eqref{eq:GM4U} give
\begin{equation}
\label{eq:GMIIIIV_infinity_values}
u_n^{\mathrm{III}} = \frac{(aq,aq/(de);q)_n}{(aq/d,aq/e;q)_n}, \qquad u_n^{\mathrm{IV}} = \frac{1}{d^n} \frac{(aq,aq/(\mu b^2e);q)_n} {(aq/d,aq/(\mu b^2de);q)_n}.
\end{equation}

For GM-III, the coefficients in \eqref{eq:GMIII_rec} are
\begin{align}
\alpha_{n,1}^{\mathrm{III}} &=\frac{aq^{n+1}}{b}\, \frac{u^{\mathrm{III}}_{n+1}}{u^{\mathrm{III}}_{n}} =\frac{aq^{n+1}}{b}\, \left(1-\frac{aq^{n+1}}{de}\right)\kappa_n,\\[2pt]
\gamma^{\mathrm{III}}_n &= q(1-q^n)(1-aq^n) \left(1-\frac{a^2q^{n+1}}{\mu b^2de}\right)\kappa_n,\\[2pt]
\alpha_{n,0}^{\mathrm{III}} &=-L_{n+1}( x_0^{\mathrm o})-2 x_0^{\mathrm o}\alpha_{n,1}^{\mathrm{III}} -\gamma_n^{\mathrm{III}}.
\end{align}
Comparing the coefficients of $x^{\mathrm o}$ in
\eqref{eq:GMIII_rec} as $x^{\mathrm o}\to\infty$, using
\eqref{eq:GMIIIIV_infinity_values}, gives $\alpha_{n,1}^{\mathrm{III}}$.
Substituting $x^{\mathrm o}=x_0^{\mathrm o}$ and
$U_j^{\mathrm{III}}(x_0^{\mathrm o})=1$ into
\eqref{eq:GMIII_rec} gives $\alpha_{n,0}^{\mathrm{III}}$,
where $x_0^{\mathrm o}=(b+(\mu b)^{-1})/2$.

For GM-IV, the coefficients in \eqref{eq:GMIV_rec} are
\begin{align}
\gamma^{\mathrm{IV}}_n &= \frac{qa}{\mu b^2d}\; 
\frac{(1-q^n)(1-aq^n)(1-aq^{n+1}) 
\bigl(1-\frac{aq^{n}}{\mu b^2e}\bigr) 
\bigl(1-\frac{a^2q^{2n+2}}{\mu b^2de} \bigr)} 
{\bigl(1-\frac{aq^{n+1}}{d}\bigr) 
\bigl(1-\frac{aq^{n}}{\mu b^2de}\bigr) 
\bigl(1-\frac{aq^{n+1}}{\mu b^2de}\bigr) 
\bigl(1-\frac{a^2q^{n+1}}{\mu b^2de}\bigr) 
\bigl(1-\frac{a^2q^{2n}}{\mu b^2de} \bigr)},\\[2pt]
\alpha_{n,1}^{\mathrm{IV}} &= \frac{a}{b} \left( q^{n+1}\,\frac{u^{\mathrm{IV}}_{n+1}}{u^{\mathrm{IV}}_{n}} + \frac{q^{n}}{de}\, \gamma^{\mathrm{IV}}_n\, \frac{u^{\mathrm{IV}}_{n-1}}{u^{\mathrm{IV}}_{n}} \right),\\[2pt]
\alpha_{n,0}^{\mathrm{IV}} &=-L_{n+1}( x_0^{\mathrm o})-2 x_0^{\mathrm o}\alpha_{n,1}^{\mathrm{IV}} -\gamma_n^{\mathrm{IV}}M_n( x_0^{\mathrm o}).
\end{align}
Comparing the coefficients of $x^{\mathrm o}$ in
\eqref{eq:GMIV_rec} as $x^{\mathrm o}\to\infty$, using
\eqref{eq:GMIIIIV_infinity_values}, gives $\alpha_{n,1}^{\mathrm{IV}}$.
Substituting $x^{\mathrm o}=x_0^{\mathrm o}$ and
$U_j^{\mathrm{IV}}(x_0^{\mathrm o})=1$ into
\eqref{eq:GMIV_rec} gives $\alpha_{n,0}^{\mathrm{IV}}$.

The parameter limits used for GM-III and GM-IV are
\begin{equation}
\label{eq:GMIIIIV_recurrence_limits}
\begin{aligned}
  \text{GM-III}:&\quad N\to\infty,\\
  \text{GM-IV}:&\quad N=M,\quad e\mapsto eq^{-M},\quad M\to\infty.
\end{aligned}
\end{equation}
For GM-IV, the condition $N=M$ and the substitution
$e\mapsto eq^{-M}$ are taken together. In both limits,
$n$ is fixed.

Substituting \eqref{eq:GMIIIIV_recurrence_limits} into
\eqref{eq:GM_10W9_coefficients} and applying
\eqref{eq:GM_fixed_rec_limits} gives the coefficients of
$U_{n+1}^J$, $U_n^J$, and $U_{n-1}^J$ in the following order.
For GM-III they are
\be
\bigl(L_{n+1}( x^{\mathrm o}),\ \alpha_{n,0}^{\mathrm{III}}+2\alpha_{n,1}^{\mathrm{III}} x^{\mathrm o},\ \gamma_n^{\mathrm{III}}\bigr).
\ee
For GM-IV, the coefficients are
\be
\bigl(L_{n+1}( x^{\mathrm o}),\ \alpha_{n,0}^{\mathrm{IV}}+2\alpha_{n,1}^{\mathrm{IV}} x^{\mathrm o},\ \gamma_n^{\mathrm{IV}}M_n( x^{\mathrm o})\bigr).
\ee

\section{Sears transformations and duality relations}
\label{app:SearsDuality}

This appendix verifies the duality identities
\eqref{dualI}, \eqref{dualII}, \eqref{dualIII}, and
\eqref{eq:GM4_duality} from Subsection~\ref{subsec:dual_mechanism}
and \eqref{dualV} from Subsection~\ref{subsec:GM5}.

Our main tool is Sears' transformation for terminating balanced
${}_4\phi_3$ series \cite[(III.15)]{gasper2011basic}. For
$m\in\mathbb Z_{\ge0}$, it takes the form
\begin{equation}
\label{eq:Sears_used}
{}_4\phi_3\!\left(
\begin{matrix}
  q^{-m},A,B,C\\
  D,E,F
\end{matrix};q,q \right) = A^m \frac{(E/A,F/A;q)_m}{(E,F;q)_m} {}_4\phi_3\!\left(
\begin{matrix}
  q^{-m},A,D/B,D/C\\
  D,Aq^{1-m}/E,Aq^{1-m}/F
\end{matrix};q,q \right),
\end{equation}
under the balancing condition
\begin{equation}
\label{eq:Sears_balance}
DEF=ABCq^{1-m},
\end{equation}
provided that every denominator factor in the transformation formula
\eqref{eq:Sears_used} is nonzero.
For nonnegative integers $r,n,k$, we also use the identities
\begin{equation}
\label{eq:negative_shift_identity}
(Aq^{-r};q)_r = (-A)^r q^{-r(r+1)/2}(q/A;q)_r,
\end{equation}
and
\begin{equation}
\label{eq:shifted_product_identity}
(A;q)_n(Aq^n;q)_k = (A;q)_k(Aq^k;q)_n = (A;q)_{n+k}.
\end{equation}

\subsection{Proof of the GM-I duality \eqref{dualI}}

For $0\leq n,k\leq N$, we prove
\begin{equation}
\label{eq:GMI_duality_proof_goal}
U_n^{\mathrm I}( x_k^{\mathrm o})=U_k^{\mathrm I}( x_n^{\mathrm o}), \qquad x_j^{\mathrm o}=\frac{b}{2} q^j.
\end{equation}
From the definition \eqref{eq:GM1U}, evaluating at
$ x_k^{\mathrm o}=bq^k/2$ gives
\begin{equation}
\label{eq:GMI_eval_start}
U_n^{\mathrm I}( x_k^{\mathrm o}) = P_n^{\mathrm I}\, {}_4\phi_3\!\left(
\begin{matrix}
  q^{-n},d,e,q^{k-N}\\
  q^{-N},aq^{k+1},deq^{-n}/a
\end{matrix} ;q,q \right), \qquad P_n^{\mathrm I}= \frac{(aq,aq/de;q)_n}{(aq/d,aq/e;q)_n}.
\end{equation}
The series in \eqref{eq:GMI_eval_start} is balanced.
Substituting
\be
(m,A,B,C,D,E,F) = (n,d,e,q^{k-N},q^{-N},aq^{k+1},deq^{-n}/a)
\ee
into \eqref{eq:Sears_used} gives
\eqref{eq:GMI_after_first_Sears}.

\begin{equation}
\label{eq:GMI_after_first_Sears}
{}_4\phi_3\!\left(
\begin{matrix}
  q^{-n},d,e,q^{k-N}\\
  q^{-N},aq^{k+1},deq^{-n}/a
\end{matrix} ;q,q \right) = d^n \frac{(aq^{k+1}/d,\,eq^{-n}/a;q)_n} {(aq^{k+1},\,deq^{-n}/a;q)_n}\, {}_4\phi_3\!\left(
\begin{matrix}
  q^{-n},d,q^{-N}/e,q^{-k}\\
  q^{-N},dq^{-n-k}/a,aq/e
\end{matrix} ;q,q \right).
\end{equation}

We now apply Sears' transformation a second time to the last
${}_4\phi_3$, this time using the terminating parameter
$q^{-k}$. The series is again balanced.
Applying \eqref{eq:Sears_used} with
\be
m=k,\quad A=d,\quad B=q^{-N}/e,\quad C=q^{-n}, \quad D=q^{-N}, \quad E=aq/e, \quad F=dq^{-n-k}/a,
\ee
gives
\begin{equation}
\label{eq:GMI_after_second_Sears}
{}_4\phi_3\!\left(
\begin{matrix}
  q^{-n},d,q^{-N}/e,q^{-k}\\
  q^{-N},dq^{-n-k}/a,aq/e
\end{matrix} ;q,q \right) = d^k \frac{(aq/(de),\,q^{-n-k}/a;q)_k} {(aq/e,\,dq^{-n-k}/a;q)_k}\, {}_4\phi_3\!\left(
\begin{matrix}
  q^{-k},d,e,q^{n-N}\\
  q^{-N},aq^{n+1},deq^{-k}/a
\end{matrix} ;q,q \right).
\end{equation}
Substituting \eqref{eq:GMI_after_first_Sears} and
\eqref{eq:GMI_after_second_Sears} into
\eqref{eq:GMI_eval_start} gives
\begin{equation}
\label{eq:GMI_prefactor_before_simplification}
U_n^{\mathrm I}( x_k^{\mathrm o}) = P_n^{\mathrm I} R_{n,k}^{\mathrm I}\, {}_4\phi_3\!\left(
\begin{matrix}
  q^{-k},d,e,q^{n-N}\\
  q^{-N},aq^{n+1},deq^{-k}/a
\end{matrix} ;q,q \right),
\end{equation}
where
\begin{equation}
\label{eq:Rnk_GMI}
R_{n,k}^{\mathrm I} = d^{n+k}\, \frac{(aq^{k+1}/d,\,eq^{-n}/a;q)_n} {(aq^{k+1},\,deq^{-n}/a;q)_n}\, \frac{(aq/(de),\,q^{-n-k}/a;q)_k} {(aq/e,\,dq^{-n-k}/a;q)_k}.
\end{equation}
It remains to simplify the prefactor. By
\eqref{eq:negative_shift_identity},
\be
d^n \frac{(eq^{-n}/a;q)_n}{(deq^{-n}/a;q)_n} = \frac{(aq/e;q)_n}{(aq/(de);q)_n}, \qquad d^k \frac{(q^{-n-k}/a;q)_k}{(dq^{-n-k}/a;q)_k} = \frac{(aq^{n+1};q)_k}{(aq^{n+1}/d;q)_k},
\ee
so that
\be
P_n^{\mathrm I}R_{n,k}^{\mathrm I} = \frac{(aq;q)_n}{(aq/d;q)_n}\, \frac{(aq^{k+1}/d;q)_n}{(aq^{k+1};q)_n}\, \frac{(aq/(de);q)_k}{(aq/e;q)_k}\, \frac{(aq^{n+1};q)_k}{(aq^{n+1}/d;q)_k}.
\ee
Applying \eqref{eq:shifted_product_identity} with $A=aq$ and
$A=aq/d$ gives
\be
\frac{(aq;q)_n(aq^{n+1};q)_k} {(aq/d;q)_n(aq^{n+1}/d;q)_k}\, \frac{(aq^{k+1}/d;q)_n}{(aq^{k+1};q)_n} = \frac{(aq;q)_k}{(aq/d;q)_k},
\ee
and consequently
\be
P_n^{\mathrm I}R_{n,k}^{\mathrm I} = \frac{(aq,aq/de;q)_k}{(aq/d,aq/e;q)_k} = P_k^{\mathrm I}.
\ee
Thus \eqref{eq:GMI_prefactor_before_simplification} becomes
\be
U_n^{\mathrm I}( x_k^{\mathrm o}) = P_k^{\mathrm I}\, {}_4\phi_3\!\left(
\begin{matrix}
  q^{-k},d,e,q^{n-N}\\
  q^{-N},aq^{n+1},deq^{-k}/a
\end{matrix} ;q,q \right) = U_k^{\mathrm I}( x_n^{\mathrm o}),
\ee
which proves \eqref{dualI}. \qed

\subsection{Proof of the GM-II duality \eqref{dualII}}

For $0\le n,k\le N$, we prove
\begin{equation}
\label{eq:GMII_duality_goal}
U_n^{\mathrm{II}}\!\left(\tfrac b2q^k;a,b,d,e,\mu q^n,N\right) = U_k^{\mathrm{II}}\!\left(\tfrac b2q^n;a,b,d,e,\mu q^k,N\right).
\end{equation}
Starting from \eqref{eq:GM2U}, set $ x_k^{\mathrm o}=bq^k/2$ and replace
$\mu$ by $\mu q^n$. Then
\be
\frac{b}{2 x_k^{\mathrm o}}=q^{-k}, \qquad \frac{2aq x_k^{\mathrm o}}{bd}=\frac{aq^{k+1}}d, \qquad \frac{2aq x_k^{\mathrm o}}{b}=aq^{k+1},
\ee
while the two $n$-dependent combinations of parameters lose their
$n$-dependence:
\be
\frac{b^2(\mu q^n) de}{a^2q}\,q^{-n} = \frac{b^2\mu de}{a^2q}=:A, \qquad \frac{b^2(\mu q^n) de}{a}\,q^{N-n} = \frac{b^2\mu de}{a}\,q^N=:D.
\ee
Substituting $x_k^{\mathrm o}=bq^k/2$, $\mu\mapsto\mu q^n$,
and the values of $A,D$ above into \eqref{eq:GM2U} gives
\begin{equation}
\label{eq:GMII_eval_dual}
U_n^{\mathrm{II}}\!\left(\tfrac b2q^k;a,b,d,e,\mu q^n,N\right) = \frac{(aq,aq^{k+1}/d;q)_n} {(aq/d,aq^{k+1};q)_n}\, {}_4\phi_3\!\left(
\begin{matrix}
  A,\ d,\ q^{-k},\ q^{-n}\\
  D,\ q^{-N},\ (d/a)q^{-n-k}
\end{matrix} ;q,q \right).
\end{equation}
The hypergeometric series is manifestly symmetric under
$n\leftrightarrow k$. The prefactor is also symmetric: applying
\eqref{eq:shifted_product_identity} with $A=aq$ and
$A=aq/d$,
\be
\frac{(aq,aq^{k+1}/d;q)_n} {(aq/d,aq^{k+1};q)_n} = \frac{(aq,aq^{n+1}/d;q)_k} {(aq/d,aq^{n+1};q)_k}.
\ee
Hence \eqref{eq:GMII_duality_goal} follows. \qed

\subsection{Proof of the GM-III duality \eqref{dualIII}}

For $n,k\in\mathbb Z_{\ge0}$, we prove
\begin{equation}
\label{eq:GMIII_duality_goal}
U_n^{\mathrm{III}}\bigl( x^{\mathrm o}( z_k^{\mathrm o};\mu q^n);a,b,d,e,\mu q^n\bigr) = U_k^{\mathrm{III}}\bigl( x^{\mathrm o}( z_n^{\mathrm o};\mu q^k);a,b,d,e,\mu q^k\bigr), \qquad z_j^{\mathrm o}=bq^j.
\end{equation}
Starting from the first ${}_4\phi_3$ representation in
\eqref{eq:GM3U}, set $ z^{\mathrm o}= z_k^{\mathrm o}=bq^k$ and replace
$\mu$ by $\mu q^n$. Then
\be
\frac{b}{ z_k^{\mathrm o}}=q^{-k}, \qquad (\mu q^n) b z_k^{\mathrm o}=\mu b^2q^{n+k}, \qquad \frac{(\mu q^n) b^2}{aq^n}=\frac{\mu b^2}{a},
\ee
so that
\begin{equation}
\label{eq:GMIII_eval_dual}
\begin{aligned}
  U_n^{\mathrm{III}} \bigl( x^{\mathrm o}( z_k^{\mathrm o};\mu q^n);a,b,d,e,\mu q^n\bigr) &= \frac{(aq,\,aq^{1-n}/(\mu b^2);q)_n} {(aq^{1-n-k}/(\mu b^2),\,aq^{k+1};q)_n}\\
  &\quad\times {}_4\phi_3\!\left(
  \begin{matrix}
    aq/(de),\ q^{-k},\ \mu b^2q^{n+k},\ q^{-n}\\
    aq/d,\ aq/e,\ \mu b^2/a
  \end{matrix} ;q,q \right).
\end{aligned}
\end{equation}
The ${}_4\phi_3$ is balanced and symmetric under
$n\leftrightarrow k$.
As for the prefactor, \eqref{eq:shifted_product_identity} with
$A=aq$ and $A=aq^{1-n-k}/(\mu b^2)$ yields
\be
\frac{(aq,\,aq^{1-n}/(\mu b^2);q)_n} {(aq^{1-n-k}/(\mu b^2),\,aq^{k+1};q)_n} = \frac{(aq,\,aq^{1-k}/(\mu b^2);q)_k} {(aq^{1-n-k}/(\mu b^2),\,aq^{n+1};q)_k}.
\ee
The right-hand side is the prefactor in
\eqref{eq:GMIII_eval_dual} after interchanging $n$ and $k$. Since the
${}_4\phi_3$ factor in \eqref{eq:GMIII_eval_dual} is also invariant
under this interchange, \eqref{eq:GMIII_duality_goal} follows.
 \qed

\subsection{Proof of the GM-IV duality \eqref{eq:GM4_duality}}

For $n,k\in\mathbb Z_{\ge0}$, we prove
\begin{equation}
\label{eq:GMIV_duality_goal}
U_n^{\mathrm{IV}}\bigl( x^{\mathrm o}( z_k^{\mathrm o};\mu q^n);a,b,d,e,\mu q^n\bigr) = U_k^{\mathrm{IV}}\bigl( x^{\mathrm o}( z_n^{\mathrm o};\mu q^k);a,b,d,e,\mu q^k\bigr), \qquad z_j^{\mathrm o}=bq^j.
\end{equation}
Starting from \eqref{eq:GM4U}, set $ z^{\mathrm o}= z_k^{\mathrm o}=bq^k$ and replace $\mu$ by $\mu q^n$. Introduce the abbreviations
\begin{equation}
\label{eq:GMIV_abbrev}
\alpha=\frac{aq}{\mu b^2}, \qquad \beta=\frac{a^2q}{\mu b^2de}, \qquad \gamma=\frac{aq}{\mu b^2e}.
\end{equation}
Then
\begin{equation}
\label{eq:GMIV_eval_start}
U_n^{\mathrm{IV}}\bigl( x^{\mathrm o}( z_k^{\mathrm o};\mu q^n);a,b,d,e,\mu q^n\bigr) = P_n^{\mathrm{IV}}\, {}_4\phi_3\!\left(
\begin{matrix}
  q^{-n},\ d,\ \alpha q^{-n},\ \beta\\
  aq^{k+1},\ \alpha q^{-n-k},\ \gamma q^{-n}
\end{matrix} ;q,q \right),
\end{equation}
where the numerator parameters have been permuted and
\begin{equation}
\label{eq:GMIV_prefactor_app}
P_n^{\mathrm{IV}} = d^{-n}\, \frac{(aq,\,\gamma q^{-n};q)_n} {(aq/d,\,\gamma q^{-n}/d;q)_n}.
\end{equation}
The series in \eqref{eq:GMIV_eval_start} is balanced, since $a\gamma=d\beta$.

For GM-IV, use the parameter tuple
\begin{equation}
\label{eq:GMIV_Sears_parameters}
(m,A,B,C,D,E,F) = (n,d,\alpha q^{-n},\beta,\alpha q^{-n-k},aq^{k+1},\gamma q^{-n}).
\end{equation}
The required parameter identities are
\begin{equation}
\label{eq:GMIV_Sears_identities}
\frac{\alpha q^{-n-k}}{\alpha q^{-n}}=q^{-k}, \quad \frac{\alpha q^{-n-k}}{\beta} = \frac{de}{a}\,q^{-n-k}, \quad \frac{dq^{1-n}}{aq^{k+1}} = \frac{d}{a}\,q^{-n-k}, \quad \frac{dq^{1-n}}{\gamma q^{-n}} = \frac{\mu b^2de}{a}.
\end{equation}

Substituting \eqref{eq:GMIV_Sears_parameters} and
\eqref{eq:GMIV_Sears_identities} into \eqref{eq:Sears_used}
gives 
\begin{equation}
\label{eq:GMIV_after_Sears}
{}_4\phi_3\!\left(
\begin{matrix}
  q^{-n},\ d,\ \alpha q^{-n},\ \beta\\
  aq^{k+1},\ \alpha q^{-n-k},\ \gamma q^{-n}
\end{matrix} ;q,q \right) = R_{n,k}^{\mathrm{IV}}\, T_{n,k},
\end{equation}
where
\begin{equation}
\label{eq:GMIV_Rnk}
R_{n,k}^{\mathrm{IV}} = d^n\, \frac{(aq^{k+1}/d,\,\gamma q^{-n}/d;q)_n} {(aq^{k+1},\,\gamma q^{-n};q)_n}, \quad T_{n,k} = {}_4\phi_3\!\left(
\begin{matrix}
  q^{-n},\ d,\ q^{-k},\ (de/a)q^{-n-k}\\
  \alpha q^{-n-k},\ (d/a)q^{-n-k},\ \mu b^2de/a
\end{matrix} ;q,q \right).
\end{equation}
The series $T_{n,k}$ is manifestly symmetric in $n$ and $k$:
$T_{n,k}=T_{k,n}$. As for the prefactor, the factors involving
$\gamma q^{-n}$ cancel in the product of
$P_n^{\mathrm{IV}}$ in \eqref{eq:GMIV_prefactor_app} and
$R_{n,k}^{\mathrm{IV}}$ in \eqref{eq:GMIV_Rnk}, leaving
\begin{equation}
\label{eq:GMIV_prefactor_product}
P_n^{\mathrm{IV}}R_{n,k}^{\mathrm{IV}} = \frac{(aq;q)_n}{(aq/d;q)_n}\, \frac{(aq^{k+1}/d;q)_n}{(aq^{k+1};q)_n},
\end{equation}
and \eqref{eq:shifted_product_identity} with $A=aq$ and
$A=aq/d$ shows that this expression is symmetric under
$n\leftrightarrow k$. Hence
\begin{align}
U_n^{\mathrm{IV}}\bigl( x^{\mathrm o}( z_k^{\mathrm o};\mu q^n);a,b,d,e,\mu q^n\bigr) &= P_n^{\mathrm{IV}}R_{n,k}^{\mathrm{IV}}\,T_{n,k} \nonumber\\
  &= P_k^{\mathrm{IV}}R_{k,n}^{\mathrm{IV}}\,T_{k,n} = U_k^{\mathrm{IV}}\bigl( x^{\mathrm o}( z_n^{\mathrm o};\mu q^k);a,b,d,e,\mu q^k\bigr),
\end{align}
which proves the GM-IV duality relation. \qed

\subsection{The duality of the fifth family}

For the $q$-Racah family, the duality \eqref{dualV} requires no
Sears transformation. Evaluating \eqref{eq:GM5U} at
$ z^{\mathrm o}= z_k^{\mathrm o}=bq^k$ and replacing $\mu$ by $\mu q^n$  sends
$\sigma$ to $\sigma q^{-n}$.
The four numerator parameters become
$q^{-n}, \sigma q^{-1}, q^{-k}, \mu b^2 q^{n+k}$,
while the denominator parameters $q^{-N}$, $aq/d$, $aq/e$
carry no dependence on $n$ or $k$. Since there is no prefactor,
the evaluated function is termwise symmetric under
$n\leftrightarrow k$, which proves \eqref{dualV}.

\section*{Acknowledgments}
This work has been sponsored by a Qu\'ebec-Kyoto cooperation grant
from the Minist\`ere des Relations Internationales et de la
Francophonie of the Quebec Government. The research of ST is
supported by JSPS KAKENHI (Grant Number 24K00528). LV is funded in
part through a discovery grant of the Natural Sciences and
Engineering Research Council (NSERC) of Canada. AZ is supported by
the Ministry of Science and Higher Education of the Russian
Federation (agreement no.\ 075--15--2025--343).

\section*{Conflict of interest}
On behalf of all authors, the corresponding author states that there
is no conflict of interest.

\section*{Data availability}
This manuscript has no associated data.

\bibliographystyle{unsrtnat}
\bibliography{ref_GM}

@book{koekoek2010hypergeometric,
  author    = {Koekoek, Roelof and Lesky, Peter A. and Swarttouw, Ren{\'e} F.},
  title     = {Hypergeometric Orthogonal Polynomials and Their $q$-Analogues},
  series    = {Springer Monographs in Mathematics},
  publisher = {Springer-Verlag},
  address   = {Berlin},
  year      = {2010}
}

@article{askey1985some,
  author  = {Askey, Richard and Wilson, James},
  title   = {Some basic hypergeometric orthogonal polynomials that generalize {J}acobi polynomials},
  journal = {Memoirs of the American Mathematical Society},
  volume  = {54},
  number  = {319},
  year    = {1985},
  pages   = {1--55}
}

@article{askey1979set,
  author  = {Askey, Richard and Wilson, James},
  title   = {A set of orthogonal polynomials that generalize the {R}acah coefficients or $6-j$ symbols},
  journal = {SIAM Journal on Mathematical Analysis},
  volume  = {10},
  number  = {5},
  year    = {1979},
  pages   = {1008--1016}
}

@article{zhedanov1991hidden,
  author  = {Zhedanov, Alexei S.},
  title   = {``{H}idden symmetry'' of {A}skey--{W}ilson polynomials},
  journal = {Theoretical and Mathematical Physics},
  volume  = {89},
  number  = {2},
  year    = {1991},
  pages   = {1146--1157}
}

@article{crampe2021askey,
  author  = {Cramp{\'e}, Nicolas and Frappat, Luc and Gaboriaud, Julien and Poulain d'Andecy, Lo{\"i}c and Ragoucy, Eric and Vinet, Luc},
  title   = {The {A}skey--{W}ilson algebra and its avatars},
  journal = {Journal of Physics A: Mathematical and Theoretical},
  volume  = {54},
  number  = {6},
  year    = {2021},
  pages   = {063001}
}

@article{genest2014racah,
  author  = {Genest, Vincent X. and Vinet, Luc and Zhedanov, Alexei},
  title   = {The equitable {R}acah algebra from three $\mathfrak{su}(1,1)$ algebras},
  journal = {Journal of Physics A: Mathematical and Theoretical},
  volume  = {47},
  year    = {2014},
  pages   = {025203},
  doi     = {10.1088/1751-8113/47/2/025203}
}

@article{IsmailMasson1995,
  author  = {Ismail, Mourad E. H. and Masson, David R.},
  title   = {Generalized orthogonality and continued fractions},
  journal = {Journal of Approximation Theory},
  volume  = {83},
  number  = {1},
  year    = {1995},
  pages   = {1--40}
}

@article{zhedanov1999biorthogonal,
  author  = {Zhedanov, Alexei},
  title   = {Biorthogonal rational functions and the generalized eigenvalue problem},
  journal = {Journal of Approximation Theory},
  volume  = {101},
  number  = {2},
  year    = {1999},
  pages   = {303--329}
}

@article{gupta1998contiguous,
  author  = {Gupta, Dharma P. and Masson, David R.},
  title   = {Contiguous relations, continued fractions and orthogonality},
  journal = {Transactions of the American Mathematical Society},
  volume  = {350},
  number  = {2},
  year    = {1998},
  pages   = {769--808}
}

@misc{GuptaMassonPreprint,
  author = {Gupta, Dharma P. and Masson, David R.},
  title  = {Contiguous relations, continued fractions and orthogonality},
  note   = {arXiv:math/9511218},
  year   = {1995}
}

@book{gasper2011basic,
  author    = {Gasper, George and Rahman, Mizan},
  title     = {Basic Hypergeometric Series},
  edition   = {2nd},
  series    = {Encyclopedia of Mathematics and its Applications},
  volume    = {96},
  publisher = {Cambridge University Press},
  address   = {Cambridge},
  year      = {2004}
}

@article{wilson1991orthogonal,
  author  = {Wilson, James A.},
  title   = {Orthogonal functions from {G}ram determinants},
  journal = {SIAM Journal on Mathematical Analysis},
  volume  = {22},
  number  = {4},
  year    = {1991},
  pages   = {1147--1155}
}

@article{rahman1991biorthogonality,
  author  = {Rahman, Mizan},
  title   = {Biorthogonality of a system of rational functions with respect to a positive measure on $[-1,1]$},
  journal = {SIAM Journal on Mathematical Analysis},
  volume  = {22},
  number  = {5},
  year    = {1991},
  pages   = {1430--1441}
}

@incollection{rahman1993classical,
  author    = {Rahman, Mizan and Suslov, Sergei K.},
  title     = {Classical biorthogonal rational functions},
  booktitle = {Methods of Approximation Theory in Complex Analysis and Mathematical Physics},
  series    = {Lecture Notes in Mathematics},
  volume    = {1550},
  publisher = {Springer},
  address   = {Berlin},
  year      = {1993},
  pages     = {131--146}
}

@article{SpiridonovZhedanov2000,
  author  = {Spiridonov, Vyacheslav and Zhedanov, Alexei},
  title   = {Spectral transformation chains and some new biorthogonal rational functions},
  journal = {Communications in Mathematical Physics},
  volume  = {210},
  year    = {2000},
  pages   = {49--83}
}

@article{vinet2019heun,
  author  = {Vinet, Luc and Zhedanov, Alexei},
  title   = {The {H}eun operator of {H}ahn type},
  journal = {Proceedings of the American Mathematical Society},
  volume  = {147},
  year    = {2019},
  pages   = {2987--2998}
}

@article{baseilhac2020q,
  author  = {Baseilhac, Pascal and Vinet, Luc and Zhedanov, Alexei},
  title   = {The $q$-{H}eun operator of big $q$-{J}acobi type and the $q$-{H}eun algebra},
  journal = {The Ramanujan Journal},
  volume  = {52},
  year    = {2020},
  pages   = {367--380}
}

@article{baseilhac2019heun,
  author  = {Baseilhac, Pascal and Tsujimoto, Satoshi and Vinet, Luc and Zhedanov, Alexei},
  title   = {The {H}eun--{A}skey--{W}ilson algebra and the {H}eun operator of {A}skey--{W}ilson type},
  journal = {Annales Henri Poincar{\'e}},
  volume  = {20},
  year    = {2019},
  pages   = {3091--3112}
}

@article{bergeron2020heun,
  author  = {Bergeron, Geoffroy and Cramp{\'e}, Nicolas and Tsujimoto, Satoshi and Vinet, Luc and Zhedanov, Alexei},
  title   = {The {H}eun--{R}acah and {H}eun--{B}annai--{I}to algebras},
  journal = {Journal of Mathematical Physics},
  volume  = {61},
  number  = {8},
  year    = {2020},
  pages   = {081701}
}

@article{tsujimoto2023rational,
  author  = {Tsujimoto, Satoshi and Vinet, Luc and Zhedanov, Alexei},
  title   =  {The rational {H}eun operator and {W}ilson biorthogonal functions},
  journal = {The Ramanujan Journal},
  volume  = {61},
  year    = {2023},
  pages   = {7--29}
}

@article{tsujimoto2026ruijsenaars,
  author = {Tsujimoto, Satoshi and Vinet, Luc and Zhedanov, Alexei},
  title   = {{R}uijsenaars--van {D}iejen--{T}akemura {H}amiltonians as rational {H}eun operators},
  journal = {Letters in Mathematical Physics},
  volume  = {116},
  year    = {2026},
  pages   = {76},
  doi     = {10.1007/s11005-026-02113-4},
  note    = {arXiv:2603.15595}
}

@article{tsujimoto2026qlinear,
  author = {Tsujimoto, Satoshi and Vinet, Luc and Zhedanov, Alexei},
  title  = {Rational {H}eun operators on $q$-linear grids},
  journal = {Progress of Theoretical and Experimental Physics},
  volume  = {2026},
  number  = {9},
  year    = {2026},
  pages   = {093A01},
  doi     = {10.1093/ptep/ptag144},
  note    = {arXiv:2606.06863}
}

@misc{crampe2026bispectral,
  author = {Cramp{\'e}, Nicolas and Groenevelt, Wolter and Labriet, Quentin and Morey, Lucia and Vinet, Luc and Wagenaar, Carel},
  title  = {Bispectral rational functions and {L}eonard trios},
  note   = {arXiv:2601.15052},
  year   = {2026}
}

@incollection{ruijsenaars2004integrable,
  author    = {Ruijsenaars, Simon N. M.},
  title     = {Integrable {BC}$_N$ analytic difference operators: hidden parameter symmetries and eigenfunctions},
  booktitle = {New Trends in Integrability and Partial Solvability},
  series    = {NATO Science Series},
  volume    = {132},
  publisher = {Kluwer},
  address   = {Dordrecht},
  year      = {2004},
  pages     = {217--261}
}

@article{van1994integrability,
  author  = {van Diejen, Jan Felipe},
  title   = {Integrability of difference {C}alogero--{M}oser systems},
  journal = {Journal of Mathematical Physics},
  volume  = {35},
  number  = {6},
  year    = {1994},
  pages   = {2983--3004}
}

@article{takemura2017degenerations,
  author  = {Takemura, Kouichi},
  title   = {Degenerations of {R}uijsenaars--van {D}iejen operator and $q$-{P}ainlev{\'e} equations},
  journal = {Journal of Integrable Systems},
  volume  = {2},
  number  = {1},
  year    = {2017},
  pages   = {xyx008}
}

\end{document}